\pdfoutput=1
\documentclass[11pt]{amsart}

\usepackage[T1]{fontenc}
\usepackage[utf8]{inputenc}
\usepackage[margin=1.1in]{geometry}
\usepackage{lmodern}
\usepackage{microtype}
\usepackage{graphicx}
\usepackage{amsmath,amssymb,amsthm,mathtools,mathrsfs}
\usepackage{enumitem}
\usepackage{booktabs}
\usepackage{array}
\usepackage{xcolor}
\usepackage{xurl}
\usepackage[colorlinks=true,linkcolor=blue!50!black,citecolor=green!40!black,urlcolor=blue!60!black]{hyperref}
\setlist{itemsep=2pt,topsep=4pt}
\numberwithin{equation}{section}

\newtheorem{theorem}{Theorem}[section]
\newtheorem{lemma}[theorem]{Lemma}
\newtheorem{proposition}[theorem]{Proposition}

\newcounter{mainthm}
\newtheorem{innermain}{Theorem}

\newenvironment{maintheorem}[1]{%
  \stepcounter{mainthm}%
  \renewcommand\theinnermain{#1}%
  \innermain
}{\endinnermain}

\theoremstyle{definition}

\theoremstyle{remark}
\newtheorem{remark}[theorem]{Remark}

\newcommand{\gap}{\operatorname{gap}}
\newcommand{\Var}{\operatorname{Var}}
\newcommand{\Cov}{\operatorname{Cov}}
\newcommand{\osc}{\operatorname{osc}}
\newcommand{\TV}{\operatorname{TV}}
\newcommand{\dist}{\operatorname{dist}}
\newcommand{\Irr}{\operatorname{Irr}}
\newcommand{\Stab}{\operatorname{Stab}}
\newcommand{\Hom}{\operatorname{Hom}}
\newcommand{\EE}{\mathcal{E}}
\newcommand{\LL}{\mathcal{L}}
\newcommand{\Tr}{\operatorname{Tr}}
\newcommand{\diam}{\operatorname{diam}}

\begin{document}

\title[Coherent and incoherent deformations of $D(G)$ and fracton codes]{Coherent and incoherent deformations of non-Abelian quantum doubles and fracton codes: spectral gaps, off-RK stability, and $n=1$ mixed-state transitions}

\author[R.~He]{Ran He$^*$}
\author[Y.~Xu]{Yuanda Xu$^*$}
\author[Z.~Zhou]{Zhengze Zhou$^*$}
\thanks{$^*$Equal contribution. Correspondence to rh2528@columbia.edu}

\begin{abstract}
We study coherent Rokhsar--Kivelson (RK) wave-function deformations and incoherent local decoherence in non-Abelian quantum doubles $D(G)$ ($d\ge 2$) and bounded-degree CSS fracton codes including 3D X-cube, unified by \emph{constant-fiber local orbit lifting} and \emph{contractible-box flat trivialization}.

In \textbf{Part~I}, isometric spin lifts, path coupling, and a multiscale ratio-mixing criterion (Theorem~A) yield explicit single-site Dobrushin and paired-block spectral gaps across all sectors of disordered $D(G)$ and all $2^{6L-3}$ sectors of 3D X-cube (Theorems~B--C). For 2D Potts-deformed $D(G)$ ($q=|G|$), we prove an order-four critical gap dichotomy at $\beta_c(q)=\log(1+\sqrt{q})$: uniform gaps for $\beta<\beta_c(q)$, exponential closing $\Delta_L(\beta_c)=e^{-\Theta(L)}$ for $q>4$ (all non-Abelian $G$), and polynomial/quasi-polynomial all-sector lower bounds with a $C(\log L)/L$ upper bound for $q\le 4$ (Theorem~D). Box trivialization yields uniform local gaps and exponential Local-TQO, opening \emph{off-RK stability tubes} against general quasi-local perturbations in all three gapped regimes (Theorem~E).

In \textbf{Part~II}, under group-basis dephasing of $D(G)$, the R\'enyi-$2$ purity maps to $q$-state Potts and every nontrivial irrep's normalized SWSSB correlator equals the FK connectivity $\phi_{q,p_2}(u\leftrightarrow v)$. In 2D this forces a simultaneous first-order jump for all non-Abelian $G$, while normal series induce multi-stage cascades separating solvable from simple groups (Theorem~F). At physical $n=1$, full-space box trivialization yields a fusion-free local reset channel for arbitrary local noise and a collar-supported Gauss projector. Combined with multiscale RG clustering, percolation concavity, and CPTP quotient degradation, this proves constructive $n=1$ recovery and two-sided $\mathrm{Rep}(G)$ Fidelity-SWSSB and memory transitions for every finite $G$ (including $S_3$ and simple $A_5$), alongside $Z$-dephased 3D X-cube (Theorem~G).
\end{abstract}

\maketitle

\tableofcontents

\section{Introduction and Main Results}\label{sec:intro}

Topological stabilizer codes, non-Abelian lattice gauge theories, and fracton models respond in strikingly different ways to two fundamental classes of local deformations: \emph{coherent} Rokhsar--Kivelson (RK) wave-function deformations $|\psi_\omega\rangle\propto\sum_x\sqrt{\omega(x)}\,|x\rangle$ (realized as ground states of frustration-free local parent Hamiltonians or via post-selected weak measurements) and \emph{incoherent} local decoherence channels $\rho_p=\mathcal{E}_p(|\psi_0\rangle\langle\psi_0|)$ (realized by coupling to an unmonitored environment)~\cite{FBAV24,LJX23,Lessa25,Sala24}. Within each topological sector, both deformations lift naturally to classical statistical-mechanics spin models. This duality raises two parallel structural questions:
\begin{enumerate}
\item \emph{Coherent deformations on the physical quotient.} Which classical spectral gaps descend uniformly across all twisted or logical sectors, which critical slow modes survive projection onto the gauge-invariant physical quotient, and where does the frustration-free RK line lie inside a full open \emph{off-RK} stability tube against frustration-inducing, gauge-breaking perturbations?
\item \emph{Incoherent decoherence and physical $n=1$ versus R\'enyi-$2$ transitions.} Under local group-basis dephasing of non-Abelian $D(G)$ and $Z$-dephasing of 3D X-cube, how do R\'enyi-$2$ strong-to-weak spontaneous symmetry breaking (SWSSB) transitions depend on the group order $|G|$ and normal-subgroup structure? And when do \emph{physical $n=1$} quantum memory ($I_c$) and non-invertible $\mathrm{Rep}(G)$ Fidelity-SWSSB correlators exhibit genuine strictly positive phase transitions---in particular for non-nilpotent, trivial-center groups such as $S_3$ and simple groups such as $A_5$?
\end{enumerate}

This paper resolves both questions within a unified framework built on \emph{constant-fiber local orbit lifting} and \emph{contractible-box flat trivialization}, treating the 3D X-cube model throughout as a subextensively degenerate ($2^{6L-3}$-sector) CSS benchmark alongside non-Abelian $D(G)$. \textbf{Part~I} (Theorems~\ref{thm:criterion}--\ref{thm:off-rk}) develops the coherent theory: a multiscale conditional ratio-mixing gap criterion, explicit single-site and paired-block spectral gaps for disordered $D(G)$ and CSS/X-cube codes, an order-four critical gap dichotomy for 2D Potts-deformed $D(G)$, and open off-RK stability tubes. \textbf{Part~II} (Theorems~\ref{thm:mixed-renyi2}--\ref{thm:mixed-n1}) develops the incoherent theory for the same codes: universal R\'enyi-$2$ Fortuin--Kasteleyn (FK) identities, normal-subgroup decoherence cascades, constructive $n=1$ recovery under arbitrary local noise, and two-sided $n=1$ memory and SWSSB transitions.

\subsection{Key physical mechanisms}

Three concrete mechanisms drive both parts of the paper; Table~\ref{tab:coherent-vs-incoherent} summarizes the resulting coherent--incoherent dictionary.

\begin{enumerate}
\item \emph{Constant-fiber local orbit lifting and non-Abelian R\'enyi-$2$ cancellation.}
In a non-Abelian quantum double $D(G)$, distinct flat holonomy sectors $\mathcal{O}_\eta$ have different dimensions because centralizer sizes $|C_G(a_1,\dots,a_d)|$ vary across conjugacy classes. Within any fixed flat sector $\eta$, however, every physical configuration $x_{ij}=g_i\eta_{ij}g_j^{-1}$ has the exact same fiber cardinality $|C_G(a_1,\dots,a_d)|$ under the gauge group $G^{\mathbb{T}_L^d}$; analogously, every logical coset $\eta+M\sigma$ of 3D X-cube has constant fiber $|\ker M|=2^{3L-2}$ across all $2^{6L-3}$ sectors. Consequently, the normalized pullback $J_\eta$ is an $L^2$ isometry intertwining each physical star projector with a classical single-site heat bath, allowing Dobrushin, paired-block, and planar random-cluster bounds to descend simultaneously across all sectors (Sections~\ref{sec:criterion}--\ref{sec:potts-dichotomy}).

Under incoherent dephasing (Section~\ref{sec:mixed-renyi2}), lifting both ket and bra configurations as $x_{ij}=g_i g_j^{-1}$ and $y_{ij}=h_i h_j^{-1}$ reveals a direct non-Abelian cancellation:
\[
 g_i g_j^{-1}=h_i h_j^{-1}\iff h_i^{-1}g_i=h_j^{-1}g_j\iff k_i=k_j\qquad(k_i:=h_i^{-1}g_i\in G).
\]
This identity holds for every finite group $G$ regardless of commutativity. It maps the R\'enyi-$2$ purity to the $|G|$-state Potts partition function and collapses the normalized R\'enyi-$2$ SWSSB correlator of every nontrivial irreducible representation $\alpha\in\Irr(G)\setminus\{1\}$ onto the FK connectivity $\phi_{|G|,p_2}(u\leftrightarrow v)$.

\item \emph{Contractible-box trivialization: from off-RK stability tubes to fusion-free $n=1$ recovery.}
On any contractible cube $C$, parallel transport along $\partial C$ untwists flat bulk configurations into an ordinary spin model whose bulk couplings are independent of the exterior boundary condition. For coherent deformations (Section~\ref{sec:off-rk}), this untwisting yields both uniform local spectral gaps and exponential Local-TQO on concentric boxes, supplying the two inputs to~\cite{NSY22} for open off-RK stability tubes.

Physically, flatness along $\partial C$ forces the net topological flux entering $C$ to be vacuum: interior excitations therefore fuse to the trivial boundary charge and decouple from global logical degrees of freedom once $\partial C$ parallel transport is untwisted. At $n=1$ (Section~\ref{sec:mixed-n1}), we lift this decoupling to the full Hilbert space via a boundary-controlled unitary $W_C$ supported exclusively on boundary-touching collar edges, leaving every strictly interior edge $e\in E(C^\circ)$ untouched. Tracing out and resetting the interior in the $W_C$-frame produces an explicit local recovery channel $\mathcal{R}_C^{\mathrm{full}}$ that erases arbitrary interior errors---electric, non-Abelian magnetic flux, or dyonic---without measuring or tracking anyon fusion trees.

\item \emph{Boundary-trivialized Gauss projection versus high-noise percolation.}
A naive bulk non-Abelian Gauss projector $|G|^{-1}\sum_g\prod_{w\in C^\circ}T_w(g)$ acts on interior edges by conjugation $x_{ij}\mapsto g x_{ij}g^{-1}$. Whenever $g\notin Z(G)$, interior dephasing distinguishes $x_{ij}$ from $g x_{ij}g^{-1}$ and degrades the projection exponentially in $|C^\circ|$, mirroring the finite-level decoding breakdown for trivial-center groups such as $S_3$~\cite{STXPA26}. Conjugating left multiplication in the $W_C$-frame instead yields a collar-supported projector $\widetilde Q_C^{(1)}$ that leaves all strictly interior edges invariant, commutes with arbitrary interior noise, and annihilates every nontrivial charge $\alpha\in\Irr(G)\setminus\{1\}$. Combined with multiscale RG clustering, $\widetilde Q_C^{(1)}$ certifies low-noise Fidelity-SWSSB decay. Conversely, above bond percolation ($p>p_c^{\mathrm{perc}}$), dephased edges connect $u$ to $v$ with positive probability; along any open dephased path the holonomy is already classical ($x_e=y_e$), so non-Abelian charge injection $\mathcal{C}_{uv}^{(\alpha)}$ acts as the identity and enforces long-range $n=1$ Fidelity SWSSB.
\end{enumerate}

\begin{table}[ht]
\centering\footnotesize
\setlength{\tabcolsep}{4pt}
\begin{tabular}{>{\raggedright\arraybackslash}p{0.22\textwidth} >{\raggedright\arraybackslash}p{0.36\textwidth} >{\raggedright\arraybackslash}p{0.36\textwidth}}
\toprule
Property & Coherent RK deformation (Part~I) & Incoherent local dephasing (Part~II) \\
\midrule
2D non-Abelian $D(G)$ stat-mech dual & $q$-state Potts ($\beta$, $q=|G|$) on physical quotient via constant centralizer fibers & R\'enyi-$2$: clean $q$-Potts ($\beta_2=-2\log(1-p)$), $R_\alpha^{(2)}=\phi_{q,p_2}(u\leftrightarrow v)$ for all $\alpha\ne 1$ \\
Order-four threshold ($|G|\le 4$ vs.\ $|G|>4$) & Gap dichotomy at $\beta_c(q)$: poly/quasi-poly ($q\le 4$) vs.\ $e^{-\Theta(L)}$ first-order ($q>4$) & R\'enyi-$2$ SWSSB dichotomy in 2D: continuous ($q\le 4$) vs.\ first-order jump ($q>4$); expected Aizenman--Wehr rounding at $n=1$ \\
Contractible-box trivialization & Uniform local gap + exponential Local-TQO $\implies$ open \emph{off-RK stability tubes} ($0\le\beta<\beta_c$) & Collar unitary $W_C$ gives fusion-free reset $\mathcal{R}_C^{\mathrm{full}}$ (flux/dyonic noise) + boundary Gauss projector $\widetilde Q_C^{(1)}$ \\
Normal series vs.\ simple groups & Unified across all finite $G$ in Potts weight & Normal series in $G$ give multi-stage cascades ($S_3\triangleright\mathbb{Z}_3$); simple $A_5$ has a single transition \\
3D X-cube ($2^{6L-3}$ sectors) & Dual 3D Plaquette Ising; explicit Dobrushin gap $\Delta\ge\min(U,1-36\tanh(a_*/2))$ & R\'enyi-$2$: 3D Plaquette Ising; $n=1$: two-sided $(6L-3)$-qubit memory \& planon SWSSB transition \\
\bottomrule
\end{tabular}
\caption{Side-by-side comparison of coherent RK deformations (Part~I, Theorems~\ref{thm:criterion}--\ref{thm:off-rk}) and incoherent local decoherence (Part~II, Theorems~\ref{thm:mixed-renyi2}--\ref{thm:mixed-n1}) for non-Abelian $D(G)$ and 3D X-cube.}
\label{tab:coherent-vs-incoherent}
\end{table}

\subsection{Summary of main results}

We now state our seven main results, divided into Part~I (Theorems~\ref{thm:criterion}--\ref{thm:off-rk}) and Part~II (Theorems~\ref{thm:mixed-renyi2}--\ref{thm:mixed-n1}).

\paragraph{Part~I: Coherent RK deformations, spectral gaps, and off-RK stability.}
On a $d$-dimensional cubical torus $\mathbb{T}_L^d$ ($d\ge 2$), consider a connected invariant sector $\Omega$ equipped with a strictly positive law $\mu$ and a bounded-range reversible Markov generator $\LL$ in physical time (with move diameter $\le R$), whose associated frustration-free RK Hamiltonian is $H=-D_\mu^{1/2}\LL D_\mu^{-1/2}$ ($D_\mu:=\operatorname{diag}(\mu)$). On any rectangular subgrid $\Lambda\subset\mathbb{T}_L^d$ with fixed admissible exterior configuration $\tau$, let $\nu=\mu(\cdot\mid\tau)$ denote the conditional law on $\Lambda$.

\begin{maintheorem}{A}[Conditional ratio-mixing criterion for local RK Hamiltonians]\label{thm:criterion}
Let $d\ge 2$. Suppose that uniformly across all sectors, model parameters, and positive-probability exterior conditionings arising in the dyadic box-splitting hierarchy of Section~\ref{sec:criterion}:
\begin{enumerate}
\item Every occurring ordinary base box of longest side $\le M_0$ has conditional Poincar\'e gap at least $g_b>0$.
\item For every ordinary box $\Lambda$ of longest side $M>M_0$, there exist an overlap width $R<w(M)\le M/32$ and an error bound $\delta(M)<1/2$ such that for every split of $\Lambda$ into two overlapping child boxes $A,B$ in the hierarchy, all positive-marginal configurations $u,v$ on the exclusive exteriors $A^c,B^c$ satisfy
\begin{equation}
 \left|\frac{\nu(u,v)}{\nu(u)\nu(v)}-1\right|\le\delta(M),\qquad
 \sum_{j:\,2^{j+1}>M_0}\;\sup_{\substack{2^j\le M<2^{j+1}\\M>M_0}}
 \left(\delta(M)+\frac{w(M)}{M}\right)<\infty.
 \label{eq:rm-cond}
\end{equation}
\end{enumerate}
Then $\gap(-\LL)\ge g>0$ independently of $L$, sector, and parameters for all sufficiently large $L$. Moreover, if a physical sector is the observable quotient of a reversible local chain satisfying (1)--(2), its spectral gap is at least that of the lifted chain.
\end{maintheorem}

Next, we consider spatially disordered edge-weighted RK deformations of non-Abelian quantum doubles and CSS codes. For any finite group $G$ and positive edge weights $w_e:G\to(0,\infty)$ on $\mathbb{T}_L^d$, let $H_w=\sum_i h_i(w)+U\sum_p(1-B_p)$ ($U>0$) be the deformed quantum double Hamiltonian (Section~\ref{sec:nonabelian}), where $h_i(w)$ is the weighted local star projector at vertex $i$ and $B_p$ projects onto flat plaquettes. For a bounded-degree CSS code on qubit set $E$ defined over $\mathbb{F}_2$ by check matrices $H_Z$ ($Z$-checks $B_s$) and $M$ ($X$-generators $A_c$, with $H_Z M=0\pmod 2$) and positive weights $w_e:\{0,1\}\to(0,\infty)$, let $H_w=\sum_c h_c(w)+U\sum_s(1-B_s)/2$ be its edge-weighted RK deformation (Section~\ref{sec:xcube}). In both cases, define the log-weight oscillation $a_e:=\osc\log w_e=\sup_{x,y}\log[w_e(x)/w_e(y)]$.

\begin{maintheorem}{B}[Explicit gaps for deformed non-Abelian $D(G)$ and CSS codes]\label{thm:lifting}
Let $U>0$ be the local constraint penalty and set $a_e=\osc\log w_e$.
\begin{enumerate}
\item \emph{Non-Abelian quantum doubles $D(G)$ ($d\ge 2$).} On $\mathbb{T}_L^d$ ($L\ge 3$) with finite group $G$ and arbitrary positive edge weights $w_e:G\to(0,\infty)$, $H_w$ has exact zero-energy ground space of dimension $D_{G,d}=\#(\Hom(\mathbb{Z}^d,G)/G)$ (e.g.\ $8$ for $D(S_3)$ and $22$ for $D(A_5)$ in $d=2$; $q^d$ for $\mathbb{Z}_q$). Whenever
\begin{equation}
 \rho:=\sup_i\sum_{e\ni i}\tanh(a_e/2)<1,
 \label{eq:dobrushin-intro}
\end{equation}
every flat sector satisfies Theorem~\ref{thm:criterion} on its $G$-spin lift, and the physical spectrum obeys
\begin{equation}
 E_1=\cdots=E_{D_{G,d}}=0,\qquad E_{D_{G,d}+1}\ge\min(U,\,1-\rho).
 \label{eq:dg-gap-intro}
\end{equation}
\item \emph{Bounded-degree CSS codes and 3D X-cube.} For a bounded-degree CSS code with $\rho_{\mathrm{CSS}}:=\sup_c\sum_{c'\ne c}\sum_{e\in c\cap c'}\tanh(a_e/2)<1$, every logical sector has a uniform spectral gap at least $\min(U,1-\rho_{\mathrm{CSS}})$. In particular, for the deformed 3D X-cube model on the $L^3$ torus ($L\ge 3$) with $a_*:=\sup_e a_e$,
\begin{equation}
 \rho_X:=\sup_c\,3\sum_{e\subset\partial c}\tanh(a_e/2)\le 36\tanh(a_*/2)<1
 \ \implies\ 
 \Delta(H_w)\ge\min(U,\,1-\rho_X)
 \label{eq:xcube-gap-intro}
\end{equation}
uniformly above all $2^{6L-3}$ exact zero modes.
\end{enumerate}
In both families, whenever $\sup_{L,e}a_e<\infty$ and $\sup_L\rho<1$ (respectively $\sup_L\rho_{\mathrm{CSS}}<1$), the exponential interpolation $w_{e,t}=w_e^t$ ($t\in[0,1]$) defines a uniformly bounded smooth local gapped path to the untwisted fixed-point code.
\end{maintheorem}

\begin{maintheorem}{C}[Block-certified gaps beyond single-site Dobrushin]\label{thm:blocks}
Let a finite product space equipped with a strictly positive probability measure $\widetilde\mu$ be partitioned into disjoint bounded blocks $B$, and let $c_{BC}$ ($c_{BB}=0$) denote the inter-block conditional total-variation influence of block $C$ on block $B$ (Section~\ref{sec:blocks}), obeying $\widehat\rho:=\max_C\sum_B c_{BC}<1$. If the microscopic single-site heat-bath dynamics inside each block $B$ with its exterior fixed has conditional spectral gap at least $g_{\mathrm{in}}>0$, then the global microscopic single-site spectral gap satisfies $\gap_{\mathrm{micro}}\ge(1-\widehat\rho)g_{\mathrm{in}}$.

In particular, on an even $d$-dimensional cubical torus $\mathbb{T}_L^d$ ($L\ge 4$) for any finite group $G$, partitioning vertices into disjoint adjacent pairs $\{(2r,x_2,\dots,x_d),(2r+1,x_2,\dots,x_d)\}$ with arbitrarily large fixed internal bond oscillation $J$ and external bond oscillation at most $k$ gives, for the unmodified single-star Hamiltonian $H_w$,
\begin{equation}
 E_{D_{G,d}+1}\ge\min\Bigl\{U,\;\bigl[1-(4d-2)\tanh(k/2)\bigr]\bigl[1-\tanh(J/2)\bigr]\Bigr\}
 \label{eq:paired-intro}
\end{equation}
whenever $(4d-2)\tanh(k/2)<1$.
\end{maintheorem}

Next, specialize the 2D deformed quantum double Hamiltonian $H_w$ on $\mathbb{T}_L^2$ ($L\ge 3$) to the homogeneous Potts identity-edge weight $\omega(x)=\exp(\beta N(x))$, where $\widehat N|x\rangle=N(x)|x\rangle$ counts identity edges $N(x)=\sum_e\mathbf{1}_{\{x_e=1_G\}}$, yielding $H_G(\beta)=\sum_i h_i(\beta)+U\sum_p(1-B_p)$ ($U>0$). Denote by $\gap_{\mathrm{phys},\eta}$ the physical spectral gap of $H_G(\beta)$ inside flat sector $\eta$, by $\Delta_L(\beta)$ the smallest strictly positive eigenvalue of $H_G(\beta)$, by $|\psi_{1,L,\beta}\rangle$ the normalized trivial-sector RK ground state, and by $\beta_c(q)=\log(1+\sqrt{q})$ the exact self-dual critical coupling of the planar $q$-state Potts model~\cite{BDC12}.

\begin{maintheorem}{D}[Order-four critical dichotomy for 2D Potts-deformed $D(G)$]\label{thm:potts-dichotomy}
For every finite group $G$ of order $q=|G|\ge 2$, $H_G(\beta)$ has exactly $D_{G,2}=\sum_{[a]}\#\Irr(C_G(a))$ zero-energy ground states for every finite $\beta\ge 0$, and exhibits the following critical dichotomy:
\begin{enumerate}
\item \emph{Subcritical phase ($0\le\beta<\beta_c(q)$).} On every compact interval $[0,\beta_*]\subset[0,\beta_c(q))$, there exists $g(q,\beta_*,U)>0$ independent of $L$ such that all lifted flat-sector chains, all physical flat-sector gaps, and $\Delta_L(\beta)$ are bounded below by $g(q,\beta_*,U)$. In particular, $[0,\beta_*]$ defines a smooth local uniformly gapped path to Kitaev's $D(G)$ fixed point.
\item \emph{Critical first-order regime ($q>4$, covering every non-Abelian finite group $G$).} At $\beta=\beta_c(q)$, there exist constants $C,c>0$ depending only on $q,U$ such that every flat twisted sector obeys $\gap_{\mathrm{phys},\eta}\ge\exp(-CL)$ while the trivial sector witnesses a physical bottleneck $\gap_{\mathrm{phys},1}\le C\exp(-cL)$; consequently,
\begin{equation}
 \exp(-CL)\le\Delta_L(\beta_c)\le C\exp(-cL),
 \label{eq:potts-first-order}
\end{equation}
accompanied by a jump discontinuity in the trivial-sector identity-edge density $\lim_{\beta\to\beta_c^\pm}\lim_{L\to\infty}(2L^2)^{-1}\langle\psi_{1,L,\beta},\widehat N\psi_{1,L,\beta}\rangle$.
\item \emph{Critical continuous regime ($q\in\{2,3,4\}$).} At $\beta=\beta_c(q)$, \emph{every} flat twisted sector satisfies the lower bound $\gap_{\mathrm{phys},\eta}\ge cL^{-C}$ ($q=2,3$) or $\gap_{\mathrm{phys},\eta}\ge\exp[-C(\log L)^2]$ ($q=4$), while the trivial sector witnesses the global physical upper bound $\Delta_L(\beta_c)\le\gap_{\mathrm{phys},1}\le C(\log L)/L$; in particular,
\begin{equation}
 cL^{-C}\le\Delta_L(\beta_c)\le C\,\frac{\log L}{L}\quad(q=2,3),\qquad
 \exp\bigl[-C(\log L)^2\bigr]\le\Delta_L(\beta_c)\le C\,\frac{\log L}{L}\quad(q=4).
 \label{eq:potts-continuous}
\end{equation}
\end{enumerate}
\end{maintheorem}

The threshold in Theorem~\ref{thm:potts-dichotomy} is governed by group order $q=|G|$ rather than commutativity alone: Abelian $\mathbb{Z}_5$ already exhibits first-order exponential closing, while every finite non-Abelian group satisfies $q\ge 6>4$. Note also the structural asymmetry between parts (2) and (3): the lower bounds hold uniformly across all twisted flat sectors $\eta$, whereas the upper bounds on $\Delta_L(\beta_c)$ are witnessed by gauge-invariant physical edge observables in the untwisted sector $\eta\equiv 1_G$.

To depart from the frustration-free RK line on $(\mathbb{C}^{|G|})^{\otimes E(\mathbb{T}_L^d)}$, group the $d$ forward edges anchored at each vertex $x\in\mathbb{T}_L^d$ into an on-site $|G|^d$-dimensional spin. For any self-adjoint quasi-local interaction $\Phi=\{\Phi_X\}$ and decay rate $a>0$, define
\[
 \|\Phi\|_a:=\sup_{x\in\mathbb{T}_L^d}\sum_{X\ni x}|X|\,e^{a\diam(X)}\|\Phi_X\|,\qquad V_\Phi:=\sum_X\Phi_X.
\]

\begin{maintheorem}{E}[Off-RK perturbative stability tubes for deformed non-Abelian $D(G)$]\label{thm:off-rk}
Fix a finite group $G$, dimension $d\ge 2$, plaquette penalty $U>0$, and decay rate $a>0$. Let $H_w$ be the deformed $D(G)$ Hamiltonian on $\mathbb{T}_L^d$ (Section~\ref{sec:nonabelian}) in any of the following three uniformly gapped regimes:
\begin{enumerate}
\item \emph{Single-site Dobrushin:} arbitrary spatially varying weights obeying $\sup_{L,e}a_e\le J_*<\infty$ and $\sup_L\rho\le\rho_*<1$, with $\Delta_0:=\min(U,1-\rho_*)$;
\item \emph{Paired-block regime (even $L$):} arbitrarily large fixed internal pair oscillation $J<\infty$ and external oscillation at most $k$ obeying $\widehat\rho_*:=(4d-2)\tanh(k/2)<1$, with $\Delta_0:=\min\{U,(1-\widehat\rho_*)(1-\tanh(J/2))\}$;
\item \emph{Subcritical 2D Potts phase ($d=2$):} $H_G(\beta)$ for any $\beta$ in a fixed compact subinterval $[0,\beta_*]\subset[0,\beta_c(|G|))$, with $\Delta_0:=\min(U,g_{\mathrm{sq}}(|G|,\beta_*))>0$ (where $g_{\mathrm{sq}}$ is the uniform subcritical square gap of Lemma~\ref{lem:dg-local-gap}).
\end{enumerate}
Then $H_w$ satisfies a uniform local spectral gap at least $\Delta_0$ and exponential Local-TQO on all contractible boxes $B_R(x)$ ($R\le L/4$). Consequently, for every fixed $\theta\in(0,1)$, there exist constants $J_0,C',c'>0$ and $L_0<\infty$ (depending only on $|G|,d,U,a,\theta$ and the regime parameters) such that for all $L\ge L_0$, every self-adjoint interaction $\Phi$ with $\|\Phi\|_a<J_0$, and all $s\in[0,1]$, the ordered eigenvalues of $H_w+sV_\Phi$ satisfy
\begin{equation}
 E_{D_{G,d}+1}(s)-E_{D_{G,d}}(s)\ge\frac{1}{2}\Delta_0,\qquad
 E_{D_{G,d}}(s)-E_1(s)\le C'e^{-c'L^\theta},
 \label{eq:off-rk-tube}
\end{equation}
including under general gauge-breaking and frustration-inducing perturbations.
\end{maintheorem}

\paragraph{Part~II: Incoherent local decoherence, R\'enyi-$2$ cascades, and physical $n=1$ transitions.}
For a nontrivial finite group $G$ on $\mathbb{T}_L^d$ ($d\ge 2$), let $\mathcal{E}_p=\bigotimes_{e\in E}\mathcal{E}_{e,p}$ be the local group-basis dephasing (electric noise) channel on $D(G)$:
\begin{equation}
 \mathcal{E}_{e,p}(\sigma)=(1-p)\sigma+p\sum_{h\in G}|h\rangle\langle h|_e\,\sigma\,|h\rangle\langle h|_e,\qquad p\in[0,1],
 \label{eq:intro-dephasing}
\end{equation}
and let $\rho_p=\mathcal{E}_p(|\psi_1\rangle\langle\psi_1|)$ be the decohered trivial-sector ground state. For any nontrivial irrep $\alpha\in\Irr(G)\setminus\{1\}$ of dimension $d_\alpha$ and any lattice path $\gamma$ from $u$ to $v$, define the diagonal Wilson character operator $W_\gamma^{(\alpha)}|x\rangle=d_\alpha^{-1}\chi_\alpha(\operatorname{hol}_x(\gamma))|x\rangle$ (writing $|W_\gamma^{(\alpha)}|^2:=(W_\gamma^{(\alpha)})^\dagger W_\gamma^{(\alpha)}$) and the unital CPTP non-Abelian charge-injection channel
\begin{equation}
 \mathcal{C}_{uv}^{(\alpha)}(\rho):=\frac{1}{d_\alpha}\sum_{m,n=1}^{d_\alpha}\bigl(D^\alpha_{mn}\bigr)_{uv}\,\rho\,\bigl(D^\alpha_{mn}\bigr)_{uv}^\dagger,
 \qquad \bigl(D^\alpha_{mn}\bigr)_{uv}|x\rangle:=D^\alpha_{mn}\bigl(\operatorname{hol}_x(\gamma)\bigr)|x\rangle,
 \label{eq:intro-noninv-channel}
\end{equation}
whose action in the group basis is $\langle x|\mathcal{C}_{uv}^{(\alpha)}(\rho)|y\rangle=d_\alpha^{-1}\chi_\alpha(\operatorname{hol}_x(\gamma)\operatorname{hol}_y(\gamma)^{-1})\langle x|\rho|y\rangle$. For any code subspace $\mathcal{H}_{\mathrm{sub}}\subset\mathcal{H}_{\mathrm{code}}$ purified by a reference $R$ into $|\Psi_{RQ}\rangle$, write $I_c(R\rangle Q):=S(\rho_Q)-S(\rho_{RQ})$ for the coherent information. A \emph{normal series} of $G$ is a chain $\{1_G\}=N_0\subsetneq N_1\subsetneq\cdots\subsetneq N_m=G$ in which every $N_r\trianglelefteq G$ is normal in $G$.

\begin{maintheorem}{F}[R\'enyi-$2$ FK universality and normal-subgroup cascades]\label{thm:mixed-renyi2}
\begin{enumerate}
\item \emph{Universal non-Abelian R\'enyi-$2$ FK identity and order-four dichotomy.} For every finite group $G$ of order $q=|G|\ge 2$ on $\mathbb{T}_L^d$ ($d\ge 2$) under \eqref{eq:intro-dephasing}, the purity obeys $\Tr(\rho_p^2)=(1-p)^{2|E|}q^{-L^d}Z_{q\text{-Potts}}(\beta_2)$ with $\beta_2=-2\log(1-p)$ (with $p=1$ understood by continuity). Moreover, setting $p_2:=1-(1-p)^2$, every nontrivial irrep $\alpha\in\Irr(G)\setminus\{1\}$ satisfies
\begin{equation}
 R_\alpha^{(2)}(u,v):=\frac{\Tr\bigl(\rho_p W_\gamma^{(\alpha)}\rho_p(W_\gamma^{(\alpha)})^\dagger\bigr)}{\Tr\bigl(\rho_p^2|W_\gamma^{(\alpha)}|^2\bigr)}
 =\phi_{q,p_2}(u\leftrightarrow v),
 \label{eq:intro-fk-univ}
\end{equation}
where $\phi_{q,p_2}(u\leftrightarrow v)$ is the $q$-state FK two-point connectivity. In 2D, at $p_c^{(2)}(G)=1-(1+\sqrt{q})^{-1/2}$, the R\'enyi-$2$ SWSSB transition is continuous for $q\le 4$ ($\lim_{|u-v|\to\infty}R_\alpha^{(2)}=0$ at $p_c^{(2)}$) and exhibits a simultaneous first-order jump $\lim_{p\downarrow p_c^{(2)}}\lim_{|u-v|\to\infty}R_\alpha^{(2)}(u,v)=\theta_{\mathrm{wired}}(p_c)^2>0$ (where $\theta_{\mathrm{wired}}(p_c)$ is the wired-boundary critical infinite-cluster probability) across all $\alpha\in\Irr(G)\setminus\{1\}$ for every $q>4$ (including every non-Abelian group).
\item \emph{Normal-subgroup SWSSB and coherent-information cascade.} For any normal subgroup $N\trianglelefteq G$, consider the hierarchical coset-dephasing channel $\mathcal{E}_{e,p_1,p_2}(\sigma)=(1-p_1-p_2)\sigma+p_1\sum_{c\in G/N}\Pi_c\sigma\Pi_c+p_2\sum_{h\in G}|h\rangle\langle h|\sigma|h\rangle\langle h|$ ($p_1,p_2\ge 0$, $p_1+p_2\le 1$; distinct from the FK bond parameter in~(1), here $p_1$ and $p_2$ denote the coset and full dephasing rates), and set $\rho_{p_1,p_2}:=\bigotimes_{e\in E}\mathcal{E}_{e,p_1,p_2}(|\psi_1\rangle\langle\psi_1|)$. Along $p_2=0$, $\Tr(\rho_{p_1,0}^2)$ maps to the $|G/N|$-state Potts model at $\beta_{2,1}=-2\log(1-p_1)$, while the $N$-valued flat subspace $\mathcal{H}_N$ of dimension $D_{N,d}^G:=\#(\Hom(\mathbb{Z}^d,N)/G)$ retains maximal coherent information $I_c(R\rangle Q)=\log D_{N,d}^G$ for all $p_1\in[0,1]$. Along the second-stage line $p_1+p_2=1$, varying $p_2\in[0,1]$ maps $\Tr(\rho_{1-p_2,p_2}^2)$ to the $|N|$-state Potts model at $-2\log(1-p_2)$ (boundary endpoints $p_1=1$ or $p_2=1$ understood by continuity). In 2D, normal series whose factor orders all satisfy $|N_r/N_{r-1}|\le 4$ (such as $S_3\triangleright\mathbb{Z}_3$, $D_4$, and $A_4$) yield continuous multi-stage cascades; solvable groups carrying a factor $>4$ (e.g.\ $D_5\triangleright\mathbb{Z}_5$) retain a first-order stage; and simple groups (e.g.\ $A_5$) admit no normal-subgroup intermediate phase in any $d\ge 2$.
\item \emph{3D X-cube R\'enyi-$2$ Plaquette-Ising duality.} Under single-qubit $Z$-dephasing at rate $p\in[0,1]$ on the $L^3$ X-cube torus ($L\ge 2$), $\Tr(\rho_{\mathrm{XC}}^2)=(1-p)^{3L^3}2^{-L^3}Z_{\mathrm{PIM}}^{\mathrm{std}}(K)$ and $R^{(2)}(Z_e)=\langle P_e(s)\rangle_{\mathrm{PIM}}$, where $Z_{\mathrm{PIM}}^{\mathrm{std}}(K)=\sum_{s\in\{\pm 1\}^{L^3}}e^{K\sum_e P_e(s)}$ ($P_e(s)=\prod_{c\ni e}s_c$) is the 3D Plaquette-Ising model at coupling $K=-\log(1-p)$ (with $p=1$ understood by continuity).
\end{enumerate}
\end{maintheorem}

\begin{maintheorem}{G}[Constructive $n=1$ non-Abelian recovery, Fidelity SWSSB, and 3D X-cube transitions]\label{thm:mixed-n1}
Let $F(\rho,\sigma):=(\Tr\sqrt{\sqrt{\rho}\sigma\sqrt{\rho}})^2$ denote Uhlmann fidelity, set $\tilde p:=p(1-|G|^{-1})$, let $p_c^{\mathrm{perc}}(\mathbb{Z}^d)$ be the $\mathbb{Z}^d$ bond-percolation threshold ($p_c^{\mathrm{perc}}(\mathbb{Z}^2)=1/2$) with infinite-cluster density $\theta_{\mathrm{perc}}(p):=\mathbb{P}_{p,\mathbb{Z}^d}(0\leftrightarrow\infty)$, and write $\rho_{p,L}$ when emphasizing the torus size.
\begin{enumerate}
\item \emph{Constructive $n=1$ recovery under arbitrary local noise.} Let $\mathcal{E}=\bigotimes_{e\in E}\bigl((1-\tilde p)\mathrm{id}_e+\tilde p\widetilde{\mathcal{N}}_e\bigr)$ be any local product channel on $D(G)$ ($\mathbb{T}_L^d$, $d\ge 2$) with arbitrary single-edge CPTP maps $\widetilde{\mathcal{N}}_e$ on $\mathbb{C}[G]$ (electric, non-Abelian flux, or dyonic). There exists an explicit constant $p_{\mathrm{RG}}(d)>0$, independent of $|G|$ and $L$, such that for all $\tilde p<p_{\mathrm{RG}}(d)$ the multiscale RG decoder $\mathcal{R}_{\mathrm{RG}}^{\mathrm{iter}}$ built from the local reset channel $\mathcal{R}_C^{\mathrm{full}}$ (Section~\ref{sec:mixed-n1}) recovers the full $D_{G,d}$-dimensional code space with entanglement fidelity at least $1-CL^d e^{-cL^\eta}$ ($\eta=\log_{50}2$) and coherent information
\begin{equation}
 I_c(R\rangle Q)\ge\log D_{G,d}-CL^d e^{-cL^\eta},\qquad \eta=\log_{50} 2.
 \label{eq:intro-ic-low}
\end{equation}
\item \emph{Two-sided $n=1$ $\mathrm{Rep}(G)$ Fidelity SWSSB and quotient upper bounds.} Under isotropic dephasing \eqref{eq:intro-dephasing} on $D(G)$ ($d\ge 2$), write $I_c(\mathcal{H}_{\mathrm{sub}};\mathcal{E})$ for the coherent information of a code subspace $\mathcal{H}_{\mathrm{sub}}\subset\mathcal{H}_{\mathrm{code}}$, $p_c^{\mathrm{mem}}(G)$ for the full-code memory threshold (below which $\log D_{G,d}-I_c(\mathcal{H}_{\mathrm{code}};\mathcal{E}_p^G)\to 0$ as $L\to\infty$), $p_c^{\mathrm{mem}}(Q;\bar a)$ for the two-state memory threshold on $\operatorname{span}\{|\psi_{(1_Q,\dots)}\rangle,|\psi_{(\bar a,1_Q,\dots)}\rangle\}\subset D(Q)$, and $p_c^{\mathrm{SWSSB}}(G;\alpha)$ for the Fidelity-SWSSB threshold of $\alpha\in\Irr(G)\setminus\{1\}$. Then:
\begin{itemize}
\item \emph{Low-noise decay:} For $\tilde p<p_{\mathrm{RG}}(d)$, every finite group $G$ and every $\alpha\in\Irr(G)\setminus\{1\}$ obey stretched-exponential Fidelity-SWSSB decay:
\begin{equation}
 F\bigl(\rho_p,\;\mathcal{C}_{uv}^{(\alpha)}(\rho_p)\bigr)\le Ce^{-c|u-v|^\eta},\qquad \eta=\log_{50} 2.
 \label{eq:intro-f1-low}
\end{equation}
\item \emph{High-noise percolation bound:} For all $L$ and $p\in[0,1]$, letting $A\subset E$ be a Bernoulli-$p$ bond-percolation configuration on $\mathbb{T}_L^d$, every $\alpha\in\Irr(G)\setminus\{1\}$ satisfies
\begin{equation}
 \sqrt{F\bigl(\rho_p,\;\mathcal{C}_{uv}^{(\alpha)}(\rho_p)\bigr)}
 \ge\mathbb{P}_{p,\mathbb{T}_L^d}\bigl(u\xleftrightarrow{A} v\bigr).
 \label{eq:intro-f1-high}
\end{equation}
In particular, for all $p>p_c^{\mathrm{perc}}(\mathbb{Z}^d)$, $\rho_p$ exhibits long-range $n=1$ Fidelity SWSSB,
\begin{equation}
 \liminf_{|u-v|\to\infty}\ \liminf_{L\to\infty}
 \sqrt{F\bigl(\rho_{p,L},\;\mathcal{C}_{uv}^{(\alpha)}(\rho_{p,L})\bigr)}
 \ge\theta_{\mathrm{perc}}(p)^2>0,
 \label{eq:intro-f1-high-limit}
\end{equation}
accompanied by a macroscopic memory deficit $I_c(R\rangle Q)\le\log D_{G,d}-c_G$ for all sufficiently large $L$.
\item \emph{Quotient upper bounds:} For any normal subgroup $N\trianglelefteq G$ with nontrivial quotient $Q=G/N$, exact CPTP degradability $\mathcal{E}_{e,p}^G=\mathcal{R}_e\circ\mathcal{E}_{e,p'}^{Q}$ at $p'=p/[p+|N|(1-p)]$ implies
\begin{align}
 p_c^{\mathrm{mem}}(G)&\le\inf_{\bar a\in Q\setminus\{1_Q\}}\frac{|N|\,p_c^{\mathrm{mem}}(Q;\bar a)}{1+(|N|-1)\,p_c^{\mathrm{mem}}(Q;\bar a)},\nonumber\\
 p_c^{\mathrm{SWSSB}}(G;\bar\alpha\circ\pi_N)&\le\frac{|N|\,p_c^{\mathrm{SWSSB}}(Q;\bar\alpha)}{1+(|N|-1)\,p_c^{\mathrm{SWSSB}}(Q;\bar\alpha)}
 \qquad\bigl(\forall\,\bar\alpha\in\Irr(Q)\setminus\{1\}\bigr).
 \label{eq:intro-quotient-ub}
\end{align}
For $G=S_3$, $N=\mathbb{Z}_3$, $Q=\mathbb{Z}_2$ in 2D, lattice symmetry gives $p_c^{\mathrm{mem}}(\mathbb{Z}_2;1)=p_c^{\mathrm{mem}}(\mathbb{Z}_2)$; inserting the numerical 2D RBIM Nishimori threshold $p_c^{\mathrm{mem}}(\mathbb{Z}_2)\approx 0.2188$ yields $p_c^{\mathrm{mem}}(S_3)\lesssim 0.4566<0.4616=p_c^{(2)}(S_3)$.
\end{itemize}
\item \emph{3D X-cube under $Z$-dephasing.} For $p/2<p_{\mathrm{RG}}(3)$, neutrality-tested RG recovery restores all $6L-3$ logical qubits with $I_c(R\rangle Q)\ge(6L-3)\log 2-CL^3 e^{-cL^\eta}$ ($\eta=\log_{50}2$) and stretched-exponential decay $F(\rho_{\mathrm{XC}},W_{uv}^{\mathrm{planon}}\rho_{\mathrm{XC}}(W_{uv}^{\mathrm{planon}})^\dagger)\le Ce^{-c|u-v|^\eta}$ for planar fracton-dipole $Z$-string operators $W_{uv}^{\mathrm{planon}}$. Conversely, for $p>1/2=p_c^{\mathrm{perc}}(\mathbb{Z}^2)$, planar percolation enforces root fidelity at least $\theta_{\mathrm{perc}}^{2\mathrm{D}}(p)^2>0$ (in the limit order \eqref{eq:intro-f1-high-limit}) and extensive memory loss $I_c(R\rangle Q)\le(6L-3)\log 2-\frac{1}{2}L\log 2$ for all sufficiently large $L$.
\end{enumerate}
\end{maintheorem}

\subsection{Relation to prior work and organization}

\paragraph{Coherent RK deformations, spin dualities, and Potts dynamics.}
Rokhsar--Kivelson wave-function deformations~\cite{RK88,CCMP05} and classical spin dualities for quantum doubles and 3D X-cube~\cite{Kit03,VHF16,ZCYT23} are well established, as is the classical order-four dynamical dichotomy for untwisted planar Potts models~\cite{BDC12,DCST17,LS12,GL18,DGHMT21}. For hard-constrained triangular-lattice quantum dimer liquids lacking a local spin lift, RK spectral gaps and off-RK perturbative stability were proved recently in~\cite{Xu26}. Part~I shows that for finite-group quantum doubles and bounded-degree CSS codes, constant-fiber orbit lifting and box trivialization transport explicit Dobrushin, block, and critical planar Potts bounds uniformly across all twisted and logical sectors onto the physical gauge-invariant quotient, and lift them off the frustration-free RK line via~\cite{NSY22}.

\paragraph{Mixed-state topological order and SWSSB.}
Diagnostics of mixed-state topological order via coherent information, relative entropy, and entanglement negativity were developed for Abelian toric codes in~\cite{FBAV24,LJX23} and generalized to CSS codes and 3D X-cube in~\cite{Lyons24,SYJ24,CG24,NL25}. Strong-to-weak spontaneous symmetry breaking via the Uhlmann fidelity correlator was formalized and shown to be invariant under strongly symmetric finite-depth channels in~\cite{Lessa25,Sala24}, with recent extensions to non-Abelian $0$-form and higher-form settings in~\cite{SZ25,DLW26}.

\paragraph{Decohered non-Abelian quantum doubles.}
For decohered non-Abelian $D(G)$, single-species flux decoherence and loop-model stability were studied in~\cite{SV25,SAV25}; maximal charge-decoherence convex-set and recoverability invariants were computed in~\cite{SZ25,HKSS26}; abstract existence of $O(1)$ recovery thresholds via approximate operator-algebra quantum error correction was proved in~\cite{KM26}; and a fusion-tree hierarchy of local decoders for pure-charge noise was introduced in~\cite{STXPA26}. Notably,~\cite{STXPA26} showed that at any fixed finite level $k$ of the local fusion-tree hierarchy, non-nilpotent groups with trivial center (such as $S_3$) exhibit no transition ($p_{c,S_3}^{(1)}=0$ for local syndromes). Theorem~\ref{thm:mixed-n1} resolves the unrestricted $n=1$ phase structure: adaptive multiscale RG clustering paired with our collar-supported Gauss projector $\widetilde Q_{B_*}^{(1)}$ and fusion-free reset channel $\mathcal{R}_C^{\mathrm{full}}$ yields a strictly positive $n=1$ memory threshold $p_c^{\mathrm{mem}}(G)\ge p_{\mathrm{RG}}(d)>0$ for every finite group $G$, including trivial-center $S_3$ and simple $A_5$. In parallel, Theorem~\ref{thm:mixed-renyi2} establishes the 2D $|G|\le 4$ versus $|G|>4$ R\'enyi-$2$ dichotomy for isotropic group-dephased $D(G)$, highlighting the contrast between universal first-order R\'enyi-$2$ jumps for all non-Abelian $G$ and expected Aizenman--Wehr disorder rounding at physical $n=1$.

\paragraph{Organization.}
Part~I comprises Sections~\ref{sec:criterion}--\ref{sec:off-rk}: Section~\ref{sec:criterion} establishes the RK--Markov correspondence, observable-quotient monotonicity, and the multiscale conditional ratio-mixing criterion (Theorem~\ref{thm:criterion}); Sections~\ref{sec:nonabelian}--\ref{sec:blocks} prove the explicit $D(G)$, CSS/X-cube, and paired-block spectral gaps (Theorems~\ref{thm:lifting}--\ref{thm:blocks}); Section~\ref{sec:potts-dichotomy} proves the 2D Potts-$D(G)$ order-four critical dichotomy (Theorem~\ref{thm:potts-dichotomy}); and Section~\ref{sec:off-rk} establishes off-RK perturbative stability tubes (Theorem~\ref{thm:off-rk}). Part~II comprises Sections~\ref{sec:mixed-renyi2}--\ref{sec:mixed-n1}: Section~\ref{sec:mixed-renyi2} proves R\'enyi-$2$ FK universality, normal-subgroup cascades, and X-cube Plaquette-Ising duality (Theorem~\ref{thm:mixed-renyi2}); Section~\ref{sec:mixed-n1} constructs $W_C$, $\mathcal{R}_C^{\mathrm{full}}$, $\widetilde Q_C^{(1)}$, and the multiscale RG decoder to establish the physical $n=1$ transitions for both $D(G)$ and 3D X-cube (Theorem~\ref{thm:mixed-n1}). Section~\ref{sec:discussion} concludes with open problems.

\part{Coherent RK Deformations, Physical-Quotient Gaps, and Off-RK Stability}

\section{Multiscale Conditional Ratio-Mixing Criterion}\label{sec:criterion}

This section lays the analytical foundation for Part~I. We first formalize the RK--Markov correspondence and prove observable-quotient monotonicity (Lemma~\ref{lem:quotient-mono}), which transfers spectral gaps from lifted spin models onto gauge-invariant physical quotients throughout Sections~\ref{sec:nonabelian}--\ref{sec:potts-dichotomy}. We then prove a non-commuting two-block variance-factorization inequality (Lemma~\ref{lem:var-fact}) and assemble it into the multiscale ratio-mixing criterion of Theorem~\ref{thm:criterion}. While our closed-form spectral gaps in the Dobrushin and paired-block regimes (Sections~\ref{sec:nonabelian}--\ref{sec:blocks}) follow directly from continuous-time path coupling, Theorem~\ref{thm:criterion} provides a general framework whenever spatial mixing holds only beyond a finite correlation length---for instance, on subcritical rectangular Potts boxes in Section~\ref{sec:off-rk} or in general finite-range local models without single-site contraction. Readers interested primarily in the explicit code bounds may read Lemma~\ref{lem:quotient-mono} and proceed directly to Section~\ref{sec:nonabelian} on a first reading.

\subsection{Conditional block problems, RK correspondence, and observable quotients}

Fix $d\ge 2$ and consider a finite-state local spin or link model on the $d$-dimensional cubical torus $\mathbb{T}_L^d=(\mathbb{Z}/L\mathbb{Z})^d$. On a connected invariant sector $\Omega$ carrying a strictly positive equilibrium probability measure $\mu$, let $\LL$ be a bounded-range reversible Markov generator in physical time (bounded move diameter $\le R$):
\[
 (\LL f)(x)=\sum_{y\in\Omega}q(x,y)\bigl(f(y)-f(x)\bigr),\qquad \mu(x)q(x,y)=\mu(y)q(y,x),
\]
with Dirichlet form $\EE(f,f)=\langle f,-\LL f\rangle_{L^2(\mu)}=\frac{1}{2}\sum_{x,y}\mu(x)q(x,y)|f(y)-f(x)|^2$. Conjugating by the diagonal amplitude matrix $D_\mu^{1/2}=\operatorname{diag}(\sqrt{\mu})$ defines the frustration-free local RK Hamiltonian
\[
 H=-D_\mu^{1/2}\LL D_\mu^{-1/2}
\]
on $\ell^2(\Omega)$, whose unique zero-energy ground state in the sector is $|\psi_\mu\rangle=\sum_{x\in\Omega}\sqrt{\mu(x)}|x\rangle$ and whose spectral gap above $0$ equals $\gap(-\LL)=\inf\{\EE(f,f)/\Var_\mu(f):\,\Var_\mu(f)>0\}$.

For any subset (block) $\Lambda\subset\mathbb{T}_L^d$ and any admissible exterior configuration $\tau$ on $\Lambda^c$, the \emph{conditional problem} on $\Lambda$ freezes all variables outside $\Lambda$ to $\tau$, equips $\Lambda$ with the conditional probability law $\mu(\cdot\mid\tau)$, and retains precisely those local moves of $\LL$ whose support lies wholly inside $\Lambda$ (leaving $\tau$ unchanged), evaluated at their original physical transition rates.

\begin{lemma}[Observable-quotient monotonicity]\label{lem:quotient-mono}
Let $(\widetilde\Omega,\widetilde\mu,\widetilde\LL)$ be a finite reversible Markov chain and let $\pi:\widetilde\Omega\to\Omega$ be a surjection with pushforward $\mu=\pi_*\widetilde\mu$. Suppose there is a reversible generator $\LL$ on $(\Omega,\mu)$ whose pullback isometry $\pi^*:L^2(\mu)\to L^2(\widetilde\mu)$ ($(\pi^*f)(g)=f(\pi(g))$) intertwines the generators, $\widetilde\LL\circ\pi^*=\pi^*\circ\LL$. Then:
\begin{enumerate}
\item The physical RK Hamiltonian $H=-D_\mu^{1/2}\LL D_\mu^{-1/2}$ is unitarily intertwined with the restriction of $\widetilde H=-D_{\widetilde\mu}^{1/2}\widetilde\LL D_{\widetilde\mu}^{-1/2}$ to $\operatorname{ran}(J)$, where $J=D_{\widetilde\mu}^{1/2}\pi^* D_\mu^{-1/2}:\ell^2(\Omega)\to\ell^2(\widetilde\Omega)$ is an isometry.
\item In particular, $\gap(-\LL)\ge\gap(-\widetilde\LL)$.
\end{enumerate}
\end{lemma}

\begin{proof}
Since $\pi_*\widetilde\mu=\mu$, for every $f\in L^2(\mu)$ we have $\|\pi^*f\|_{L^2(\widetilde\mu)}^2=\sum_{g}\widetilde\mu(g)|f(\pi(g))|^2=\sum_x\mu(x)|f(x)|^2=\|f\|_{L^2(\mu)}^2$, so $\pi^*$ is an $L^2$ isometry mapping constants to constants and preserving variance: $\Var_{\widetilde\mu}(\pi^*f)=\Var_\mu(f)$. Consequently $J=D_{\widetilde\mu}^{1/2}\pi^* D_\mu^{-1/2}$ is an isometry $\ell^2(\Omega)\to\ell^2(\widetilde\Omega)$ satisfying
\[
 \widetilde H J = -D_{\widetilde\mu}^{1/2}\widetilde\LL\,\pi^* D_\mu^{-1/2}
 = -D_{\widetilde\mu}^{1/2}\pi^*\LL D_\mu^{-1/2} = J H.
\]
Moreover, $\widetilde\EE(\pi^*f,\pi^*f)=\langle\pi^*f,-\widetilde\LL\pi^*f\rangle_{\widetilde\mu}=\langle\pi^*f,-\pi^*\LL f\rangle_{\widetilde\mu}=\langle f,-\LL f\rangle_\mu=\EE(f,f)$. Minimizing $\EE(f,f)/\Var_\mu(f)$ over nonconstant $f\in L^2(\mu)$ restricts the variational infimum for $\gap(-\widetilde\LL)$ to the closed subspace $\operatorname{ran}(\pi^*)\subset L^2(\widetilde\mu)$, yielding $\gap(-\LL)\ge\gap(-\widetilde\LL)$.
\end{proof}

Note that the inequality $\gap(-\LL)\ge\gap(-\widetilde\LL)$ can be \emph{strict}: non-invariant eigenmodes of $\widetilde\LL$ orthogonal to $\operatorname{ran}(\pi^*)$ do not descend to $\Omega$. In Section~\ref{sec:potts-dichotomy} (see Table~\ref{tab:s3-sectors} and Figure~\ref{fig:potts-dichotomy}(b)), we will see that this strict separation actually occurs in the trivial sector of Potts-deformed $D(S_3)$ whenever global spin-symmetry breaking modes are projected out by gauge invariance.

\subsection{Non-commuting two-block variance factorization}

The core analytic step in Theorem~\ref{thm:criterion} is a variance-factorization inequality for two overlapping blocks $A,B$ that requires neither commutation of conditional expectations nor uniform monotonicity.

\begin{lemma}[Two-block variance factorization from ratio mixing]\label{lem:var-fact}
Let $\nu$ be a probability measure on a finite product or constrained state space decomposed into two overlapping blocks $A,B$ with exclusive exteriors $A^c$ and $B^c$ ($A^c\cap B^c=\varnothing$). Denote by $P_A f=\mathbb{E}_\nu[f\mid A^c]$ and $P_B f=\mathbb{E}_\nu[f\mid B^c]$ the orthogonal conditional-expectation projections in $L^2(\nu)$. Suppose there exists $\delta\in[0,1)$ such that all positive-marginal exclusive atoms $u\in\operatorname{supp}\nu_{A^c}$ and $v\in\operatorname{supp}\nu_{B^c}$ satisfy
\begin{equation}
 \left|\frac{\nu(u,v)}{\nu(u)\nu(v)}-1\right|\le\delta.
 \label{eq:rm-two-block}
\end{equation}
Then:
\begin{enumerate}
\item On the mean-zero subspace $L^2_0(\nu)=\{f\in L^2(\nu):\,\mathbb{E}_\nu[f]=0\}$, $\|P_A P_B\|_{L^2_0\to L^2_0}\le\delta$.
\item For every $f\in L^2(\nu)$,
\begin{equation}
 (1-\delta)\Var_\nu(f)\le\nu\bigl[\Var(f\mid A^c)\bigr]+\nu\bigl[\Var(f\mid B^c)\bigr].
 \label{eq:var-fact}
\end{equation}
\end{enumerate}
\end{lemma}

\begin{proof}
(1) Let $g\in\operatorname{ran}(P_A)\cap L^2_0(\nu)$ and $h\in\operatorname{ran}(P_B)\cap L^2_0(\nu)$ be functions of the exclusive exteriors $A^c$ and $B^c$, respectively. Because $\mathbb{E}_\nu[g]=\mathbb{E}_\nu[h]=0$, subtracting the product measure $\nu_{A^c}\otimes\nu_{B^c}$ yields
\[
 \langle g,h\rangle_\nu
 =\sum_{u,v}\bigl(\nu(u,v)-\nu(u)\nu(v)\bigr)\,\overline{g(u)}\,h(v)
 =\sum_{u,v}\nu(u)\nu(v)\left(\frac{\nu(u,v)}{\nu(u)\nu(v)}-1\right)\overline{g(u)}\,h(v).
\]
Applying \eqref{eq:rm-two-block} and Cauchy--Schwarz separately on the two marginals gives
\[
 |\langle g,h\rangle_\nu|
 \le\delta\left(\sum_u\nu(u)|g(u)|\right)\left(\sum_v\nu(v)|h(v)|\right)
 \le\delta\|g\|_{L^2(\nu)}\|h\|_{L^2(\nu)}.
\]
Hence for any $f\in L^2_0(\nu)$, taking $g=P_A P_B f$ and $h=P_B f$ gives $\|P_A P_B f\|^2=\langle P_A P_B f,P_B f\rangle\le\delta\|P_A P_B f\|\|P_B f\|\le\delta\|P_A P_B f\|\|f\|$, proving $\|P_A P_B\|_{L^2_0\to L^2_0}\le\delta$.

(2) Without loss of generality, replace $f$ by $f-\mathbb{E}_\nu[f]\in L^2_0(\nu)$, so $\Var_\nu(f)=\|f\|^2$. Define the bounded operator $T:L^2_0(\nu)\to\operatorname{ran}(P_A)_0\oplus\operatorname{ran}(P_B)_0$ by $Tf=(P_A f,P_B f)$, where $\operatorname{ran}(P_A)_0=\operatorname{ran}(P_A)\cap L^2_0(\nu)$. Its adjoint is $T^*(g,h)=g+h$, so
\[
 TT^*=\begin{pmatrix}I & P_A P_B\\ P_B P_A & I\end{pmatrix}
 =I+\begin{pmatrix}0 & P_A P_B\\ (P_A P_B)^* & 0\end{pmatrix}.
\]
Because the off-diagonal Hermitian block has norm $\|P_A P_B\|_{L^2_0\to L^2_0}\le\delta$, we obtain $\|T\|^2=\|TT^*\|\le 1+\delta$, i.e.\
\[
 \|P_A f\|^2+\|P_B f\|^2\le(1+\delta)\|f\|^2.
\]
Using $\nu[\Var(f\mid A^c)]=\|f\|^2-\|P_A f\|^2$ and $\nu[\Var(f\mid B^c)]=\|f\|^2-\|P_B f\|^2$, subtracting both sides from $2\|f\|^2$ yields \eqref{eq:var-fact}.
\end{proof}

\subsection{Dyadic box-splitting geometry and proof of Theorem~\ref{thm:criterion}}

We now assemble Lemma~\ref{lem:var-fact} recursively from finite base boxes up to the $d$-dimensional torus.

\paragraph{Recursive cut geometry and aspect-ratio preservation.}
Define an \emph{ordinary box} to be a rectangular subgrid $\prod_{\alpha=1}^d\{0,\dots,M_\alpha-1\}$ with side lengths $M_1,\dots,M_d$, longest side $M=\max_\alpha M_\alpha$, and aspect ratio $\max_\alpha M_\alpha/\min_\alpha M_\alpha\le 4$. First, open each periodic direction of $\mathbb{T}_L^d$ sequentially in $d$ steps: in step $\alpha\in\{1,\dots,d\}$, place two disjoint overlap intervals of width $w(L)$ centered at antipodal coordinates $0$ and $\lfloor L/2\rfloor$ along axis $\alpha$, and form two slabs $A,B$ each combining one exclusive half-circle of length $\approx L/2-w(L)$ with both overlaps. For $L>32w(L)$, each slab has length $\le\frac{L}{2}+2w(L)\le\frac{5}{8}L$ and $\ge\frac{L}{2}-w(L)\ge\frac{15}{32}L$. After all $d$ openings, every resulting ordinary box has all side lengths in $[\frac{15}{32}L,\frac{5}{8}L]$, hence aspect ratio at most $\frac{20}{15}<2\le 4$.

Next, on any ordinary box of longest side $M>M_0$ (say along axis $1$), choose a split index $i\in[\lceil 3M/8\rceil,\lfloor M/2\rfloor]$ and define the overlapping sub-boxes
\[
 A_i=\{x:\,0\le x_1<i+w(M)\},\qquad B_i=\{x:\,i\le x_1<M\},
\]
whose overlap $O_i=\{x:\,i\le x_1<i+w(M)\}$ has width $w(M)\le M/32$. Since $\frac{3}{8}M\le i\le\frac{1}{2}M$ and $w(M)\le\frac{1}{32}M$, the two child boxes have axis-$1$ lengths $i+w(M)\in[\frac{3}{8}M,\frac{17}{32}M]$ and $M-i\in[\frac{1}{2}M,\frac{5}{8}M]$, so both child lengths lie in $[\frac{3}{8}M,\frac{5}{8}M]$ and each child's volume shrinks by at least a factor $5/8<1$. Since the parent had aspect ratio $\le 4$, every other side $M_\beta$ satisfies $M/4\le M_\beta\le M$; hence for both children, every side ratio lies in $[\frac{3}{8},\frac{8}{3}]\cup[\frac{2}{5},\frac{5}{2}]\cup[1/4,4]=[1/4,4]$, preserving aspect ratio $\le 4$ strictly.

\begin{proof}[Proof of Theorem~\ref{thm:criterion}]
For any ordinary box $\Lambda$ of volume $V=|\Lambda|$ and aspect ratio $\le 4$, let $\gamma(\Lambda)=\sup_\tau\gap(-\LL_{\Lambda,\tau})^{-1}$ over all positive-probability exterior conditionings $\tau$ (working in physical time fixes the microscopic clock scale via the base-box bound $\gamma(\Lambda)\le g_b^{-1}$ for $M(\Lambda)\le M_0$). Every ordinary box of aspect ratio $\le 4$ satisfies $M(\Lambda)\in[|\Lambda|^{1/d},\,4|\Lambda|^{1/d}]$.

Now fix any ordinary box $\Lambda$ of longest side $M=M(\Lambda)>M_0$, and choose a maximal family of split indices $i_1<\dots<i_s$ in $[\lceil 3M/8\rceil,\lfloor M/2\rfloor]$ spaced apart by $w(M)+R$ (where $R$ bounds the diameter of every local move of $\LL$). Because $w(M)\le M/32$ and $R<w(M)$, the number of available splits obeys
\[
 s\ge\left\lfloor\frac{\lfloor M/2\rfloor-\lceil 3M/8\rceil}{w(M)+R}\right\rfloor
 \ge c_0\,\frac{M}{w(M)}
\]
for an absolute constant $c_0>0$ (absorbing bounded $M$ into $M_0$). For each $r\in\{1,\dots,s\}$, both children $A_{i_r},B_{i_r}$ are ordinary boxes of aspect ratio $\le 4$ and volume $\le\lfloor 5|\Lambda|/8\rfloor$, so Lemma~\ref{lem:var-fact} and conditional Poincar\'e inside each child box give
\[
 \bigl(1-\delta(M)\bigr)\Var_\nu(f)
 \le\max_{r}\max\bigl\{\gamma(A_{i_r}),\,\gamma(B_{i_r})\bigr\}\Bigl(\EE_{A_{i_r}}(f)+\EE_{B_{i_r}}(f)\Bigr).
\]
Because the intervals $[i_r-R,i_r+w(M)+R)$ are pairwise disjoint (or overlap at most $2$-to-$1$ upon passing to every second index, halving $c_0$), every local move of $\LL$ supported in $\Lambda$ lies inside $A_{i_r}\cap B_{i_r}$ for at most one index $r$, and is counted once in all other $s-1$ splits. Averaging over $r=1,\dots,s$ therefore yields $\frac{1}{s}\sum_{r=1}^s(\EE_{A_{i_r}}(f)+\EE_{B_{i_r}}(f))\le(1+s^{-1})\EE_\Lambda(f)$. Selecting a worst-case child box $\Lambda'\in\{A_{i_r},B_{i_r}:\,1\le r\le s\}$ maximizing $\gamma(\cdot)$ gives
\begin{equation}
 \gamma(\Lambda)\le\frac{1+s^{-1}}{1-\delta(M)}\,\gamma(\Lambda')
 \le\exp\!\left(C_1\left[\delta(M)+\frac{w(M)}{M}\right]\right)\gamma(\Lambda'),
 \label{eq:dyadic-step}
\end{equation}
using $(1-\delta)^{-1}\le e^{2\delta}$ for $\delta\le 1/2$ and $1+s^{-1}\le e^{Cw(M)/M}$, with $|\Lambda'|\le\lfloor 5|\Lambda|/8\rfloor$.

Starting from any ordinary box $\Lambda_0$ and iterating \eqref{eq:dyadic-step} along the actual chain of worst-case children $\Lambda_0\to\Lambda_1\to\dots\to\Lambda_T$ until $M(\Lambda_T)\le M_0$, every box $\Lambda_t$ along the chain obeys $|\Lambda_{t+1}|\le\frac{5}{8}|\Lambda_t|$ and $M(\Lambda_t)\in[|\Lambda_t|^{1/d},4|\Lambda_t|^{1/d}]$. Consequently, if $M(\Lambda_t)$ and $M(\Lambda_{t+m})$ both lie in the same dyadic bracket $[2^j,2^{j+1})$, then $2^j\le M(\Lambda_{t+m})\le 4|\Lambda_{t+m}|^{1/d}\le 4(5/8)^{m/d}|\Lambda_t|^{1/d}\le 4(5/8)^{m/d}M(\Lambda_t)<8(5/8)^{m/d}\cdot 2^j$, forcing $m\le C_d:=\lceil d\log_{8/5}(8)\rceil$. Thus each dyadic bracket $[2^j,2^{j+1})$ is visited at most $C_d$ times along the actual chain $\Lambda_0,\dots,\Lambda_{T-1}$. Multiplying \eqref{eq:dyadic-step} over $t=0,\dots,T-1$ yields
\[
 \gamma(\Lambda_0)\le g_b^{-1}\exp\!\left(C_d C_1\sum_{j:\,2^{j+1}>M_0}\;\sup_{\substack{2^j\le M<2^{j+1}\\M>M_0}}\left(\delta(M)+\frac{w(M)}{M}\right)\right)<\infty,
\]
uniformly over all ordinary boxes $\Lambda_0$, by \eqref{eq:rm-cond}.

Finally, for the $d$ periodic openings on $\mathbb{T}_L^d$, applying Lemma~\ref{lem:var-fact} once per periodic axis (counting every move at most twice, once in each half-slab) multiplies the worst-case inverse gap by at most $2/(1-\delta(L))\le 4$ per dimension. Hence $\gap(-\LL)^{-1}\le 4^d\sup_{\Lambda\ \mathrm{ordinary}}\gamma(\Lambda)<\infty$ uniformly in $L$, sector, and parameters. The observable-quotient statement is Lemma~\ref{lem:quotient-mono}.
\end{proof}

\section{Deformed Non-Abelian Quantum Doubles \texorpdfstring{$D(G)$}{D(G)}}\label{sec:nonabelian}

We now construct the exact local orbit lift for spatially disordered RK deformations of finite-group quantum doubles $D(G)$ in dimension $d\ge 2$, establish the sharp TV-tilting and continuous-time Dobrushin contraction lemmas, and prove Theorem~\ref{thm:lifting}(1).

\subsection{Gauge orbits, flat holonomies, and constant centralizer fibers}

Let $G$ be a finite group (not necessarily Abelian) and let $\mathbb{T}_L^d$ be the $d$-dimensional cubical torus of side $L\ge 3$ ($d\ge 2$). Place a $G$-valued degree of freedom $x_e\in G$ on every oriented nearest-neighbor edge $e=(i,j)$, with orientation reversal interpreted by inversion $x_{ji}=x_{ij}^{-1}$. For each elementary plaquette $p$, let $B_p$ project onto flat plaquettes (ordered product of edge variables around $\partial p$ equal to the identity $1_G$). Assign every edge an arbitrary positive weight function $w_e:G\to(0,\infty)$ (with $w_{ji}(g)=w_{ij}(g^{-1})$), and define the product configuration weight $\omega(x)=\prod_e w_e(x_e)$.

At vertex $i\in\mathbb{T}_L^d$, a local gauge transformation $T_i(g)$ ($g\in G$) acts on incident outgoing edges by left multiplication $x_{ij}\mapsto g x_{ij}$ (equivalently right multiplication $x_{ji}\mapsto x_{ji}g^{-1}$ on incoming edges) and leaves all non-incident edges fixed. Around any elementary plaquette $p$ containing $i$, the ordered holonomy product around $\partial p$ starting at $i$ is conjugated to $g(\text{hol}_p)g^{-1}$, so $T_i(g)$ commutes with every $B_p$. Because $g x_{ij}=x_{ij}$ implies $g=1_G$, the group $G$ acts freely at vertex $i$, so every local vertex gauge orbit $\mathcal{O}_i(x)=\{T_i(g)x:\,g\in G\}$ has exact cardinality $|G|$. On each $|G|$-element local orbit define the rank-$(|G|-1)$ star projector
\[
 h_i(w)=I-|v_i(x)\rangle\langle v_i(x)|,\qquad
 \langle y|v_i(x)\rangle=\frac{\sqrt{\prod_{e\ni i}w_e(y_e)}}{\left(\sum_{z\in\mathcal{O}_i(x)}\prod_{e\ni i}w_e(z_e)\right)^{1/2}}\quad(y\in\mathcal{O}_i(x)),
\]
and define the deformed local Hamiltonian
\begin{equation}
 H_w=\sum_{i\in\mathbb{T}_L^d} h_i(w)+U\sum_p(1-B_p),\qquad U>0.
 \label{eq:dg-ham}
\end{equation}
Since $h_i(w)$ preserves flatness of every plaquette, $[h_i(w),B_p]=0$ for all $i,p$. Every nonflat configuration carries energy at least $U$, so the low-energy spectrum below $U$ lies entirely in the flat subspace $\mathcal{H}_{\mathrm{flat}}=\bigcap_p\ker(1-B_p)$.

\begin{proposition}[Flat-sector classification and constant centralizer fibers]\label{prop:dg-lift}
Let $\mathcal{F}_L$ be the set of all flat edge configurations on $\mathbb{T}_L^d$ ($L\ge 3$). Under the global gauge group $G^{\mathbb{T}_L^d}$ acting by $(g\cdot x)_{ij}=g_i x_{ij} g_j^{-1}$:
\begin{enumerate}
\item The gauge orbits (flat topological sectors) in $\mathcal{F}_L$ are in bijection with conjugacy classes of commuting $d$-tuples of holonomies, $\Hom(\mathbb{Z}^d,G)/G$, so their exact number is $D_{G,d}=\#(\Hom(\mathbb{Z}^d,G)/G)$. In $d=2$, Burnside's lemma gives $D_{G,2}=\sum_{[a]}\#\Irr(C_G(a))=|\Irr(D(G))|$.
\item Fix any flat representative $\eta\in\mathcal{F}_L$ with holonomies $(a_1,\dots,a_d)$ along the $d$ fundamental torus loops based at $0\in\mathbb{T}_L^d$, and let $\mathcal{O}_\eta=\{g\cdot\eta:\,g\in G^{\mathbb{T}_L^d}\}$ be its flat sector. Define the orbit map $\pi_\eta:G^{\mathbb{T}_L^d}\to\mathcal{O}_\eta$ by
\begin{equation}
 \bigl(\pi_\eta(g)\bigr)_{ij}=g_i\,\eta_{ij}\,g_j^{-1},\qquad g=(g_i)\in G^{\mathbb{T}_L^d}.
 \label{eq:nonabelian-lift}
\end{equation}
Then every physical configuration $x\in\mathcal{O}_\eta$ has exact fiber size
\[
 |\pi_\eta^{-1}(x)|=|\Stab(\eta)|=|C_G(a_1,\dots,a_d)|,
\]
strictly constant throughout the sector $\mathcal{O}_\eta$.
\item Equip $G^{\mathbb{T}_L^d}$ with the local pair-interaction Gibbs measure
\begin{equation}
 \widetilde\mu_\eta(g)=\frac{1}{\widetilde Z_\eta}\prod_{\langle i,j\rangle}w_{ij}\bigl(g_i\eta_{ij}g_j^{-1}\bigr),
 \label{eq:dg-lifted-gibbs}
\end{equation}
and $\mathcal{O}_\eta$ with the physical measure $\mu_\eta(x)=\omega(x)/\sum_{y\in\mathcal{O}_\eta}\omega(y)$. Then $(\pi_\eta)_*\widetilde\mu_\eta=\mu_\eta$, and the isometry $J_\eta:\ell^2(\mathcal{O}_\eta)\to\ell^2(G^{\mathbb{T}_L^d})$ given by $(J_\eta\psi)(g)=|C_G(a_1,\dots,a_d)|^{-1/2}\psi(\pi_\eta(g))$ intertwines every star projector $h_i(w)$ term by term with the lifted unit-clock single-site heat-bath operator $I-P_i$ (conjugated by $D_{\widetilde\mu_\eta}^{1/2}$).
\end{enumerate}
\end{proposition}

\begin{proof}
(1) Fix a basepoint $0\in\mathbb{T}_L^d$. Because every elementary plaquette is flat, the ordered parallel transport $\operatorname{hol}_x(\gamma)=x_{v_0 v_1}\cdots x_{v_{k-1}v_k}$ along any lattice path depends only on its homotopy class in $\pi_1(\mathbb{T}_L^d,0)\cong\mathbb{Z}^d$. It therefore defines a homomorphism $\phi_x:\mathbb{Z}^d\to G$ determined by the $d$ mutually commuting fundamental loop holonomies $a_\mu=\phi_x(e_\mu)\in G$. Applying a gauge transformation $g\in G^{\mathbb{T}_L^d}$ conjugates every basepoint loop holonomy by $g_0$, sending $\phi_x\mapsto g_0\phi_x g_0^{-1}$.

Conversely, suppose two flat configurations $x,y\in\mathcal{F}_L$ share the same conjugated holonomy tuple; after applying a constant gauge transformation, we may assume $\phi_x=\phi_y$. For each vertex $i\in\mathbb{T}_L^d$, pick any lattice path $\gamma_i$ from $0$ to $i$ and set $g_i:=\operatorname{hol}_x(\gamma_i)^{-1}\operatorname{hol}_y(\gamma_i)$. Flatness together with $\phi_x=\phi_y$ ensures that $g_i$ is independent of the choice of path $\gamma_i$. For every oriented edge $(i,j)$, choosing $\gamma_j=\gamma_i\circ(i,j)$ yields
\[
 g_i y_{ij} g_j^{-1}
 =\operatorname{hol}_x(\gamma_i)^{-1}\operatorname{hol}_y(\gamma_i)\,y_{ij}\,\operatorname{hol}_y(\gamma_j)^{-1}\operatorname{hol}_x(\gamma_j)
 =\operatorname{hol}_x(\gamma_i)^{-1}\operatorname{hol}_x(\gamma_j)
 =x_{ij}.
\]
Hence flat gauge orbits are in bijection with $\Hom(\mathbb{Z}^d,G)/G$.

(2) Two spin configurations $g,g'\in G^{\mathbb{T}_L^d}$ satisfy $\pi_\eta(g)=\pi_\eta(g')$ if and only if $h_i:=g_i^{-1}g'_i$ obeys $h_i\eta_{ij}h_j^{-1}=\eta_{ij}$, equivalently $h_j=\eta_{ij}^{-1}h_i\eta_{ij}$ along every oriented edge $(i,j)$. This is the covariant parallel-transport equation for $h$ under the flat connection $\eta$. Once $h_0\in G$ is chosen at the basepoint $0$, $h_i$ is uniquely determined along any path from $0$ to $i$ provided transport around every fundamental loop returns to $h_0$; this consistency condition holds if and only if $a_\mu^{-1}h_0 a_\mu=h_0$ for all $\mu=1,\dots,d$, that is, $h_0\in C_G(a_1,\dots,a_d)$. Because right multiplication $(g_i)\mapsto(g_i h_i)$ defines a free action of $\Stab(\eta)\cong C_G(a_1,\dots,a_d)$ on $G^{\mathbb{T}_L^d}$ whose orbits are precisely the fibers of $\pi_\eta$, every fiber has the same cardinality $|C_G(a_1,\dots,a_d)|$.

(3) Since $\omega(\pi_\eta(g))$ is constant along each fiber of constant size $F_\eta:=|C_G(a_1,\dots,a_d)|$, summing over fibers yields $\widetilde Z_\eta=F_\eta\sum_{x\in\mathcal{O}_\eta}\omega(x)$ and $(\pi_\eta)_*\widetilde\mu_\eta=\mu_\eta$. At any vertex $i$, varying $g_i\mapsto s g_i$ ($s\in G$) with all $g_j$ ($j\ne i$) held fixed changes $\pi_\eta(g)$ precisely by the physical star transformation $T_i(s)$, tracing out the local $|G|$-element physical orbit $\mathcal{O}_i(\pi_\eta(g))$ bijectively while multiplying $\widetilde\mu_\eta$ by the identical incident edge-weight ratio $\prod_{e\ni i}w_e(y_e)$. Thus, for every $f\in L^2(\mu_\eta)$,
\begin{align*}
 \bigl((I-P_i)(\pi_\eta^*f)\bigr)(g)
 &=f(\pi_\eta(g))-\sum_{s\in G}\frac{\prod_{e\ni i}w_e((T_i(s)\pi_\eta(g))_e)}{\sum_{s'\in G}\prod_{e\ni i}w_e((T_i(s')\pi_\eta(g))_e)}\,f\bigl(T_i(s)\pi_\eta(g)\bigr)\\
 &=\bigl(\pi_\eta^*(-\LL_i f)\bigr)(g),
\end{align*}
where $h_i(w)=-D_{\mu_\eta}^{1/2}\LL_i D_{\mu_\eta}^{-1/2}$. Conjugating by $D_{\widetilde\mu_\eta}^{1/2}$ and noting that $D_{\widetilde\mu_\eta}^{1/2}\pi_\eta^* D_{\mu_\eta}^{-1/2}=F_\eta^{-1/2}\pi_\eta^*=J_\eta$ completes the proof.
\end{proof}

Although $|C_G(a_1,\dots,a_d)|$ varies across different sectors of a non-Abelian group $G$ (Table~\ref{tab:sector-fibers}), constancy within each fixed sector suffices for $J_\eta$ in Proposition~\ref{prop:dg-lift}(3) to be an $L^2$ isometry.

\begin{table}[ht]
\centering\footnotesize
\setlength{\tabcolsep}{5pt}
\begin{tabular}{lcccc}
\toprule
Model ($d=2$) & $|G|$ & Sectors $D_{G,2}$ & Fiber sizes $|C_G(a,b)|$ & Multiplicities \\
\midrule
$D(\mathbb{Z}_q)$ & $q$ & $q^2$ & $\{q\}$ & $q^2\times(q)$ \\
$D(S_3)$ & $6$ & $8$ & $\{2,\,3,\,6\}$ & $3\times(2),\;4\times(3),\;1\times(6)$ \\
$D(A_5)$ & $60$ & $22$ & $\{3,\,4,\,5,\,60\}$ & $4\times(3),\;5\times(4),\;12\times(5),\;1\times(60)$ \\
\bottomrule
\end{tabular}
\caption{Flat-sector counts and intra-sector centralizer fiber sizes $|C_G(a,b)|$ on $\mathbb{T}_L^2$. Within each fixed sector, every physical edge configuration has constant fiber cardinality under the spin lift \eqref{eq:nonabelian-lift}.}
\label{tab:sector-fibers}
\end{table}

\subsection{Total-variation tilting, Dobrushin contraction, and proof of Theorem~\ref{thm:lifting}(1)}

We record two brief lemmas translating edge-weight oscillations into contraction rates.

\begin{lemma}[Total-variation bound under bounded likelihood tilting]\label{lem:tv-tilt}
Let $\nu_1$ be a probability measure on a finite set $\mathcal{S}$, and let $\nu_2(x)\propto r(x)\nu_1(x)$ satisfy $0<m\le r(x)\le M<\infty$ on $\mathcal{S}$. Then
\begin{equation}
 \|\nu_1-\nu_2\|_{\TV}\le\frac{\sqrt{M}-\sqrt{m}}{\sqrt{M}+\sqrt{m}}.
 \label{eq:tv-tilt}
\end{equation}
In particular, if $r(x)\in[e^{-a},e^{a}]$ ($a\ge 0$), then $\|\nu_1-\nu_2\|_{\TV}\le\tanh(a/2)$.
\end{lemma}

\begin{proof}
Set $A=\{x:\,\nu_2(x)\ge\nu_1(x)\}$ and $p=\nu_1(A)\in(0,1)$ (else $\nu_1=\nu_2$). Writing $\alpha=\mathbb{E}_{\nu_1}[r\mid A]$ and $\beta=\mathbb{E}_{\nu_1}[r\mid A^c]$ ($m\le\beta\le\alpha\le M$, $\kappa:=M/m\ge\alpha/\beta$), we have
\[
 \|\nu_1-\nu_2\|_{\TV}=\frac{p(1-p)(\alpha-\beta)}{p\alpha+(1-p)\beta}
 \le\max_{p\in[0,1]}\frac{p(1-p)(\kappa-1)}{p\kappa+(1-p)}
 =\frac{\sqrt{\kappa}-1}{\sqrt{\kappa}+1},
\]
attained at $p^*=(1+\sqrt{\kappa})^{-1}$, which equals \eqref{eq:tv-tilt} and specializes to $\tanh(a/2)$ for $M/m=e^{2a}$.
\end{proof}

\begin{lemma}[Continuous-time Dobrushin contraction and spectral gap]\label{lem:dobrushin-gap}
Let $\widetilde\mu$ be a positive probability measure on $\prod_{i\in V}\mathcal{S}_i$, and let $\LL=\sum_{i\in V}(P_i-I)$ be the unit-clock single-site heat-bath generator with influence matrix $c_{ij}=\sup_{\sigma\equiv\sigma'\text{ off }j}\|\widetilde\mu_i(\cdot\mid\sigma_{-i})-\widetilde\mu_i(\cdot\mid\sigma'_{-i})\|_{\TV}$ ($c_{ii}=0$). If $\rho:=\max_{j\in V}\sum_{i\in V}c_{ij}<1$, then $T_t=e^{t\LL}$ contracts the Hamming Lipschitz seminorm by $e^{-(1-\rho)t}$ and satisfies $\gap(-\LL)\ge 1-\rho$.
\end{lemma}

\begin{proof}
Synchronously coupling unit-clock updates from $\sigma,\sigma'$ differing only at site $j$ erases the disagreement at $j$ at rate~$1$ and creates a disagreement at each $i\ne j$ at rate at most $c_{ij}$, giving $\frac{d}{dt}|_{t=0}\mathbb{E}[d_H(\sigma_t,\sigma'_t)]\le -(1-\rho)$. Path coupling yields $\mathbb{E}[d_H(X_t,Y_t)]\le e^{-(1-\rho)t}d_H(x,y)$ and hence $\|T_t f\|_{\mathrm{Lip}}\le e^{-(1-\rho)t}\|f\|_{\mathrm{Lip}}$; testing on any nonconstant eigenfunction $T_t f=e^{-\lambda t}f$ ($0<\|f\|_{\mathrm{Lip}}<\infty$) gives $\lambda\ge 1-\rho$.
\end{proof}

\begin{proof}[Proof of Theorem~\ref{thm:lifting}(1)]
Fix a flat sector $\mathcal{O}_\eta$ and pass to its spin lift $(G^{\mathbb{T}_L^d},\widetilde\mu_\eta)$ via Proposition~\ref{prop:dg-lift}. For any edge $e=\{i,j\}$ with oscillation $a_e=\osc\log w_e$, changing the neighbor spin $g_j$ tilts the unnormalized single-site conditional density of $g_i$ by $r(g_i)=w_{ij}(g_i\eta_{ij}(g'_j)^{-1})/w_{ij}(g_i\eta_{ij}g_j^{-1})\in[e^{-a_e},e^{a_e}]$. By Lemma~\ref{lem:tv-tilt}, the pairwise influence obeys $c_{ij}\le\tanh(a_{\{i,j\}}/2)$, independently of the flat holonomy twist $\eta$ and of any shared exterior boundary pins. Consequently $\max_j\sum_i c_{ij}\le\rho=\sup_i\sum_{e\ni i}\tanh(a_e/2)<1$.

Lemma~\ref{lem:dobrushin-gap} immediately gives $\gap_{\mathrm{lift},\eta}\ge 1-\rho$, and Lemma~\ref{lem:quotient-mono} transfers this bound to the physical flat sector: $\gap_{\mathrm{phys},\eta}\ge 1-\rho$. Combining with the plaquette penalty $U\sum_p(1-B_p)$ yields \eqref{eq:dg-gap-intro}.

We also verify that every lifted flat sector satisfies the multiscale conditional ratio-mixing hypotheses of Theorem~\ref{thm:criterion}. Every single-site conditional probability is bounded below by $b_0=|G|^{-1}e^{-2d\sup_e a_e}>0$. For any pinned set $V$ and two assignments on $V$, stationary maximal coupling on the unpinned sites gives disagreement probabilities $p_i\le\sum_{j}c_{ij}p_j$ ($i\notin V$), so iterating yields $p_i\le\rho^w$ whenever $\dist(i,V)\ge w$. Exposing the sites of a distant exclusive block $D$ sequentially (each conditional marginal shifts in TV by $\le\rho^w$, hence in relative density by $\le\rho^w/b_0$) gives $|\log[\nu(u,v)/(\nu(u)\nu(v))]|\le|D|\rho^w/b_0$, fulfilling \eqref{eq:rm-cond} with logarithmic overlap $w(M)=\lceil A\log(2+M)\rceil$.

Finally, along the exponential interpolation $w_{e,t}(g)=w_e(g)^t$ ($t\in[0,1]$), we have $a_{e,t}=t a_e\le a_e$, so $\rho(t)\le\rho<1$ throughout $[0,1]$. At $t=0$, $w_{e,0}\equiv 1$ recovers Kitaev's untwisted quantum double $D(G)$~\cite{Kit03} ($h_i(1)=I-A_i$), providing a uniformly bounded smooth local gapped path preserving all $D_{G,d}$ exact zero modes.
\end{proof}

\paragraph{Explicit disordered benchmarks.}
For $U=1$ and spatially varying weights $w_e:G\to(0,\infty)$ (not restricted to class functions) with $\sup_e a_e\le a_*$, taking $a_*\le\log(3/2)$ in $d=2$ gives $\rho\le 4/5$ and $\Delta(H_w)\ge 1/5$, while $a_*\le\log(4/3)$ in $d=3$ gives $\rho\le 6/7$ and $\Delta(H_w)\ge 1/7$ across all $D_{G,d}$ sectors (Table~\ref{tab:benchmarks}).

\section{Bounded-Degree CSS Codes and Deformed 3D X-Cube Fracton Models}\label{sec:xcube}

We now apply the identical local orbit lifting mechanism to arbitrary bounded-degree CSS stabilizer codes, illustrating its independence of ground-state degeneracy on the three-dimensional X-cube fracton model.

\subsection{Linear orbit lifting and general CSS Dobrushin bound}

Consider any bounded-degree CSS code on a finite qubit set $E$ specified over $\mathbb{F}_2$ by check matrices $H_Z$ ($Z$-type constraint checks $B_s=\prod_{e\in s}Z_e$) and $M$ ($X$-type flip generators $A_c=\prod_{e\in c}X_e$, identified with columns of $M$) satisfying the CSS commutativity condition $H_Z M=0\pmod{2}$. Assign every qubit $e\in E$ an arbitrary positive weight $w_e:\{0,1\}\to(0,\infty)$ with oscillation $a_e=|\log[w_e(1)/w_e(0)]|$. On each two-element flip orbit $\{x,x+M e_c\}$, define the rank-one RK projector $h_c(w)=I-|v_c(x)\rangle\langle v_c(x)|$ with amplitudes $v_c(y)\propto\sqrt{\prod_{e\in c}w_e(y_e)}$, and set
\begin{equation}
 H_w=\sum_{c\in C} h_c(w)+U\sum_s\frac{1-B_s}{2},\qquad U>0.
 \label{eq:css-ham}
\end{equation}
Every $h_c(w)$ commutes with all $B_s$, and states violating any $Z$-check carry energy at least $U$.

Within the code subspace $Z=\ker H_Z\subset\mathbb{F}_2^E$, the $X$-stabilizer orbits (logical sectors) are precisely the affine cosets $\mathcal{O}_\eta=\eta+\operatorname{im} M$ ($\eta\in Z$), whose number is the exact ground-state degeneracy $\mathrm{GSD}=2^{\dim Z-\operatorname{rank}M}$. Parameterize each coset linearly by unconstrained dual spins $\sigma\in\mathbb{F}_2^C$:
\begin{equation}
 \pi_\eta(\sigma)=\eta+M\sigma\pmod{2}.
 \label{eq:css-lift}
\end{equation}
Because $M$ is linear over $\mathbb{F}_2$, $\pi_\eta(\sigma)=\pi_\eta(\sigma')$ if and only if $\sigma-\sigma'\in\ker M$, so \emph{every configuration in every logical sector has the same fiber size $|\ker M|$}. Retaining the full unconstrained product space $\mathbb{F}_2^C$ (rather than gauge-fixing $\ker M$, which would introduce nonlocal constraints) equips $\mathbb{F}_2^C$ with the local multi-spin factor Gibbs measure
\[
 \widetilde\mu_\eta(\sigma)\propto\prod_{e\in E}w_e\bigl((\eta+M\sigma)_e\bigr).
\]
As in Proposition~\ref{prop:dg-lift}(3), flipping $\sigma_c\mapsto\sigma_c+1$ acts on $\pi_\eta(\sigma)$ by the physical flip $A_c$, so the isometry $J_\eta=|\ker M|^{-1/2}\pi_\eta^*$ intertwines $h_c(w)$ term by term with the unit-clock single-spin heat-bath operator $I-P_c$ on $\mathbb{F}_2^C$.

\begin{proof}[Proof of Theorem~\ref{thm:lifting}(2) (general CSS bound)]
Fix any logical sector $\eta$ and any two distinct dual spins $c\ne c'\in C$. Flipping $\sigma_{c'}$ alters only the factor weights $w_e((\eta+M\sigma)_e)$ for qubits $e\in c\cap c'$. Interpolating from $\sigma_{c'}$ to $\sigma_{c'}+1$ one shared qubit $e\in c\cap c'$ at a time changes the conditional odds of $\sigma_c$ by likelihood factors in $[e^{-a_e},e^{a_e}]$ at each step. Applying Lemma~\ref{lem:tv-tilt} to each single-qubit tilt and summing by the triangle inequality for total variation gives
\[
 c_{cc'}\le\sum_{e\in c\cap c'}\tanh(a_e/2).
\]
Since the right-hand side is symmetric in $(c,c')$ and independent of $\eta$, its column sum is bounded uniformly across all logical sectors by
\[
 \rho_{\mathrm{CSS}}=\sup_{c\in C}\sum_{c'\ne c}\sum_{e\in c\cap c'}\tanh(a_e/2).
\]
Whenever $\rho_{\mathrm{CSS}}<1$, Lemmas~\ref{lem:dobrushin-gap} and~\ref{lem:quotient-mono} yield $\gap_{\mathrm{phys},\eta}\ge\gap_{\mathrm{lift},\eta}\ge 1-\rho_{\mathrm{CSS}}$ simultaneously across all logical sectors, and $w_{e,t}=w_e^t$ ($t\in[0,1]$) provides a smooth local gapped path to the untwisted CSS code.
\end{proof}

\subsection{Application to the deformed 3D X-cube fracton model}

On the periodic $L\times L\times L$ cubic torus ($L\ge 3$) with $|E|=3L^3$ link qubits and $|C|=L^3$ elementary cubes, the X-cube model~\cite{VHF16} has $12$-qubit cube flip generators $A_c=\prod_{e\subset\partial c}X_e$ and three $4$-qubit planar vertex cross checks $B_v^\mu=\prod_{e\ni v,\,e\perp\mu}Z_e$ ($\mu\in\{x,y,z\}$) per vertex $v$. In multiplicative spin variables $\sigma_c\in\{\pm 1\}$ and $x_e\in\{\pm 1\}$, \eqref{eq:css-lift} becomes
\[
 x_e=\eta_e\prod_{c\ni e}\sigma_c.
\]
Each primal edge $e$ belongs to exactly $4$ cubes forming an elementary plaquette on the dual cubic lattice, so $\widetilde\mu_\eta(\sigma)$ is the disordered, twisted 3D plaquette Ising model~\cite{VHF16,ZCYT23}.

\begin{proposition}[Exact fiber dimension and ground-state degeneracy of 3D X-cube]\label{prop:xcube-ranks}
For every $L\ge 3$ on the periodic $L\times L\times L$ cubic torus:
\begin{enumerate}
\item $\dim_{\mathbb{F}_2}\ker M=3L-2$ (so every logical sector has constant fiber cardinality $2^{3L-2}$ under \eqref{eq:css-lift}) and $\operatorname{rank}_{\mathbb{F}_2}M=L^3-3L+2$.
\item $\operatorname{rank}_{\mathbb{F}_2}H_Z=2L^3-3L+1$, so $\dim_{\mathbb{F}_2}Z=L^3+3L-1$ and the exact ground-state degeneracy of $H_w$ is $\mathrm{GSD}=2^{6L-3}$.
\end{enumerate}
\end{proposition}

\begin{proof}
(1) A dual spin field $\sigma\in\mathbb{F}_2^{\mathbb{T}_L^3}$ lies in $\ker M$ if and only if for every dual plaquette (sum of four cubes sharing a primal edge), $\sigma$ has even parity. Along every $z$-column, this requires $\sigma_{i,j,k}+\sigma_{i+1,j,k}+\sigma_{i,j+1,k}+\sigma_{i+1,j+1,k}=0$, meaning the discrete second mixed differences $\Delta_x\Delta_y\sigma$, $\Delta_x\Delta_z\sigma$, and $\Delta_y\Delta_z\sigma$ all vanish identically. Integrating these three mixed-difference equations over $\mathbb{F}_2$ shows that $\sigma\in\ker M$ if and only if it decomposes into planar sheets
\[
 \sigma_{i,j,k}=a_i+b_j+c_k\pmod{2}
\]
for $a,b,c\in\mathbb{F}_2^L$. The map $(a,b,c)\mapsto(a_i+b_j+c_k)$ has $3L$ parameters and a $2$-dimensional kernel spanned by the constant shifts $(1,1,0)$ and $(1,0,1)$. Hence $\dim_{\mathbb{F}_2}\ker M=3L-2$ and $\operatorname{rank}M=L^3-(3L-2)=L^3-3L+2$.

(2) Eliminating $B_v^z=B_v^x B_v^y$ at every vertex leaves $2L^3$ check generators~\cite{VHF16}. Across each of the $3L$ coordinate planes $P\perp\mu\in\{x,y,z\}$, the product $\prod_{v\in P}B_v^\mu$ equals the identity. More generally, consider any check product $(B^x)^a(B^y)^b=I$ with exponent arrays $a,b\in\mathbb{F}_2^{\mathbb{T}_L^3}$. Cancellation on all $x$- and $y$-edges holds if and only if $b$ is independent of $x$ ($b=b_{j,k}$) and $a$ is independent of $y$ ($a=a_{i,k}$). Cancellation on all $z$-edges then holds if and only if $a_{i,k}+a_{i,k+1}=b_{j,k}+b_{j,k+1}$ for all $i,j,k$, which forces $a_{i,k}=\alpha_i+\gamma_k$ and $b_{j,k}=\beta_j+\gamma_k$ for some $\alpha,\beta,\gamma\in\mathbb{F}_2^L$. The resulting pair $(a,b)$ vanishes identically if and only if $\alpha_i\equiv\beta_j\equiv\gamma_k$ is a single constant. Hence the planar relations span a $(3L-1)$-dimensional relation space, yielding $\operatorname{rank}H_Z=2L^3-3L+1$, $\dim Z=L^3+3L-1$, and $\log_2\mathrm{GSD}=6L-3$.
\end{proof}

Each cube $c$ has $12$ edges, each shared with $3$ other cubes, so
\[
 \rho_X=\sup_c\,3\sum_{e\subset\partial c}\tanh(a_e/2)\le 36\tanh(a_*/2).
\]
Whenever $36\tanh(a_*/2)<1$ (e.g.\ $a_*=\log(1.05)$, where $\rho_X\approx 0.878$), Theorem~\ref{thm:lifting}(2) certifies \eqref{eq:xcube-gap-intro} uniformly above all $2^{6L-3}$ zero modes, with $w_{e,t}=w_e^t$ providing a smooth local gapped path to the X-cube fixed point.

\begin{remark}[Relation to high-temperature mixing and perturbative stability]
In $d=2$, Martinelli--Olivieri--Schonmann weak-to-strong mixing~\cite{MOS94} can enlarge the gapped region of specific homogeneous lifts (such as the 2D Ising lift of deformed toric code) beyond $\rho<1$, and general stability~\cite{BHM10,NSY22} guarantees an implicit open gapped neighborhood around fixed points. The merit of Theorem~\ref{thm:lifting} is that it supplies explicit, closed-form spectral-gap lower bounds for arbitrary spatially inhomogeneous edge weights across all sectors simultaneously, including non-Abelian $D(G)$ and subextensively degenerate 3D fracton codes; Section~\ref{sec:blocks} next extends this certification far beyond the single-site Dobrushin regime.
\end{remark}

\section{Block-Certified Spectral Gaps Beyond Single-Site Dobrushin}\label{sec:blocks}

Single-site Dobrushin bounds break down as soon as a single strong bond approaches oscillation $a_e\gg 1$, even when strong bonds are spatially isolated or dimerized. Grouping strongly coupled spins into disjoint bounded blocks overcomes this limitation for the unmodified single-star physical Hamiltonian.

\subsection{Abstract block-influence contraction and microscopic comparison}

Let $\widetilde\mu$ be a strictly positive probability measure on a finite product space $\prod_{i\in V}\mathcal{S}_i$, and partition $V=\bigsqcup_{B\in\mathcal{B}}B$ into disjoint bounded blocks. For distinct blocks $B,C\in\mathcal{B}$, define the inter-block conditional total-variation influence
\[
 c_{BC}:=\sup_{\sigma\equiv\sigma'\text{ off }C}\bigl\|\widetilde\mu_B(\cdot\mid\sigma_{B^c})-\widetilde\mu_B(\cdot\mid\sigma'_{B^c})\bigr\|_{\TV},\qquad c_{BB}:=0,
\]
and set the column-sum contraction parameter $\widehat\rho:=\max_{C\in\mathcal{B}}\sum_{B\in\mathcal{B}}c_{BC}$.

\begin{proof}[Proof of Theorem~\ref{thm:blocks} (abstract block bound)]
Consider the unit-clock block heat-bath generator $\LL_{\mathrm{block}}=\sum_{B\in\mathcal{B}}(P_B-I)$, where $P_B f=\mathbb{E}_{\widetilde\mu}[f\mid B^c]$ resamples block $B$ jointly from its exact conditional law given $B^c$. Viewing each block $B$ as a single super-variable taking values in $\mathcal{S}_B=\prod_{i\in B}\mathcal{S}_i$ (cf.~\cite{RvH13}), the influence matrix of $\LL_{\mathrm{block}}$ is precisely $(c_{BC})$ with column sum $\le\widehat\rho<1$. Applying Lemma~\ref{lem:dobrushin-gap} on the block product space yields
\[
 \gap(-\LL_{\mathrm{block}})\ge 1-\widehat\rho,
\]
meaning that for every observable $f\in L^2(\widetilde\mu)$,
\[
 (1-\widehat\rho)\Var_{\widetilde\mu}(f)
 \le\langle f,-\LL_{\mathrm{block}}f\rangle_{\widetilde\mu}
 =\sum_{B\in\mathcal{B}}\widetilde\mu\bigl[\Var(f\mid B^c)\bigr].
\]
By hypothesis, conditioned on any exterior assignment on $B^c$, the microscopic dynamics inside block $B$ satisfies the conditional Poincar\'e inequality $\Var(f\mid B^c)\le g_{\mathrm{in}}^{-1}\EE_{\mathrm{micro},B}(f\mid B^c)$, where $\EE_{\mathrm{micro},B}(f\mid B^c)=\sum_{i\in B}\mathbb{E}[\Var(f\mid\sigma_{-i})\mid B^c]$. Taking expectation over $B^c$ and summing over all \emph{disjoint} blocks $B\in\mathcal{B}$ counts every microscopic site $i\in V$ exactly once:
\[
 \sum_{B\in\mathcal{B}}\widetilde\mu\bigl[\Var(f\mid B^c)\bigr]
 \le g_{\mathrm{in}}^{-1}\sum_{B\in\mathcal{B}}\sum_{i\in B}\widetilde\mu\bigl[\Var(f\mid\sigma_{-i})\bigr]
 =g_{\mathrm{in}}^{-1}\EE_{\mathrm{micro}}(f).
\]
Combining the two inequalities proves $\gap_{\mathrm{micro}}\ge(1-\widehat\rho)g_{\mathrm{in}}$.
\end{proof}

\subsection{Paired-block certification for unmodified \texorpdfstring{$D(G)$}{D(G)} and explicit benchmarks}

\begin{proof}[Proof of Theorem~\ref{thm:blocks} (paired-block $D(G)$ bound \eqref{eq:paired-intro})]
On the even $d$-dimensional cubical torus $\mathbb{T}_L^d$ ($L\ge 4$ even), partition the vertices into disjoint adjacent pairs $B=\{(2r,x_2,\dots,x_d),(2r+1,x_2,\dots,x_d)\}$. This partition is purely analytical; the microscopic single-star Hamiltonian $H_w$ in \eqref{eq:dg-ham} is unchanged. Allow an arbitrarily large fixed oscillation $J\ge 0$ on every internal paired edge $e_{\mathrm{int}}(B)$ and oscillation at most $k\ge 0$ on every external edge joining distinct pairs.

Fix a flat sector $\eta$ and consider the conditional Gibbs law of pair $B=\{i_1,i_2\}$ given $B^c$ under \eqref{eq:dg-lifted-gibbs}:
\[
 \widetilde\mu_{\eta,B}(g_{i_1},g_{i_2}\mid B^c)
 \propto w_{e_{\mathrm{int}}}\bigl(g_{i_1}\eta_{i_1 i_2}g_{i_2}^{-1}\bigr)
 \prod_{\substack{e=(i,j)\\i\in B,\,j\in B^c}}w_e\bigl(g_i\eta_{ij}g_j^{-1}\bigr).
\]
\emph{Cancellation of the internal coupling $J$ in $c_{BC}$.} Changing the spins on an adjacent pair $C\ne B$ leaves the internal factor $w_{e_{\mathrm{int}}}(g_{i_1}\eta_{i_1 i_2}g_{i_2}^{-1})$ unchanged and alters only the external boundary factors $e:B\leftrightarrow C$, tilting the joint conditional density of $(g_{i_1},g_{i_2})$ by a factor in $[e^{-a_e},e^{a_e}]$ per edge $e$ connecting $B$ and $C$. Sequential application of Lemma~\ref{lem:tv-tilt} and the TV triangle inequality therefore yield
\[
 c_{BC}\le\sum_{e:B\leftrightarrow C}\tanh(a_e/2),
\]
independent of $J$. Each pair $B$ has $2\cdot(2d-1)=4d-2$ external incident bonds ($6$ in $d=2$, $10$ in $d=3$), so summing over $B\ne C$ gives $\widehat\rho\le(4d-2)\tanh(k/2)$ independently of $J$ and $\eta$.

\emph{Internal two-site microscopic gap.} Conditioned on any fixed exterior assignment on $B^c$, the internal pair $B=\{i_1,i_2\}$ is a $2$-site spin system whose two sites interact solely through the single internal edge $e_{\mathrm{int}}(B)$ of oscillation $\le J$. By Lemma~\ref{lem:tv-tilt}, its $2\times 2$ single-site influence matrix has off-diagonal entries $\le\tanh(J/2)$, so Lemma~\ref{lem:dobrushin-gap} gives $g_{\mathrm{in}}\ge 1-\tanh(J/2)$ uniformly in $B^c$ and $\eta$.

Applying the abstract block bound gives $\gap_{\mathrm{phys},\eta}\ge\gap_{\mathrm{lift},\eta}\ge[1-(4d-2)\tanh(k/2)][1-\tanh(J/2)]$, and combining with the plaquette penalty $U$ proves \eqref{eq:paired-intro}. Moreover, under arbitrary shared site pins, pair distance is at least $\lfloor(w-1)/2\rfloor$ and the single-site probability floor is $|G|^{-1}e^{-J-(2d-1)k}$, so Theorem~\ref{thm:criterion} also holds with logarithmic overlaps.
\end{proof}

\begin{figure}[ht]
\centering
\includegraphics[width=\textwidth]{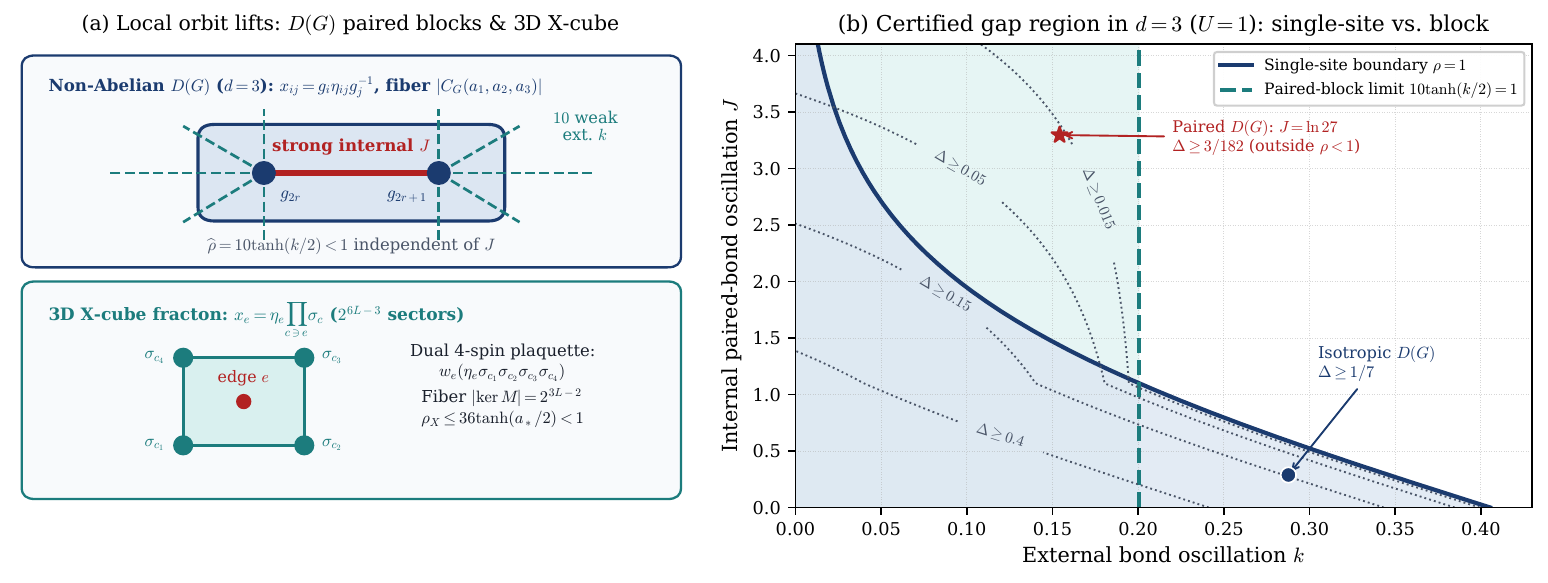}
\caption{(a) Local orbit lifts for non-Abelian $D(G)$ (paired-block partition with arbitrary internal bond oscillation $J$ and $10$ external bonds of oscillation $k$ in $d=3$) and for the 3D X-cube fracton code (dual $4$-spin plaquette Ising interaction with constant fiber $|\ker M|=2^{3L-2}$ across all $2^{6L-3}$ sectors). (b) Certified spectral-gap regions in the $(k,J)$ plane for $d=3$, $U=1$: single-site Dobrushin ($\rho<1$, shaded blue) versus the paired-block certified region ($10\tanh(k/2)<1$, shaded mint, extending to arbitrarily large $J$), together with gap contours and the explicit 3D $D(G)$ benchmarks $\Delta\ge 1/7$ ($a_*\le\log(4/3)$) and $\Delta\ge 3/182$ ($J=\log 27$, $k=\log(7/6)$).}
\label{fig:orbit-lifting}
\end{figure}

\paragraph{Explicit benchmarks outside the single-site regime.}
Take $U=1$, internal paired-bond oscillation $J=\log 27$, and external bond oscillation $k=\log(7/6)$ (allowing arbitrary spatial disorder within these bounds). In $d=3$, the single-site Dobrushin sum reaches $13/14+5/13\approx 1.313>1$ and fails, whereas Theorem~\ref{thm:blocks} certifies $E_{D_{G,3}+1}\ge(1-10/13)(1-13/14)=3/182$ for the unmodified single-star Hamiltonian (and $E_{D_{G,2}+1}\ge 1/26$ in $d=2$; see Table~\ref{tab:benchmarks} and Figure~\ref{fig:orbit-lifting}(b)).

\begin{table}[ht]
\centering\footnotesize
\setlength{\tabcolsep}{4pt}
\begin{tabular}{llccc}
\toprule
Model & Regime ($U=1$) & Ground states & Method & Certified gap $\Delta$ \\
\midrule
2D $D(S_3)$, $D(A_5)$, $\mathbb{Z}_3$ & $a_*\le\log(3/2)$ & $8,\,22,\,9$ & Single-site (Thm.~\ref{thm:lifting}) & $\ge 1/5$ \\
3D $D(G)$ (e.g.\ $\mathbb{Z}_3$) & $a_*\le\log(4/3)$ & $D_{G,3}$ ($27$) & Single-site (Thm.~\ref{thm:lifting}) & $\ge 1/7$ \\
3D X-cube fracton & $a_*\le\log(1.05)$ & $2^{6L-3}$ & CSS lift (Thm.~\ref{thm:lifting}) & $\ge 1-36\tanh(a_*/2)$ \\
2D $D(G)$ paired & $J=\log 27,\,k=\log(7/6)$ & $D_{G,2}$ & Paired block (Thm.~\ref{thm:blocks}) & $\ge 1/26$ \\
3D $D(G)$ paired & $J=\log 27,\,k=\log(7/6)$ & $D_{G,3}$ & Paired block (Thm.~\ref{thm:blocks}) & $\ge 3/182$ \\
\bottomrule
\end{tabular}
\caption{Explicit disorder-tolerant spectral-gap benchmarks certified for unmodified single-star RK Hamiltonians (allowing arbitrary spatial variation of edge weights within the stated oscillation bounds).}
\label{tab:benchmarks}
\end{table}

\section{Potts Deformations of \texorpdfstring{$D(G)$}{D(G)} and the Order-Four Critical Threshold}\label{sec:potts-dichotomy}

Having established explicit Dobrushin and paired-block spectral gaps for general spatially disordered weights, we now specialize to the homogeneous 2D Potts-deformed quantum double Hamiltonian $H_G(\beta)=\sum_i h_i(\beta)+U\sum_p(1-B_p)$ with identity-edge weight $\omega(x)=\exp(\beta N(x))$ ($q=|G|\ge 2$, $\beta_c(q)=\log(1+\sqrt{q})$), and prove Theorem~\ref{thm:potts-dichotomy}.

\subsection{Subcritical uniform gap across all twisted sectors via contractible squares}

On the periodic torus $\mathbb{T}_L^2$, opening a single periodic coordinate produces a cylinder carrying a noncontractible holonomy loop on which a twisted flat connection $\eta$ cannot be globally untwisted. To pass directly to planar untwisted Potts measures---where subcritical strong spatial mixing is available on simply connected domains---we instead cover $\mathbb{T}_L^2$ by translates of a contractible $\ell\times\ell$ square $Q$ on which $\eta|_Q$ trivializes locally.

\begin{proof}[Proof of Theorem~\ref{thm:potts-dichotomy}(1)]
In the subcritical regime $0\le\beta<\beta_c(q)$, Beffara--Duminil-Copin~\cite[Theorems~1--3]{BDC12} establish exponential decay of planar random-cluster (FK) connectivities at $p(\beta)=1-e^{-\beta}<p_c(q)=\sqrt{q}/(1+\sqrt{q})$, and Alexander~\cite{Alex04} (equivalently Martinelli--Olivieri--Schonmann~\cite{MOS94}) yields strong spatial mixing on finite squares: for every square $Q$, every $D\subset Q$, and any two exterior colorings $\tau,\tau'$ differing at a single boundary site $z\in\partial Q$,
\begin{equation}
 \|\mu_D^\tau-\mu_D^{\tau'}\|_{\TV}\le b\,e^{-a\,\dist(z,D)}
 \label{eq:potts-ssm}
\end{equation}
with size-independent constants $a,b>0$ (cf.~\cite[Definition~2.1, Eq.~(2)]{BCSV19}).

Fix any flat sector representative $\eta$ on $\mathbb{T}_L^2$ and an integer $\ell\ge 1$. Whenever $L>2\ell+4$, every $\ell\times\ell$ square $Q$ together with its $1$-site exterior boundary collar $\partial Q$ embeds injectively into a contractible planar patch of $\mathbb{T}_L^2$ (no self-overlap of $\partial Q$). By flatness of $\eta$, parallel transport from a basepoint in $Q$ yields $u_i\in G$ on $Q\cup\partial Q$ such that $\eta_{ij}=u_i u_j^{-1}$ for every edge meeting $Q$. The sitewise bijection $\tilde g_i=g_i u_i$ on $Q\cup\partial Q$ converts every internal and boundary-crossing bond weight $\exp(\beta\mathbf{1}_{\{g_i\eta_{ij}g_j^{-1}=1_G\}})$ into the untwisted Potts interaction $\exp(\beta\mathbf{1}_{\{\tilde g_i=\tilde g_j\}})$, intertwining the conditional law $\widetilde\mu_{\eta,Q}(\cdot\mid\partial Q)$ and its internal single-site heat baths identically with an ordinary $\ell\times\ell$ Potts square with fixed boundary coloring.

Consider the continuous-time block-resampling generator $\LL_{\mathrm{sq}}=\frac{L^2}{\ell^2}(K-I)$, where $K=\frac{1}{L^2}\sum_{Q}P_Q$ selects uniformly among all $L^2$ translates of an $\ell\times\ell$ square on $\mathbb{T}_L^2$ and resamples $Q$ from its exact conditional law under $\widetilde\mu_\eta$. Couple one step of $K$ from two spin configurations $\sigma,\sigma'$ differing at a single vertex $z\in\mathbb{T}_L^2$:
\begin{itemize}
\item For each of the $\ell^2$ squares $Q$ containing $z$, the boundary $\partial Q$ agrees in $\sigma$ and $\sigma'$, so resampling $Q$ identically erases the disagreement at $z$.
\item For each of the $4\ell$ squares $Q$ having $z\in\partial Q$, split $Q$ into the near ball $B_r(z)\cap Q$ (at most $(2r+1)^2$ sites) and the far set $D=\{x\in Q:\,\dist(x,z)\ge r\}$. By the $\eta$-trivialization above and \eqref{eq:potts-ssm}, maximally coupling the marginal on $D$ produces a disagreement on $D$ with probability at most $be^{-ar}$ (affecting at most $\ell^2$ sites), while completing conditionally on $B_r(z)\cap Q$ creates at most $(2r+1)^2$ disagreements. Hence each boundary-touching square creates at most $M_\ell:=(2r+1)^2+\ell^2 b e^{-ar}$ expected disagreements.
\item For all remaining squares ($z\notin Q\cup\partial Q$), both conditionals coincide and create zero disagreements.
\end{itemize}
Averaging over all $L^2$ squares gives expected Hamming distance after one step of $K$:
\[
 \mathbb{E}\bigl[d_H(K\sigma,K\sigma')\bigr]\le 1-\frac{\ell^2}{L^2}+\frac{4\ell M_\ell}{L^2}.
\]
Choosing $r=\lceil(3/a)\log(2+\ell)\rceil$ makes $\ell^2 b e^{-ar}=O(\ell^{-1})$ and $M_\ell=O((\log\ell)^2)$, so fixing $\ell=\ell(q,\beta_*)$ sufficiently large ensures $4\ell M_\ell<\ell^2/2$. Then $K$ contracts expected Hamming distance by $1-\ell^2/(2L^2)$, so the continuous-time generator $\LL_{\mathrm{sq}}=\frac{L^2}{\ell^2}(K-I)$ has infinitesimal Hamming drift at most $-1/2$ and hence spectral gap $\gap(-\LL_{\mathrm{sq}})\ge 1/2$ (by path coupling as in Lemma~\ref{lem:dobrushin-gap}).

Let $b_\ell(\beta)>0$ be the minimum unit-clock single-site heat-bath gap of an untwisted $\ell\times\ell$ Potts square over its finitely many ($q^{4\ell}$) boundary colorings. Applying conditional Poincar\'e inside every square $Q$ and summing over all $L^2$ translates (each vertex belongs to exactly $\ell^2$ translates) gives
\begin{align*}
 \frac{1}{2}\Var_{\widetilde\mu_\eta}(f)
 &\le\langle f,-\LL_{\mathrm{sq}}f\rangle_{\widetilde\mu_\eta}
 =\frac{1}{\ell^2}\sum_Q\widetilde\mu_\eta\bigl[\Var(f\mid Q^c)\bigr]\\
 &\le\frac{1}{\ell^2 b_\ell(\beta)}\sum_Q\sum_{i\in Q}\widetilde\mu_\eta\bigl[\Var(f\mid\sigma_{-i})\bigr]
 =\frac{1}{b_\ell(\beta)}\EE_1(f),
\end{align*}
proving $\gap_{\mathrm{phys},\eta}\ge\gap_{\mathrm{lift},\eta}\ge b_\ell(\beta)/2$ for all $L>2\ell+4$ (finitely many $3\le L\le 2\ell+4$ have strictly positive finite-volume gaps bounded continuously on $[0,\beta_*]$). Finally, by stochastic monotonicity of planar FK connectivities in $p(\beta)=1-e^{-\beta}$, the strong spatial mixing constants $(a,b)$ at $\beta_*<\beta_c(q)$ hold uniformly for all $\beta\in[0,\beta_*]$, so a single fixed $\ell$ works across the entire compact interval $[0,\beta_*]$; continuity of $b_\ell(\beta)>0$ on $[0,\beta_*]$ completes the proof.
\end{proof}

\subsection{Critical first-order bottleneck on the physical quotient (\texorpdfstring{$q>4$}{q > 4})}

The proof of Theorem~\ref{thm:potts-dichotomy}(2) splits cleanly into three ingredients: descending an FK phase-coexistence bottleneck to a gauge-invariant physical edge observable (Lemma~\ref{lem:fk-descent}), a universal twisted-sector canonical-path lower bound (Lemma~\ref{lem:row-major}), and the trivial-sector identity-edge density jump.

\begin{lemma}[Edwards--Sokal descent of increasing FK bottlenecks to physical edges]\label{lem:fk-descent}
Let $\mu,\pi$ be the periodic $q$-state Potts spin and FK bond laws on $\mathbb{T}_L^2$ coupled via Edwards--Sokal at $p=1-e^{-\beta}\in(0,1)$ (retaining each monochromatic edge independently with probability $p$). Let $S$ be any increasing FK bond event with internal one-bond boundary $\partial S=\{\xi\in S:\,\exists\,e\in\xi,\;\xi-e\notin S\}$, and define $F(\sigma):=\mathbb{P}(\xi\in S\mid\sigma)$. Then:
\begin{enumerate}
\item $F$ depends solely on the equality-edge indicators $\mathbf{1}_{\{\sigma_i=\sigma_j\}}=\mathbf{1}_{\{x_{ij}=1_G\}}$, so $F$ is $S_q$-invariant and descends to a physical edge observable in the trivial sector $\eta\equiv 1_G$.
\item $\Var_\mu(F)\ge\pi(S)\pi(S^c)-|E|\pi(\partial S)$, where $|E|=2L^2$.
\item Under the unit-clock single-site Potts heat-bath Dirichlet form $\EE_1$, there is a constant $C_{q,\beta}<\infty$ (independent of $L$ and $S$) such that
\begin{equation}
 \EE_1(F)\le C_{q,\beta}\,L^2\,\pi(\partial S).
 \label{eq:fk-dirichlet}
\end{equation}
\end{enumerate}
\end{lemma}

\begin{proof}
(1) Given $\sigma$, the conditional law of $\xi$ sets $\xi_e=0$ on non-monochromatic edges ($\sigma_i\ne\sigma_j$) and sets $\xi_e\sim\mathrm{Bernoulli}(p)$ independently on monochromatic edges ($\sigma_i=\sigma_j$). Since $\sigma_i=\sigma_j\iff x_{ij}=\sigma_i\sigma_j^{-1}=1_G$ in the trivial sector, $F(\sigma)$ is an explicit function of the physical edge indicators $(\mathbf{1}_{\{x_e=1_G\}})_{e\in E}$ alone.

(2) By the law of total variance, $\Var_\mu(F)=\Var_\pi(\mathbf{1}_S)-\mathbb{E}_\mu[\Var(\mathbf{1}_S\mid\sigma)]=\pi(S)\pi(S^c)-\mathbb{E}_\mu[\Var(\mathbf{1}_S\mid\sigma)]$. Given $\sigma$, the bond variables $(\xi_e)_{e\in E}$ are mutually independent; resampling a single bond $\xi_e\mapsto\xi'_e$ changes $\mathbf{1}_S$ only if the larger of $\{\xi,\xi'\}$ lies in $\partial S$. Applying the Efron--Stein inequality conditionally on $\sigma$ and averaging over $\sigma$ yields
\[
 \mathbb{E}_\mu\bigl[\Var(\mathbf{1}_S\mid\sigma)\bigr]
 \le\frac{1}{2}\sum_{e\in E}\mathbb{E}\bigl[\bigl(\mathbf{1}_S(\xi)-\mathbf{1}_S(\xi^{(e)})\bigr)^2\bigr]
 \le\sum_{e\in E}\pi(\partial S)=|E|\pi(\partial S),
\]
which gives $\Var_\mu(F)\ge\pi(S)\pi(S^c)-|E|\pi(\partial S)$.

(3) Write $\EE_1(F)=\frac{1}{2}\sum_{i\in\mathbb{T}_L^2}\mathbb{E}[(F(\sigma')-F(\sigma))^2]$, where $\sigma'$ is obtained from $\sigma$ by resampling $\sigma_i$ from its single-site conditional law. Couple the conditional FK realizations $\xi$ (from $\sigma$) and $\xi'$ (from $\sigma'$) using shared i.i.d.\ $\mathrm{Uniform}[0,1]$ thinning variables $(U_e)_{e\in E}$ (setting $\xi_e=\mathbf{1}_{\{\sigma_u=\sigma_v,\,U_e\le p\}}$). By Jensen's inequality,
\[
 \bigl(F(\sigma')-F(\sigma)\bigr)^2
 =\Bigl(\mathbb{E}\bigl[\mathbf{1}_S(\xi')-\mathbf{1}_S(\xi)\mid\sigma,\sigma'\bigr]\Bigr)^2
 \le\mathbb{P}\bigl(\mathbf{1}_S(\xi')\ne\mathbf{1}_S(\xi)\mid\sigma,\sigma'\bigr).
\]
Because $\sigma$ and $\sigma'$ differ only at vertex $i$, the bond configurations $\xi$ and $\xi'$ differ on at most the $4$ edges incident to $i$. Whenever $\mathbf{1}_S(\xi')\ne\mathbf{1}_S(\xi)$, assume by symmetry of $(\sigma,\sigma')$ that $\xi\in S$ and $\xi'\notin S$. Since $S$ is an increasing event, deleting the at most $4$ edges of $\xi\setminus\xi'$ one by one from $\xi$ (which moves monotonically downward to $\xi\cap\xi'\notin S$) must step from $S$ to $S^c$ at some intermediate state $\tilde\xi\in\partial S$ differing from $\xi$ on at most $3$ edges incident to $i$. For $0<p<1$, changing a single bond alters the FK weight by a ratio at most
$K_{q,p}:=\max\{p/(1-p),q(1-p)/p\}$ in either direction: deleting a bridge contributes the additional factor $q$. Thus $\pi(\xi)\le K_{q,p}^3\pi(\tilde\xi)$, and each $\tilde\xi\in\partial S$ has at most $2^4=16$ extensions $\xi$ differing only on the $4$ edges incident to $i$. Summing over all $L^2$ vertices $i$ yields \eqref{eq:fk-dirichlet}. At $p=0$, the conditional FK configuration is identically empty and $F$ is constant, so the inequality is trivial.
\end{proof}

\begin{lemma}[Universal twisted-sector canonical-path lower bound]\label{lem:row-major}
For every finite group $G$ of order $q=|G|\ge 2$, every finite $\beta\ge 0$, every $L\ge 3$, and every flat sector representative $\eta$ on $\mathbb{T}_L^2$, the lifted and physical single-site heat-bath gaps satisfy
\begin{equation}
 \gap_{\mathrm{phys},\eta}\ge\gap_{\mathrm{lift},\eta}\ge\frac{1}{qL^2}\exp\bigl[-\beta(4L+12)\bigr].
 \label{eq:row-major}
\end{equation}
\end{lemma}

\begin{proof}
Order the $L^2$ vertices of $\mathbb{T}_L^2$ in row-major order $v_1,\dots,v_{L^2}$. For every ordered pair of lifted spin states $(s,t)\in(G^{\mathbb{T}_L^2})^2$, construct the canonical single-site path $\gamma(s,t)=(z^{(0)},z^{(1)},\dots,z^{(L^2)})$ from $z^{(0)}=s$ to $z^{(L^2)}=t$ by replacing vertex $v_k$'s spin from $s_{v_k}$ to $t_{v_k}$ at step $k$, so $z^{(k)}$ agrees with $t$ on the prefix $P_k=\{v_1,\dots,v_k\}$ and with $s$ on the suffix $P_k^c=\{v_{k+1},\dots,v_{L^2}\}$. Define the \emph{complementary} splice state $w^{(k)}$ to agree with $s$ on $P_k$ and with $t$ on $P_k^c$.

Every edge inside $P_k$ or inside $P_k^c$ contributes the same pair of bond weights to $\widetilde\mu_\eta(s)\widetilde\mu_\eta(t)$ as to $\widetilde\mu_\eta(z^{(k)})\widetilde\mu_\eta(w^{(k)})$ in any flat sector $\eta$; only edges crossing the cut $\partial P_k$ between $P_k$ and $P_k^c$ can differ. Writing $P_k$ as $r$ full rows plus the first $c$ vertices of row $r$, $\partial P_k$ consists of at most $2$ horizontal edges (on row $r$, including wrap-around) and $2L$ vertical edges ($L-c$ between rows $r-1$ and $r$, $c$ between rows $r$ and $r+1$, and $L$ across the wrap-around between rows $0$ and $L-1$), i.e.\ at most $2L+2$ crossing bonds in total. Since each bond weight lies in $[1,e^\beta]$ and changing the single spin $v_k$ between $z^{(k-1)}$ and $z^{(k)}$ alters at most $4$ incident bonds,
\[
 \widetilde\mu_\eta(s)\widetilde\mu_\eta(t)
 \le e^{2\beta(2L+2)}\widetilde\mu_\eta(z^{(k)})\widetilde\mu_\eta(w^{(k)})
 \le e^{\beta(4L+8)}\widetilde\mu_\eta(z^{(k-1)})\widetilde\mu_\eta(w^{(k)}).
\]
Furthermore, for fixed $k$ and transition edge $e=(z^{(k-1)},z^{(k)})$, the map $(s,t)\mapsto w^{(k)}$ is injective on paths traversing $e$ (recovering $s|_{P_k}=w^{(k)}|_{P_k}$, $s|_{P_k^c}=z^{(k-1)}|_{P_k^c}$, $t|_{P_k}=z^{(k)}|_{P_k}$, and $t|_{P_k^c}=w^{(k)}|_{P_k^c}$), while every single-site transition rate obeys $q(z^{(k-1)},z^{(k)})\ge q^{-1}e^{-4\beta}$. Applying the canonical-path Cauchy--Schwarz bound to $\Var_{\widetilde\mu_\eta}(f)=\frac{1}{2}\sum_{s,t}\widetilde\mu_\eta(s)\widetilde\mu_\eta(t)|f(t)-f(s)|^2$ (path length $\le L^2$, summing $\widetilde\mu_\eta(w^{(k)})\le 1$) gives $\gap_{\mathrm{lift},\eta}^{-1}\le qL^2 e^{\beta(4L+12)}$, proving \eqref{eq:row-major}.
\end{proof}

\begin{proof}[Proof of Theorem~\ref{thm:potts-dichotomy}(2)]
For every $q>4$, Duminil-Copin--Gagnebin--Harel--Manolescu--Tassion~\cite[Theorems~1.1--1.2]{DGHMT21} prove phase coexistence (distinct free and wired infinite-volume FK states $\phi^0\ne\phi^1$ at $p_c=\sqrt{q}/(1+\sqrt{q})$), which supplies the input to Gheissari--Lubetzky~\cite[Theorem~2, \S4.1]{GL18}: there exists an increasing six-loop FK event $S$ on $\mathbb{T}_L^2$ satisfying
\begin{equation}
 \pi(S)>0,\qquad \pi(S^c)\ge\delta_0>0,\qquad \pi(\partial S)\le C e^{-cL}\pi(S),
 \label{eq:gl-bottle}
\end{equation}
for constants $\delta_0,C,c>0$ depending only on $q$. Applying Lemma~\ref{lem:fk-descent} to $S$, for all sufficiently large $L$ we have $|E|\pi(\partial S)\le\frac{1}{2}\pi(S)\pi(S^c)$, so $\Var_\mu(F)\ge\frac{1}{2}\pi(S)\pi(S^c)>0$ and
\[
 \frac{\EE_1(F)}{\Var_\mu(F)}\le 2 C_{q,\beta_c} L^2\,\frac{\pi(\partial S)}{\pi(S)\pi(S^c)}\le C'_q e^{-c'_q L}.
\]
Because $F$ descends to a physical edge observable in the trivial sector $\eta\equiv 1_G$, centering $F_0=F-\mu(F)$, multiplying by the trivial-sector RK amplitudes $\sqrt{\mu_1}$, and extending by zero to all other sectors produces a nonzero physical trial vector orthogonal to all $D_{G,2}$ zero-energy ground states of $H_G(\beta_c)$. This proves $\Delta_L(\beta_c)\le\gap_{\mathrm{phys},1}\le C'_q e^{-c'_q L}$. Combining with Lemma~\ref{lem:row-major} and the plaquette penalty $U>0$ yields \eqref{eq:potts-first-order}.

Finally, to establish the jump discontinuity in the trivial-sector identity-edge density
\[
 n_L(\beta):=(2L^2)^{-1}\langle\psi_{1,L,\beta},\widehat N\psi_{1,L,\beta}\rangle=\mu_{L,\beta}(x_e=1_G),
\]
recall that Edwards--Sokal equates the FK single-bond density to $\phi_{L,p}(\xi_e=1)=p(\beta)\,n_L(\beta)$. For $q>4$, the extremal critical infinite-volume FK states satisfy $\phi^0_{p_c}\preceq\phi^1_{p_c}$ and $\phi^0_{p_c}\ne\phi^1_{p_c}$~\cite{DGHMT21}. Under a monotone Strassen coupling $(\xi^0,\xi^1)$ with $\xi^0\le\xi^1$ almost surely, $\phi^0_{p_c}\ne\phi^1_{p_c}$ forces $\mathbb{P}(\xi^1_e>\xi^0_e)>0$ for some edge $e$, and hence for every edge by translation and rotation invariance; thus $\phi^0_{p_c}(\xi_e=1)<\phi^1_{p_c}(\xi_e=1)$. Off criticality ($p\ne p_c$), the free and wired infinite-volume FK measures coincide ($\phi^0_p=\phi^1_p=:\phi_p$~\cite[\S1.3]{DGHMT21}) and stochastically sandwich the periodic torus law $\phi_{L,p}$ via domain monotonicity, giving $\lim_{L\to\infty}\phi_{L,p}(\xi_e=1)=\phi_p(\xi_e=1)$. By weak continuity of the extremal measures from below and above $p_c$,
\[
 \lim_{p\uparrow p_c}\phi_p(\xi_e=1)=\phi^0_{p_c}(\xi_e=1)<\phi^1_{p_c}(\xi_e=1)=\lim_{p\downarrow p_c}\phi_p(\xi_e=1).
\]
Dividing by $p_c>0$ establishes the claimed jump discontinuity of $\lim_{\beta\to\beta_c^\pm}\lim_{L\to\infty}n_L(\beta)$.
\end{proof}

\subsection{Continuous criticality (\texorpdfstring{$q\in\{2,3,4\}$}{q in {2,3,4}}) across all twisted sectors}

At criticality $\beta=\beta_c(q)$ ($q\in\{2,3,4\}$), correlations decay algebraically rather than exponentially, so finite-size squares no longer contract in Hamming distance. Instead, we cut $\mathbb{T}_L^2$ along a macroscopic coordinate cross $D_0$ into a single contractible $(L-1)\times(L-1)$ square $Q_0$ on which $\eta$ untwists. Inside $Q_0$, RSW box-crossing bounds produce a closed dual FK circuit $\mathcal{S}_0$ surrounding the shifted cross $D_m\cap Q_0$ and shielding it from the pinned boundary $\partial Q_0$; a four-step block Gibbs sweep $(Q_0,v_1,v_2,Q_m)$ then couples any two configurations across the entire twisted torus.

\begin{lemma}[Twisted-torus transfer via crossing cuts and dual FK shielding]\label{lem:twisted-transfer}
Fix $q=|G|\in\{2,3,4\}$, $\beta=\beta_c(q)$, and a flat sector representative $\eta$ on $\mathbb{T}_L^2$ ($L\ge 8$). Set $m=\lfloor L/2\rfloor$, define the two crossing cuts
\[
 D_0=\{x\in\mathbb{T}_L^2:\,x_1=0\text{ or }x_2=0\},\qquad
 D_m=\{x\in\mathbb{T}_L^2:\,x_1=m\text{ or }x_2=m\},
\]
intersecting in the two vertices $v_1=(0,m)$ and $v_2=(m,0)$, and let $Q_j=\mathbb{T}_L^2\setminus D_j$ ($j=0,m$). Let $g_{\mathrm{box}}(L)>0$ be the minimum single-site heat-bath spectral gap of the untwisted critical $q$-state Potts model on an open $(L-1)\times(L-1)$ square over all fixed boundary colorings. Then:
\begin{enumerate}
\item Conditioned on any fixed spin assignment on $D_j$, trivializing $\eta$ on the contractible open square $Q_j$ converts $\widetilde\mu_\eta(\cdot\mid D_j)$ into the ordinary critical Potts law on an $(L-1)$-square with fixed boundary colors (with opposite sides of $Q_j$ carrying separate exterior copies of each torus pin on $D_j$).
\item Under the ordinary fully wired critical FK measure $\phi^1_{Q_0}$ on $Q_0$, the event $\mathcal{S}_0$ that a dual closed circuit inside $Q_0\cup\partial Q_0$ separates $D_m\cap Q_0$ from $\partial Q_0$ has probability
\[
 \phi^1_{Q_0}(\mathcal{S}_0)\ge p_{\mathrm{shield}}(L):=
 \begin{cases}
  c L^{-C}, & q\in\{2,3\},\\
  \exp[-C(\log L)^2], & q=4,
 \end{cases}
\]
for constants $C,c>0$ depending only on $q$.
\item Consequently, the lifted single-site heat-bath gap and the physical flat-sector gap satisfy
\begin{equation}
 \gap_{\mathrm{phys},\eta}\ge\gap_{\mathrm{lift},\eta}\ge c_q\,p_{\mathrm{shield}}(L)\,g_{\mathrm{box}}(L)
 \label{eq:twisted-transfer}
\end{equation}
uniformly over all flat twisted sectors $\eta$.
\end{enumerate}
\end{lemma}

\begin{proof}
(1) Since $Q_j$ is a contractible $(L-1)\times(L-1)$ square and $\eta$ is flat on every plaquette, parallel transport from a basepoint in $Q_j$ produces $u_i\in G$ on $Q_j$ together with distinct lifted boundary multipliers on each of the four sides of $\partial Q_j$ such that the bijection $g_i\mapsto g_i u_i$ turns every internal and boundary-crossing bond weight $\exp(\beta\mathbf{1}_{\{g_i\eta_{ij}g_j^{-1}=1_G\}})$ into the untwisted equality weight $\exp(\beta\mathbf{1}_{\{\tilde g_i=\tilde g_j\}})$, intertwining the single-site heat baths identically.

(2) Inside $Q_0=\{1,\dots,L-1\}^2$, the cross $D_m\cap Q_0$ consists of four arms meeting at $(m,m)$ with four tips $(1,m),(L-1,m),(m,1),(m,L-1)$ adjacent to $\partial Q_0$. Construct $\mathcal{S}_0$ as the intersection of $O(\log L)$ decreasing primal FK events:
\begin{itemize}
\item \emph{Four tip caps:} close the $O(1)$ primal bonds within distance $2$ of each tip (including the four boundary edges joining the tips to $\partial Q_0$), enclosing each tip in a dual cap at constant probability cost $c_1(q)>0$ by uniform finite energy.
\item \emph{Dyadic flank corridors:} along each of the four arms, cover both flanks at dyadic distances $s=2^k$ ($1\le s\le m/4$) from its tip by overlapping aspect-ratio-$3$ rectangles (e.g.\ $[s/2,2s]\times[m+1,m+s/2]$ and $[s/2,s]\times[m+1,m+s]$ on the upper flank of the left horizontal arm) lying strictly inside $Q_0\setminus(D_m\cap Q_0)$, requiring a dual crossing across each rectangle so consecutive crossings glue into continuous dual paths from the tip caps to distance $m/4$ from the corners.
\item \emph{Four central quadrants:} connect the four flank pairs across the four macroscopic quadrants around $(m,m)$ (e.g.\ $[\lfloor m/4\rfloor,m-1]\times[m+1,L-1-\lfloor m/4\rfloor]$ in the upper-left quadrant) via four dual rectangle crossings.
\end{itemize}
Every dual-crossing event is decreasing in the primal FK configuration, so FKG for $\phi^1_{Q_0}$ bounds $\phi^1_{Q_0}(\mathcal{S}_0)$ below by the product of the individual event probabilities. By self-dual planar duality and RSW bounds under arbitrary (in particular wired) boundary conditions, each rectangle crossing has probability $\ge c_0>0$ for $q\in\{2,3\}$~\cite[Theorem~7]{DCST17} (yielding $c_1 c_0^{C\log L}=cL^{-C}$) and $\ge c_0 s^{-\gamma}$ at scale $s$ for $q=4$~\cite[Theorem~3.4]{GL18} (yielding $\prod_{k=1}^{O(\log L)} c_0 2^{-\gamma k}=\exp[-C(\log L)^2]$).

(3) For any two boundary colorings $\tau,\tau'$ on $D_0$, monotone edge-by-edge Edwards--Sokal exploration of $Q_0$ starting from $\partial Q_0$ is stochastically dominated by $\phi^1_{Q_0}$. Stopping the exploration at the outermost dual closed circuit witnessing $\mathcal{S}_0$ leaves the unexplored interior (which contains $D_m\cap Q_0$) conditionally free in both laws, coupling the two samples identically on $D_m\cap Q_0$ with probability at least $\phi^1_{Q_0}(\mathcal{S}_0)\ge p_{\mathrm{shield}}(L)$.

Consider now the four-block random-scan Markov kernel $P_4=\frac{1}{4}(P_{v_1}+P_{v_2}+P_{Q_0}+P_{Q_m})$ on $G^{\mathbb{T}_L^2}$, where each $P_B$ resamples block $B$ from its exact conditional law under $\widetilde\mu_\eta$. Each $P_B$ is an orthogonal projection in $L^2(\widetilde\mu_\eta)$, so $P_4$ is reversible and positive semidefinite. Given any two initial states $\sigma,\sigma'$, the four-step update sequence $(Q_0,v_1,v_2,Q_m)$ occurs with probability $4^{-4}=1/256$: step~1 couples $D_m\cap Q_0$ identically with probability $\ge p_{\mathrm{shield}}(L)$; steps~2 and~3 resample the singletons $v_1,v_2$ without modifying $D_m\cap Q_0$, coupling both identically with probability at least $(q^{-1}e^{-4\beta_c})^2$ (the minimum single-site heat-bath atom mass); once all of $D_m=(D_m\cap Q_0)\cup\{v_1,v_2\}$ agrees, step~4 resamples $Q_m=\mathbb{T}_L^2\setminus D_m$ under identical boundary conditions and couples the entire torus with probability~$1$. Hence
\[
 \lambda_2(P_4)^4=\lambda_2(P_4^4)\le\max_{\sigma,\sigma'}\|P_4^4(\sigma,\cdot)-P_4^4(\sigma',\cdot)\|_{\TV}
 \le 1-\frac{e^{-8\beta_c}}{256 q^2}\,p_{\mathrm{shield}}(L),
\]
giving $\gap(I-P_4)=1-\lambda_2(P_4)\ge\frac{1}{4}(1-\lambda_2(P_4)^4)\ge c'_q p_{\mathrm{shield}}(L)$. Finally, by (1) and conditional Poincar\'e inside $Q_0,Q_m$, the Dirichlet form of $I-P_4$ satisfies
\[
 \langle f,(I-P_4)f\rangle
 =\frac{1}{4}\sum_{B\in\{v_1,v_2,Q_0,Q_m\}}\widetilde\mu_\eta\bigl[\Var(f\mid B^c)\bigr]
 \le\frac{1+g_{\mathrm{box}}(L)^{-1}}{2}\,\EE_1(f),
\]
where $\EE_1(f)=\sum_i\widetilde\mu_\eta[\Var(f\mid\sigma_{-i})]$. Combining both bounds and isometric pullback onto $\Stab(\eta)$-invariant physical observables yields \eqref{eq:twisted-transfer}.
\end{proof}

\begin{proof}[Proof of Theorem~\ref{thm:potts-dichotomy}(3)]
\emph{All-sector lower bounds.} For $q\in\{2,3,4\}$, Lubetzky--Sly~\cite{LS12} ($q=2$) and Gheissari--Lubetzky~\cite[Theorem~1, Corollary~3.2]{GL18} ($q=3,4$) establish worst-case fixed-boundary square gap bounds $g_{\mathrm{box}}(L)\ge cL^{-C}$ ($q=2,3$) and $g_{\mathrm{box}}(L)\ge\exp[-C(\log L)^2]$ ($q=4$). Substituting these estimates into Lemma~\ref{lem:twisted-transfer} yields $\gap_{\mathrm{phys},\eta}\ge c'L^{-C'}$ ($q=2,3$) and $\gap_{\mathrm{phys},\eta}\ge\exp[-C'(\log L)^2]$ ($q=4$) uniformly across all twisted flat sectors $\eta$.

\emph{Physical covariance lower bound.} For the global upper bound $\Delta_L(\beta_c)\le\gap_{\mathrm{phys},1}\le C(\log L)/L$, work in the untwisted sector ($\eta\equiv 1_G$) with $r:=\lfloor L/64\rfloor$ and consider the two $S_q$-invariant (hence physical) observables
\[
 f:=\mathbf{1}_{\{\sigma_{(-r,0)}=\sigma_{(-r,14r)}\}},\qquad
 h:=\mathbf{1}_{\{\sigma_{(r,0)}=\sigma_{(r,14r)}\}}.
\]
Place disjoint squares of radius $2r$ around $(0,0)$ and $(0,14r)$, separated by an annulus of radii $3r$ and $5r$ around $(0,0)$. By the FK domain Markov property and domain monotonicity, applying \cite[Lemma~3.5]{GL18} inside each square (giving connection probability $\ge c/r$ in each) together with a buffered dual circuit in the separating annulus (probability $\ge c_0$) shows that the event $E$ that $(-r,0)\leftrightarrow(r,0)$ and $(-r,14r)\leftrightarrow(r,14r)$ lie in distinct FK clusters satisfies $\phi(E)\ge c r^{-2}$. By Edwards--Sokal total covariance,
\[
 \Cov_\mu(f,h)=\Cov_\phi\bigl(\mathbb{E}[f\mid\xi],\,\mathbb{E}[h\mid\xi]\bigr)+\mathbb{E}\bigl[\Cov(f,h\mid\xi)\bigr]
 \ge q^{-1}(1-q^{-1})\phi(E)\ge c' L^{-2},
\]
since the first term is nonnegative by FKG.

\emph{Finite-speed propagation and upper bound.} Set $\tilde f:=f-\mu(f)$ and $\tilde h:=h-\mu(h)$ (both centered physical observables with $L^2$ norm at most $1$), and let $P_s=e^{s\LL_1}$ be the unit-clock single-site heat-bath semigroup. Every vertex $i\in\mathbb{T}_L^2$ lies at distance at least $r$ from either $\operatorname{supp}(\tilde f)$ or $\operatorname{supp}(\tilde h)$. Consequently, finite-speed Poisson-clock propagation yields $\|(I-P_i)P_s\tilde f\|_2\cdot\|(I-P_i)P_s\tilde h\|_2\le C e^{-cr}$ for all $s\le t:=\epsilon r$ (with $\epsilon>0$ sufficiently small), and summing over $i\in\mathbb{T}_L^2$ gives $|\EE_1(P_s\tilde f,P_s\tilde h)|\le C L^2 e^{-cr}$. Integrating $\frac{d}{ds}\langle P_s\tilde f,P_s\tilde h\rangle=-2\EE_1(P_s\tilde f,P_s\tilde h)$ over $[0,t]$ yields
\[
 c'L^{-2}\le\langle\tilde f,\tilde h\rangle
 =\langle P_t\tilde f,P_t\tilde h\rangle+2\int_0^t\EE_1(P_s\tilde f,P_s\tilde h)\,ds
 \le e^{-2\gap_{\mathrm{phys},1}t}+C t L^2 e^{-cr},
\]
from which $\Delta_L(\beta_c)\le\gap_{\mathrm{phys},1}\le C(\log L)/L$ follows immediately.
\end{proof}

\begin{figure}[ht]
\centering
\includegraphics[width=\textwidth]{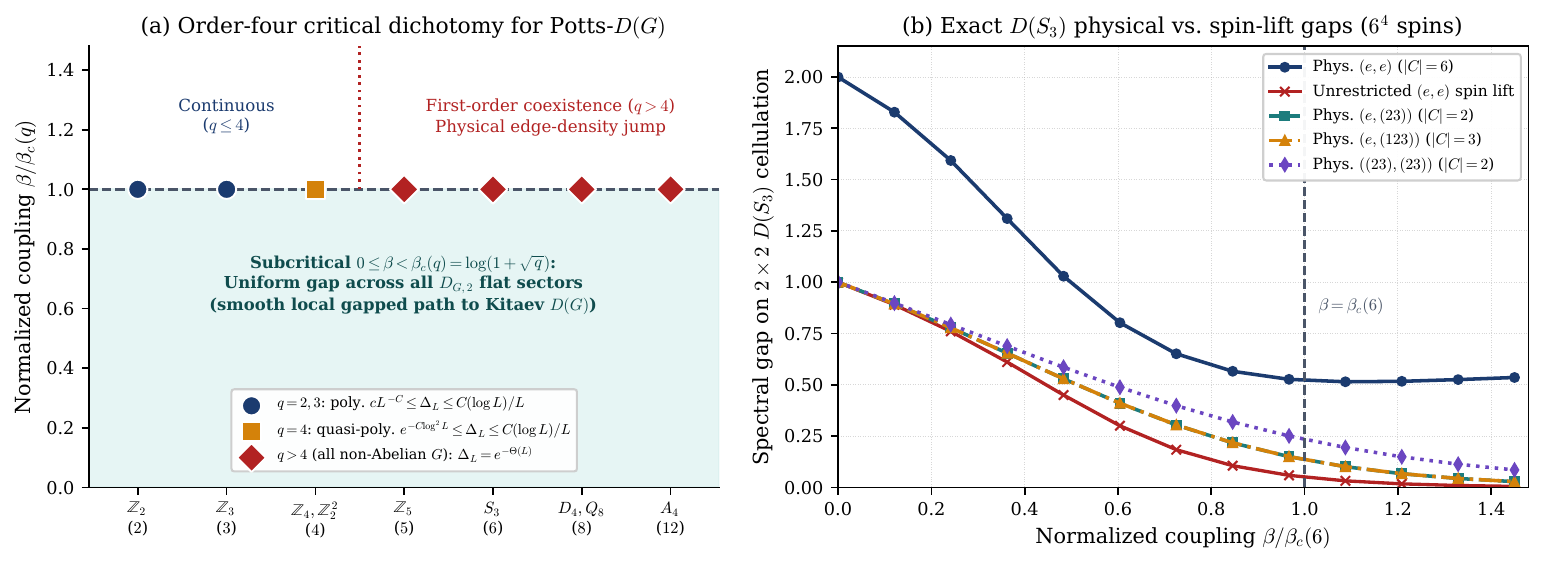}
\caption{(a) Order-four critical threshold for Potts-deformed $D(G)$: uniform all-sector gap throughout $0\le\beta<\beta_c(q)$, continuous polynomial/quasi-polynomial criticality for $q\le 4$, and first-order exponential closing $\Delta_L=e^{-\Theta(L)}$ for all $q>4$ (covering every finite non-Abelian group $G$). (b) Exact diagonalization of the $2\times 2$ $D(S_3)$ cellulation ($6^4$ spins; $4$ representative sectors out of $8$, with all $8$ listed in Table~\ref{tab:s3-sectors}) across $\beta/\beta_c(6)$, illustrating that the unrestricted trivial spin-lift gap lies strictly below the physical quotient gap.}
\label{fig:potts-dichotomy}
\end{figure}

\begin{table}[ht]
\centering\footnotesize
\setlength{\tabcolsep}{4pt}
\begin{tabular}{lcccccc}
\toprule
Sector $(a,b)$ & $|C|$ & Dim & $\beta=0$ & $\beta=0.6$ & $\beta=\beta_c(6)$ & $\beta=1.7$ \\
\midrule
$(e,e)$ & $6$ & $216$ & $1.0000 / 2.0000$ & $0.4485 / 1.0266$ & $0.0497 / 0.5213$ & $0.0074 / 0.5290$ \\
$(e,(23))$, $((23),e)$ & $2$ & $648$ & $1.0000 / 1.0000$ & $0.5279 / 0.5279$ & $0.1346 / 0.1346$ & $0.0371 / 0.0371$ \\
$(e,(123))$, $((123),e)$ & $3$ & $432$ & $1.0000 / 1.0000$ & $0.5281 / 0.5281$ & $0.1348 / 0.1348$ & $0.0372 / 0.0372$ \\
$((23),(23))$ & $2$ & $648$ & $1.0000 / 1.0000$ & $0.5845 / 0.5845$ & $0.2341 / 0.2341$ & $0.1020 / 0.1020$ \\
$((123),(123))$, $((123),(132))$ & $3$ & $432$ & $1.0000 / 1.0000$ & $0.5878 / 0.5878$ & $0.2478 / 0.2478$ & $0.1142 / 0.1142$ \\
\bottomrule
\end{tabular}
\caption{Exact diagonalization (lifted spin gap / physical quotient gap) of all eight flat sectors of Potts-deformed $D(S_3)$ on the $2\times 2$ periodic square cellulation ($6^4=1296$ lifted spins, $\beta_c(6)=\log(1+\sqrt{6})\approx 1.23823$, with $e:=1_{S_3}$ matching Figure~\ref{fig:potts-dichotomy}(b)). In the trivial sector $(e,e)$, global spin-symmetry breaking modes are projected out by gauge invariance, producing a strict separation between the spin-lift gap and the physical quotient gap.}
\label{tab:s3-sectors}
\end{table}

\section{Off-RK Perturbative Stability Tubes for Deformed \texorpdfstring{$D(G)$}{D(G)}}\label{sec:off-rk}

In this section we prove Theorem~\ref{thm:off-rk}, lifting our frustration-free RK spectral gaps to open stability tubes in the space of all exponentially decaying local Hamiltonians on $(\mathbb{C}^{|G|})^{\otimes E(\mathbb{T}_L^d)}$. Grouping the $d$ forward edges anchored at each vertex $x\in\mathbb{T}_L^d$ into an on-site $|G|^d$-dimensional spin embeds $H_w$ into the frustration-free lattice-spin framework of Nachtergaele--Sims--Young~\cite{NSY22} (see also~\cite{BHM10}, and~\cite{Xu26} for constrained dimer embeddings). To invoke their finite-volume stability theorem~\cite[Theorem~6.8]{NSY22}, we must verify two conditions uniformly across all contractible cubical boxes $B_R(x)$ ($1\le R\le L/4$): a uniform local spectral gap (Lemma~\ref{lem:dg-local-gap}) and exponential Local-TQO (Lemma~\ref{lem:dg-ltqo}). Both follow directly from a single geometric observation: parallel transport along a contractible cube untwists its flat interior onto an ordinary spin model whose bulk couplings are independent of the exterior boundary configuration.

For $x\in\mathbb{T}_L^d$ and $1\le R\le L/4$, let $B=B_R(x)=x+[-R,R]^d$ be the contractible cube of side $2R+1\le L/2+1<L$ ($L\ge4$), let $E(B)$ be the set of edges with both endpoints in $B$, let $B^\circ=x+[-(R-1),R-1]^d$ be its strict vertex interior, and let $E_{\mathrm{int}}(B)\subset E(B)$ be the set of edges having at least one endpoint in $B^\circ$. Define the local box Hamiltonian and ground-space projector
\[
 h_B:=\sum_{i\in B^\circ}h_i(w)+U\sum_{p\subset B}(1-B_p),\qquad
 P_B:=\mathbf{1}_{\{0\}}(h_B),
\]
where $p\subset B$ ranges over all elementary plaquettes with all four edges in $E(B)$ (so $h_B$ sums precisely the star and plaquette terms of $H_w$ supported in $E(B)$). Because the star terms act only on $E_{\mathrm{int}}(B)$ while the plaquette terms act diagonally on boundary edges, $h_B$ is block-diagonal in the group basis of $E(\mathbb{T}_L^d)\setminus E_{\mathrm{int}}(B)$ and commutes with every $B_p$ ($p\subset B$).

\begin{lemma}[Simply-connected box trivialization and uniform local gap]\label{lem:dg-local-gap}
Let $B=B_R(x)$ ($1\le R\le L/4$) and fix any exterior edge configuration $w_{\mathrm{ext}}$ on $E(\mathbb{T}_L^d)\setminus E_{\mathrm{int}}(B)$.
\begin{enumerate}
\item On the invariant subspace $\mathcal{H}(w_{\mathrm{ext}})$ with exterior fixed to $w_{\mathrm{ext}}$, the flat subspace $\mathcal{F}(B,w_{\mathrm{ext}})$ (satisfying $B_p=1$ for all $p\subset B$) is either empty---in which case $P_B|_{\mathcal{H}(w_{\mathrm{ext}})}=0$ and $h_B|_{\mathcal{H}(w_{\mathrm{ext}})}\ge U$---or forms a single free orbit of the interior gauge group $G^{B^\circ}$. In the latter case, fixing a basepoint $v_0\in\partial B$ and any flat extension $\eta\in\mathcal{F}(B,w_{\mathrm{ext}})$, parallel transport along paths in $B$ defines $u_i\in G$ ($i\in B$, $u_{v_0}=1_G$) with $\eta_{ij}=u_i^{-1}u_j$ on $E(B)$; the bijection $\tilde g_i=g_i u_i^{-1}$ maps $\mathcal{F}(B,w_{\mathrm{ext}})$ bijectively (fiber size~$1$) onto the untwisted spin model
\begin{equation}
 \widetilde\mu_{B^\circ}^{\tau(w_{\mathrm{ext}})}(\tilde g)\propto\prod_{(i,j)\in E(B)}w_{ij}\bigl(\tilde g_i\tilde g_j^{-1}\bigr),\qquad \tilde g_i=\tau_i(w_{\mathrm{ext}}):=u_i^{-1}\quad(i\in\partial B),
 \label{eq:box-triv}
\end{equation}
whose bulk interaction weights $w_{ij}(\tilde g_i\tilde g_j^{-1})$ are independent of $w_{\mathrm{ext}}$, and intertwines each $h_i(w)$ ($i\in B^\circ$) with the unit-clock single-site heat bath $I-P_i$.
\item Consequently, in each of the three regimes of Theorem~\ref{thm:off-rk}, $h_B$ has a uniform local spectral gap above $\ker h_B$ satisfying $\gap(h_B)\ge\Delta_0>0$ for all $1\le R\le L/4$ and all $L\ge 4$.
\end{enumerate}
\end{lemma}

\begin{proof}
(1) Every state in $\mathcal{H}(w_{\mathrm{ext}})$ violating a plaquette $p\subset B$ carries energy $\ge U$. Suppose $\mathcal{F}(B,w_{\mathrm{ext}})\ne\varnothing$ and fix two configurations $x,y\in\mathcal{F}(B,w_{\mathrm{ext}})$, which agree identically on all edges of $\partial B$. Because $B$ is a simply connected cube (every closed loop in $B$ decomposes into elementary plaquettes $p\subset B$) and $x,y$ are flat on $B$, for each $v\in B$ the element $g_v:=\operatorname{hol}_x(\gamma_v)^{-1}\operatorname{hol}_y(\gamma_v)\in G$ is independent of the lattice path $\gamma_v\subset B$ from $v_0\in\partial B$ to $v$ and obeys $g_u y_{uv} g_v^{-1}=x_{uv}$ on $E(B)$. Because $\partial B$ is connected ($d\ge 2$) and $x\equiv y$ on $\partial B$, choosing $\gamma_v\subset\partial B$ for $v\in\partial B$ gives $g_v=1_G$ for all $v\in\partial B$, so $g\in G^{B^\circ}$. Conversely, if $g\cdot\eta=\eta$ with $g|_{\partial B}\equiv 1_G$, covariant transport from $v_0$ forces $g\equiv 1_G$ on $B^\circ$; thus the interior orbit has exact fiber size~$1$. Defining $u_i$ by $u_{v_0}=1_G$ and $u_j=u_i\eta_{ij}$ on $B$ gives $\eta_{ij}=u_i^{-1}u_j$ on $E(B)$, whence for $\tilde g_i:=g_i u_i^{-1}$ every edge $(i,j)\in E(B)$ obeys
\[
 \tilde g_i\tilde g_j^{-1}=(g_i u_i^{-1})(u_j g_j^{-1})=g_i\eta_{ij}g_j^{-1}=x_{ij},
\]
with fixed boundary coloring $\tilde g_i=u_i^{-1}=\tau_i(w_{\mathrm{ext}})$ on $\partial B$. Term-by-term star intertwining follows as in Proposition~\ref{prop:dg-lift}(3).

(2) By (1), $\gap(h_B)\ge\min\{U,\inf_\tau\gap(-\LL_{B^\circ,\tau})\}$. We lower-bound $\gap(-\LL_{B^\circ,\tau})$ uniformly in $R$ and $\tau$ across all three regimes:
\begin{itemize}
\item \emph{Regime~(1):} Pinning $\partial B$ removes neighbors from $B^\circ$ without increasing any single-site influence $c_{ij}\le\tanh(a_{\{i,j\}}/2)$, so Lemma~\ref{lem:dobrushin-gap} yields $\gap(-\LL_{B^\circ,\tau})\ge 1-\rho_*$.
\item \emph{Regime~(2):} Restricting the global disjoint pair partition of Section~\ref{sec:blocks} to $B^\circ$ decomposes $B^\circ$ into uncut pairs $P\subset B^\circ$ (internal gap $\ge 1-\tanh(J/2)$) and boundary-cut singletons $\{i_1\}\subset B^\circ$ whose paired partner $i_2\in\partial B$ is pinned to $\tau_{i_2}$. Each boundary-cut singleton experiences a static on-site field from $\tau_{i_2}$, giving internal gap $1\ge 1-\tanh(J/2)$ and external active-block influence at most $(2d-1)\tanh(k/2)\le\widehat\rho_*$. Every active block in $B^\circ$ therefore has column sum at most $\widehat\rho_*<1$, and the abstract block bound of Theorem~\ref{thm:blocks} gives $\gap(-\LL_{B^\circ,\tau})\ge(1-\widehat\rho_*)(1-\tanh(J/2))$.
\item \emph{Regime~(3):} The conditional law \eqref{eq:box-triv} is the untwisted subcritical 2D $q$-state Potts model on the simply connected $(2R-1)$-square $B^\circ$ with fixed boundary coloring $\tau$. By exponential decay of subcritical planar FK connectivities~\cite{BDC12}, Martinelli--Olivieri~\cite[Theorem~3.1]{MO94b} via strong spatial mixing on rectangles~\cite{MOS94}---and likewise Theorem~\ref{thm:criterion} on $B^\circ$ using planar ratio mixing on rectangles~\cite[Theorem~3.4]{Alex04} with logarithmic overlaps $w(M)=\lceil A\log(2+M)\rceil$---yields a uniform square gap $\gap(-\LL_{B^\circ,\tau})\ge g_{\mathrm{sq}}(|G|,\beta_*)>0$ independently of $R$, $\tau$, and $\beta\in[0,\beta_*]$.
\end{itemize}
\end{proof}

\begin{lemma}[Exponential Local-TQO for deformed non-Abelian $D(G)$]\label{lem:dg-ltqo}
In each of the three regimes of Theorem~\ref{thm:off-rk}, there exist constants $C,c>0$ (depending only on $|G|,d$ and the regime parameters, independent of $L,R,r$) such that for every $x\in\mathbb{T}_L^d$, all radii $1\le r<R\le L/4$ (writing $A=B_r(x)\subset B=B_R(x)$), and every quantum operator $O$ supported on $E_{\mathrm{int}}(A)$,
\begin{equation}
 \bigl\|P_B O P_B - c(O)\,P_B\bigr\|\le C\|O\|\,R^d e^{-c(R-r)},\qquad c(O):=\langle\psi_1,O\psi_1\rangle,
 \label{eq:dg-ltqo}
\end{equation}
where $\psi_1$ is the trivial-sector normalized RK ground state of $H_w$.
\end{lemma}

\begin{proof}
Because $O$ acts only on $E_{\mathrm{int}}(A)\subset E_{\mathrm{int}}(B)$, it preserves every exterior configuration $w_{\mathrm{ext}}$ on $E(\mathbb{T}_L^d)\setminus E_{\mathrm{int}}(B)$. By Lemma~\ref{lem:dg-local-gap}(1), on each block $\mathcal{H}(w_{\mathrm{ext}})$ where $\mathcal{F}(B,w_{\mathrm{ext}})\ne\varnothing$, $P_B$ is the rank-one projection $|v_{w_{\mathrm{ext}}}\rangle\langle v_{w_{\mathrm{ext}}}|$ onto the normalized flat RK ground state $v_{w_{\mathrm{ext}}}$, and $P_B=0$ otherwise. Thus $P_B O P_B$ is block-diagonal across flat-extensible exteriors $w_{\mathrm{ext}}$, and since $\psi_1\in\operatorname{ran}(P_B)$ (by frustration-freeness) makes $c(O)=\langle\psi_1,O\psi_1\rangle$ a convex combination of $\langle v_{w_{\mathrm{ext}}},O v_{w_{\mathrm{ext}}}\rangle$,
\[
 \bigl\|P_B O P_B - c(O)\,P_B\bigr\|
 \le\sup_{w,w'\text{ flat-extensible}}\bigl|\langle v_w,O v_w\rangle-\langle v_{w'},O v_{w'}\rangle\bigr|.
\]

Fix any flat-extensible $w$ on $E(\mathbb{T}_L^d)\setminus E_{\mathrm{int}}(B)$, and decompose each flat configuration $y\in\mathcal{F}(B,w)$ as $y=(y_{\mathrm{in}},y_{\mathrm{out}})$ where $y_{\mathrm{in}}$ lives on $E_{\mathrm{int}}(A)$ and $y_{\mathrm{out}}$ on $E(B)\setminus E_{\mathrm{int}}(A)$. Since $A$ is simply connected, given $y_{\mathrm{out}}$ (which determines the flat boundary word $y_{\partial A}$ on $\partial A$), the set of flat completions $y_{\mathrm{in}}$ inside $A$ and their normalized conditional RK amplitudes
\[
 |u_{y_{\partial A}}\rangle:=\frac{\sum_{y_{\mathrm{in}}\in\mathcal{F}(A,y_{\partial A})}\sqrt{\prod_{e\in E_{\mathrm{int}}(A)}w_e(y_e)}\,|y_{\mathrm{in}}\rangle}{\Bigl(\sum_{y_{\mathrm{in}}\in\mathcal{F}(A,y_{\partial A})}\prod_{e\in E_{\mathrm{int}}(A)}w_e(y_e)\Bigr)^{1/2}}
\]
depend solely on $y_{\partial A}$, independently of $w$ and of $y_{\mathrm{out}}$ outside $\partial A$. Thus $|v_w\rangle=\sum_{y_{\mathrm{out}}}\sqrt{\mathbb{P}_B(y_{\mathrm{out}}\mid w)}\,|u_{y_{\partial A}}\rangle\otimes|y_{\mathrm{out}}\rangle$. Because $O$ acts only on $E_{\mathrm{int}}(A)$, orthogonal summation over $y_{\mathrm{out}}$ yields
\[
 \langle v_w,O v_w\rangle=\sum_{y_{\partial A}}\mathbb{P}_B(y_{\partial A}\mid w)\,a(y_{\partial A}),
 \qquad a(y_{\partial A}):=\langle u_{y_{\partial A}},O u_{y_{\partial A}}\rangle,\quad |a(y_{\partial A})|\le\|O\|.
\]
Under the box trivialization \eqref{eq:box-triv} of Lemma~\ref{lem:dg-local-gap}(1), $y_{\partial A}$ is a deterministic function of the untwisted spin configuration $\tilde g|_{\partial A}$ on the boundary vertices $\partial A$ (at distance $R-r$ from $\partial B$), and the bulk spin interaction on $B^\circ$ is identical for $w$ and $w'$. Hence
\[
 \bigl|\langle v_w,O v_w\rangle-\langle v_{w'},O v_{w'}\rangle\bigr|
 \le 2\|O\|\,\bigl\|\widetilde\mu_{B^\circ,\partial A}^{\tau(w)}-\widetilde\mu_{B^\circ,\partial A}^{\tau(w')}\bigr\|_{\TV}.
\]
We bound the right-hand side in all three regimes (using $|\partial A|\le C_d r^{d-1}\le C_d R^{d-1}$):
\begin{itemize}
\item \emph{Regime~(1):} By stationary maximal coupling on $B^\circ$, every vertex $i\in\partial A$ disagrees with probability $\le\rho_*^{R-r}$, so a union bound over $\partial A$ gives TV distance $\le C_d R^{d-1}\rho_*^{R-r}$.
\item \emph{Regime~(2):} Applying stationary maximal coupling on the disjoint block partition of $B^\circ$ (block distance $\ge\lfloor(R-r-1)/2\rfloor$ from $\partial B$ to $\partial A$) gives TV distance $\le C_d R^{d-1}\widehat\rho_*^{\lfloor(R-r-1)/2\rfloor}$.
\item \emph{Regime~(3):} Interpolating the at most $8R$ boundary vertices $z\in\partial B$ one by one via the strong spatial mixing bound \eqref{eq:potts-ssm} yields TV distance $\le 8R\,b\,e^{-a(R-r)}$ uniformly for $\beta\in[0,\beta_*]$.
\end{itemize}
In all three cases, this establishes \eqref{eq:dg-ltqo}.
\end{proof}

\begin{proof}[Proof of Theorem~\ref{thm:off-rk}]
On the on-site $|G|^d$-dimensional lattice spin system over $\mathbb{T}_L^d$, $H_w$ is a uniformly bounded finite-range frustration-free Hamiltonian with exact $D_{G,d}$-dimensional zero-energy ground space $\Pi_0=\mathbf{1}_{\{0\}}(H_w)$ (Proposition~\ref{prop:dg-lift}(1)) and global gap $\ge\Delta_0>0$ (Theorems~\ref{thm:lifting}(1), \ref{thm:blocks}, and~\ref{thm:potts-dichotomy}(1)). Lemmas~\ref{lem:dg-local-gap} and~\ref{lem:dg-ltqo} verify uniform local spectral gap $\ge\Delta_0$ and exponential Local-TQO on all contractible boxes $B_R(x)$ ($R\le L/4$) with constants depending only on $|G|,d,U$ and the regime parameters; since $E(B_{r_0}(x))$ and all forward-edge spins in $B_{r_0}(x)$ lie inside $E_{\mathrm{int}}(B_{r_0+1}(x))$, applying Lemma~\ref{lem:dg-ltqo} at $r=r_0+1$ for $r_0\le R-2$ (and $\|P_B O P_B - c(O)P_B\|\le 2\|O\|$ for $r_0=R-1$) gives Local-TQO for every operator supported on $E(B_{r_0}(x))$ or on the vertex spins of $B_{r_0}(x)$. Applying the finite-volume frustration-free stability theorem of Nachtergaele--Sims--Young~\cite[Theorem~6.8]{NSY22} (which uses stretched-exponential decay weights $e^{-c r^\theta}$ for any fixed $\theta\in(0,1)$ to control the quasi-adiabatic spectral flow and finite-size ground-state splitting) yields $J_0,C',c'>0$ and $L_0<\infty$ such that \eqref{eq:off-rk-tube} holds for all $\|\Phi\|_a<J_0$ and $s\in[0,1]$.
\end{proof}

\begin{remark}[Off-RK stability for deformed 3D X-cube]
By the exact same linear lift on contractible boxes, deformed 3D X-cube ($\rho_X<1$) also satisfies a uniform local spectral gap $\gap(h_B)\ge\min(U,1-\rho_X)>0$ on every cube $B$: each local $X$-orbit inside $\mathcal{H}(w_{\mathrm{ext}})$ lifts linearly to $\mathbb{F}_2^{C(B)}$ with Dobrushin parameter $\le\rho_X$. Extending Lemma~\ref{lem:dg-ltqo} (Local-TQO) to deformed X-cube additionally requires showing that distinct boundary-terminating fracton/lineon sectors on $\partial B$ induce locally gauge-equivalent bulk interactions on $A\subset B$; we leave this extension for future work.
\end{remark}

\part{Incoherent Local Dephasing, Mixed-State Topological Order, and \texorpdfstring{$n=1$}{n = 1} Non-Abelian Recovery}

\section{\texorpdfstring{R\'enyi-$2$}{Renyi-2} FK Universality, Order-Four Jump, and Normal-Subgroup Cascades}\label{sec:mixed-renyi2}

We now pass from coherent RK wave-function deformations to incoherent local dephasing channels acting on the exact same $D(G)$ and 3D X-cube ground states. Remarkably, the two geometric pillars of Part~I carry over directly to the mixed-state setting: in this section, constant-fiber orbit lifting on doubled ket--bra configurations yields exact R\'enyi-$2$ statistical-mechanics dualities and normal-subgroup cascades (proving Theorem~\ref{thm:mixed-renyi2}), while in Section~\ref{sec:mixed-n1}, lifting contractible-box trivialization to the full Hilbert space unlocks constructive physical $n=1$ recovery and Fidelity-SWSSB bounds.

\subsection{Exact Potts purity and representation-independent FK identity}

On $\mathbb{T}_L^d$ ($d\ge 2$), let $\rho_0=|\psi_1\rangle\langle\psi_1|$ be the trivial-sector flat ground state of Kitaev's $D(G)$ ($|\psi_1\rangle=|\mathcal{O}_1|^{-1/2}\sum_{x\in\mathcal{O}_1}|x\rangle$, with $|\mathcal{O}_1|=|G|^{L^d-1}$ since $|C_G(1_G,\dots,1_G)|=|G|$). Under the local edge group-basis dephasing channel $\mathcal{E}_p=\bigotimes_{e\in E}\mathcal{E}_{e,p}$ of \eqref{eq:intro-dephasing}, every off-diagonal edge entry $x_e\ne y_e$ is damped by $(1-p)$, so $\rho_p=\mathcal{E}_p(\rho_0)$ has matrix elements
\begin{equation}
 \langle x|\rho_p|y\rangle=\frac{(1-p)^{|E|}}{|\mathcal{O}_1|}\exp\!\left(\beta_1\sum_{e\in E}\mathbf{1}_{\{x_e=y_e\}}\right),
 \qquad \beta_1:=\log\frac{1}{1-p},
 \label{eq:rho-p-matrix}
\end{equation}
for $x,y\in\mathcal{O}_1$ (and $0$ outside $\mathcal{O}_1$). Lifting both arguments via \eqref{eq:nonabelian-lift} as $x_{ij}=g_i g_j^{-1}$ and $y_{ij}=h_i h_j^{-1}$ ($g,h\in G^{\mathbb{T}_L^d}$, each physical configuration repeated $|G|$ times) exposes the non-Abelian cancellation: for every edge $(i,j)$,
\begin{equation}
 g_i g_j^{-1}=h_i h_j^{-1}\iff h_i^{-1}g_i=h_j^{-1}g_j\iff k_i=k_j,\qquad k_i:=h_i^{-1}g_i\in G,
 \label{eq:nonabelian-rel-spin}
\end{equation}
which holds for every finite group $G$ regardless of commutativity.

\begin{proof}[Proof of Theorem~\ref{thm:mixed-renyi2}(1)]
Squaring \eqref{eq:rho-p-matrix}, summing over $x,y\in\mathcal{O}_1$, lifting to $(g,h)\in(G^{\mathbb{T}_L^d})^2$ (dividing by $|G|^2$ for the two fibers), and changing variables $(g,h)\mapsto(k,h)$ via $g_i=h_i k_i$ sums out $h$ (contributing a factor $|G|^{L^d}$):
\[
 \Tr(\rho_p^2)=\frac{(1-p)^{2|E|}}{|G|^2|\mathcal{O}_1|^2}\,|G|^{L^d}\sum_{k\in G^{\mathbb{T}_L^d}}\exp\!\left(\beta_2\sum_{\langle i,j\rangle}\mathbf{1}_{\{k_i=k_j\}}\right)
 =\frac{(1-p)^{2|E|}}{|G|^{L^d}}\,Z_{q\text{-Potts}}(\beta_2),
\]
where $q=|G|$ and $\beta_2=2\beta_1=-2\log(1-p)$.

Now fix any nontrivial irreducible representation $\alpha\in\Irr(G)\setminus\{1\}$ of dimension $d_\alpha$, any two vertices $u,v\in\mathbb{T}_L^d$, and any lattice path $\gamma$ from $u$ to $v$. For flat $x(g),y(h)\in\mathcal{O}_1$, we have $\operatorname{hol}_{x(g)}(\gamma)=g_u g_v^{-1}$ and $\operatorname{hol}_{y(h)}(\gamma)=h_u h_v^{-1}$. Because $W_\gamma^{(\alpha)}$ is diagonal in the edge basis with entries $d_\alpha^{-1}\chi_\alpha(\operatorname{hol}_x(\gamma))$, substituting $g_i=h_i k_i$ gives
\[
 \Tr\bigl(\rho_p W_\gamma^{(\alpha)}\rho_p(W_\gamma^{(\alpha)})^\dagger\bigr)
 =\frac{(1-p)^{2|E|}}{|G|^2|\mathcal{O}_1|^2}\sum_{k\in G^{\mathbb{T}_L^d}}e^{\beta_2\sum\mathbf{1}_{\{k_i=k_j\}}}
 \sum_{h\in G^{\mathbb{T}_L^d}}\frac{1}{d_\alpha^2}\,\chi_\alpha\bigl(h_u k_u k_v^{-1}h_v^{-1}\bigr)\overline{\chi_\alpha\bigl(h_u h_v^{-1}\bigr)}.
\]
Summing over $h\in G^{\mathbb{T}_L^d}$ at fixed $k$ averages $r:=h_v^{-1}h_u$ uniformly over $G$ (multiplying by $|G|^{L^d-1}$ for the remaining $L^d-1$ independent factors). Using cyclicity of $\chi_\alpha$ and Schur character orthogonality $\frac{1}{|G|}\sum_{r\in G}\chi_\alpha(r z)\overline{\chi_\alpha(r)}=d_\alpha^{-1}\chi_\alpha(z)$, the $h$-average equals
\[
 \frac{|G|^{L^d}}{d_\alpha^2}\cdot\frac{\chi_\alpha(k_u k_v^{-1})}{d_\alpha}.
\]
Similarly, the denominator $\Tr(\rho_p^2|W_\gamma^{(\alpha)}|^2)$ averages $|\chi_\alpha(r)|^2/d_\alpha^2$ over $r\in G$, yielding $|G|^{L^d}/d_\alpha^2$ (since $\frac{1}{|G|}\sum_{r\in G}|\chi_\alpha(r)|^2=1$). Canceling the factor $d_\alpha^{-2}$ between numerator and denominator leaves
\[
 R_\alpha^{(2)}(u,v)=\mathbb{E}_{q\text{-Potts}(\beta_2)}\!\left[\frac{\chi_\alpha(k_u k_v^{-1})}{d_\alpha}\right].
\]
By $S_q$ permutation symmetry of the clean $q$-state Potts model, when $k_u=k_v$ we have $\chi_\alpha(1_G)/d_\alpha=1$, while conditioned on $k_u\ne k_v$ the element $z=k_u k_v^{-1}$ is uniform over $G\setminus\{1_G\}$. Orthogonality against the trivial character gives $\sum_{z\ne 1_G}\chi_\alpha(z)=-\chi_\alpha(1_G)=-d_\alpha$, so the conditional average is $-(q-1)^{-1}$. Hence
\[
 R_\alpha^{(2)}(u,v)=\mathbb{P}_{\mathrm{Potts}}(k_u=k_v)-\frac{1-\mathbb{P}_{\mathrm{Potts}}(k_u=k_v)}{q-1}
 =\frac{q\,\mathbb{P}_{\mathrm{Potts}}(k_u=k_v)-1}{q-1}=\phi_{q,p_2}(u\leftrightarrow v),
\]
where $p_2=1-e^{-\beta_2}=1-(1-p)^2$ by Edwards--Sokal coupling. In $d=2$, the self-dual critical coupling $\beta_c(q)=\log(1+\sqrt{q})$~\cite{BDC12} corresponds to $p_c^{(2)}(G)=1-(1+\sqrt{q})^{-1/2}$; continuity for $q\le 4$~\cite{DCST17} and phase coexistence ($\theta_{\mathrm{wired}}(p_c)>0$) for $q>4$~\cite{DGHMT21} immediately establish the order-four R\'enyi-$2$ SWSSB dichotomy across all nontrivial irreps simultaneously.
\end{proof}

\subsection{Normal-subgroup SWSSB cascades: solvable versus simple groups}

Physically, pure $G/N$-coset dephasing ($p_2=0$) reveals to the environment only which quotient coset $\pi_N(x_e)\in G/N$ each edge occupies: this damps $G/N$ electric string coherences while leaving $N$-valued holonomies invisible to the environment, until intra-coset dephasing ($p_2>0$) resolves elements within $N$.

\begin{proof}[Proof of Theorem~\ref{thm:mixed-renyi2}(2)]
Let $N\trianglelefteq G$ be a normal subgroup with canonical quotient projection $\pi_N:G\to G/N$, and set $\Pi_c:=\sum_{h\in c}|h\rangle\langle h|$ for each coset $c\in G/N$. For $\mathcal{E}_{e,p_1,p_2}$, off-diagonal entries $x_e\ne y_e$ are multiplied by $1-p_2$ when $\pi_N(x_e)=\pi_N(y_e)$ and by $1-p_1-p_2$ when $\pi_N(x_e)\ne\pi_N(y_e)$.

At $p_2=0$, an edge receives damping $(1-p_1)$ if and only if $\pi_N(x_e)\ne\pi_N(y_e)$. Because $N$ is normal, lifting $x_{ij}=g_i g_j^{-1}$ and $y_{ij}=h_i h_j^{-1}$ satisfies
\[
 \pi_N(g_i g_j^{-1})=\pi_N(h_i h_j^{-1})\iff\pi_N(h_i^{-1}g_i)=\pi_N(h_j^{-1}g_j)\iff\bar k_i=\bar k_j\in G/N,
\]
where $\bar k_i:=\pi_N(h_i^{-1}g_i)$. Repeating the calculation of Theorem~\ref{thm:mixed-renyi2}(1) sums out both $h\in G^{\mathbb{T}_L^d}$ and the $N$-valued coset representatives of $k_i$, mapping $\Tr(\rho_{p_1,0}^2)$ to the $|G/N|$-state Potts model at $\beta_{2,1}=-2\log(1-p_1)$.

Now consider the $N$-valued flat logical subspace $\mathcal{H}_N:=\operatorname{span}\{|\psi_\eta\rangle:\,[\eta]\in\Hom(\mathbb{Z}^d,N)/G\}$. Its dimension is $D_{N,d}^G:=\#(\Hom(\mathbb{Z}^d,N)/G)$ because flat sectors of $D(G)$ are classified modulo global $G$-conjugation rather than $N$-conjugation (for $G=S_3,N=\mathbb{Z}_3,d=2$, conjugation by $(23)$ pairs the $8$ nontrivial elements of $\mathbb{Z}_3^2$, giving $D_{\mathbb{Z}_3,2}^{S_3}=1+8/2=5$ out of $D_{S_3,2}=8$). At $p_2=0$, every Kraus operator of $\mathcal{E}_{e,p_1,0}$ depends only on $\pi_N(x_e)\in G/N$; on any $x\in\mathcal{O}_\eta$ ($\eta_e\in N$), lifting $x_{ij}=g_i\eta_{ij}g_j^{-1}$ gives $\pi_N(x_{ij})=\pi_N(g_i)\pi_N(g_j)^{-1}$, independent of $\eta$. In the Stinespring dilation $V_{e,p_1}|x_e\rangle=\sqrt{1-p_1}|x_e\rangle|*\rangle_e+\sqrt{p_1}|x_e\rangle|\pi_N(x_e)\rangle_e$, tracing out $Q$ yields the environment state
\begin{align*}
 \rho_E^{(\eta)}&=\frac{1}{|\mathcal{O}_\eta|}\sum_{x\in\mathcal{O}_\eta}\bigotimes_{e\in E}\bigl|\phi_N(\pi_N(x_e))\bigr\rangle\bigl\langle\phi_N(\pi_N(x_e))\bigr|\\
 &=\frac{1}{|G/N|^{L^d}}\sum_{\bar g\in(G/N)^{\mathbb{T}_L^d}}\bigotimes_{e=(i,j)}\bigl|\phi_N(\bar g_i\bar g_j^{-1})\bigr\rangle\bigl\langle\phi_N(\bar g_i\bar g_j^{-1})\bigr|,
\end{align*}
which is independent of the $N$-valued flat sector $\eta$ (each coset configuration $\bar g$ lifts to $|N|^{L^d}$ elements of $G^{\mathbb{T}_L^d}$ and $|C_G(\eta)|$ cancels upon normalization). Thus $\rho_{RE}=\frac{I_R}{D_{N,d}^G}\otimes\rho_E^{(1)}$ is a product state, giving $I(R:E)=0$ and $I_c(R\rangle Q)=S(\rho_{RE})-S(\rho_E)=\log D_{N,d}^G$ for all $p_1\in[0,1]$ (Figure~\ref{fig:mixed-cascade}(a)). Along the second-stage line $p_1+p_2=1$ ($p_2\in[0,1]$), the quotient cosets are classical ($1-p_1-p_2=0$) while off-diagonal intra-coset entries are damped by $1-p_2$; hence $k_i=h_i^{-1}g_i$ is locked to a single $N$-coset across all sites, mapping $\Tr(\rho_{1-p_2,p_2}^2)$ to the $|N|$-state Potts model at $-2\log(1-p_2)$.
\end{proof}

\paragraph{More than two stages.}
For a normal series $\{1_G\}=N_0\subsetneq N_1\subsetneq\cdots\subsetneq N_m=G$ ($N_r\trianglelefteq G$), let $\mathcal{D}_{N_r}$ denote complete dephasing in the $G/N_r$ cosets, so $\mathcal{D}_{G}=\mathrm{id}$ and $\mathcal{D}_{N_0}$ is full group-basis dephasing. Stage $r$ ($r=m,m-1,\dots,1$) interpolates continuously from $\mathcal{D}_{N_r}$ to $\mathcal{D}_{N_{r-1}}$ via
\[
 \mathcal{E}^{(r)}_{e,t}=(1-t)\mathcal{D}_{N_r}+t\mathcal{D}_{N_{r-1}},
 \qquad 0\le t\le1.
\]
Set $v_L:=L^d$ and $q_r:=|N_r/N_{r-1}|$, and let $\rho_t^{(r)}$ be the output state on the trivial-sector ground state. Normality of $H\in\{N_r,N_{r-1}\}$ in $G$ gives
\[
 (g_i g_j^{-1})H=(h_i h_j^{-1})H
 \quad\Longleftrightarrow\quad k_iH=k_jH,\qquad k_i:=h_i^{-1}g_i.
\]
After summing out $h$, the purity is $|G|^{-v_L}$ times a sum over $k\in G^{v_L}$ in which lattice connectedness locks all $k_i$ into a single $N_r$-coset. Accounting for the $|G/N_r|$ choices of coset and the $|N_{r-1}|^{v_L}$ lifts of each $N_r/N_{r-1}$ spin configuration yields
\begin{equation}
 \Tr\bigl((\rho_t^{(r)})^2\bigr)
 =|G/N_r|^{1-v_L}(1-t)^{2|E|}q_r^{-v_L}
 Z_{q_r\text{-Potts}}\bigl(-2\log(1-t)\bigr),
 \label{eq:multistage-purity}
\end{equation}
matching $|G/N_r|^{1-v_L}$ at $t=0$ and $|G/N_{r-1}|^{1-v_L}$ as $t\to 1$. For the SWSSB correlator at stage $r$, choose an irrep $\alpha$ of $G$ satisfying $N_{r-1}\subseteq\ker\alpha$ and $N_r\not\subseteq\ker\alpha$ (which exists because irreps of $G/N_{r-1}$ separate its elements). Because $N_r\trianglelefteq G$, its fixed subspace in $\alpha$ is $G$-invariant and therefore zero, forcing $\sum_{n\in N_r}D^\alpha(n)=0$. Thus $\chi_\alpha$ descends to $N_r/N_{r-1}$, equals $d_\alpha$ at its identity, and sums to zero over $N_r/N_{r-1}$. The same Schur-orthogonality calculation as in (1) then gives
\[
 R_\alpha^{(2)}(u,v;\rho_t^{(r)})
 =\phi_{q_r,\,1-(1-t)^2}(u\leftrightarrow v),
\]
establishing the 2D transition-order classification at every stage. By contrast, a merely subnormal refinement such as $\langle(12)(34)\rangle\trianglelefteq V_4\trianglelefteq A_4$ (with $\langle(12)(34)\rangle\not\trianglelefteq A_4$) breaks the coset equivalence above, leaving only the valid two-stage cascade $A_4/V_4$ and $V_4$.

\subsection{3D X-cube \texorpdfstring{R\'enyi-$2$}{Renyi-2} Plaquette-Ising duality}

Writing $P_e(s):=\prod_{c\ni e}s_c$ on the dual cubic lattice, the equality-indicator and standard Plaquette-Ising partition functions are related by
\begin{equation}
 Z_{\mathrm{PIM}}(\beta):=\sum_{s\in\{\pm1\}^{L^3}}
 e^{\beta\sum_{e\in E}(1+P_e(s))/2}
 =e^{\beta|E|/2}Z_{\mathrm{PIM}}^{\mathrm{std}}(\beta/2),
 \label{eq:pim-convention}
\end{equation}
so $\beta_2=-2\log(1-p)$ corresponds to the standard coupling $K=\beta_2/2=-\log(1-p)$.

\begin{proof}[Proof of Theorem~\ref{thm:mixed-renyi2}(3)]
In the trivial logical sector $\mathcal{O}_1=\operatorname{im}M$ of 3D X-cube on $\mathbb{T}_L^3$ ($|E|=3L^3$, $|C|=L^3$, constant fiber $|\ker M|=2^{3L-2}$ by Proposition~\ref{prop:xcube-ranks}), single-qubit $Z$-dephasing yields
\[
 \langle x|\rho_{\mathrm{XC}}|y\rangle=\frac{(1-p)^{|E|}}{|\mathcal{O}_1|}\exp\!\left(\beta_1\sum_{e\in E}\mathbf{1}_{\{x_e=y_e\}}\right).
\]
Lifting $x=M\sigma$ and $y=M\tau$ ($\sigma,\tau\in\mathbb{F}_2^{L^3}$) and changing variables to $\kappa:=\sigma+\tau\pmod{2}$ gives $(M\sigma)_e=(M\tau)_e\iff(M\kappa)_e=0$, i.e.\ $\prod_{c\ni e}(-1)^{\kappa_c}=+1$, which is the $4$-spin dual plaquette Ising interaction. Summing out $\tau$ cancels $|\ker M|^2$ against $|\mathcal{O}_1|^2=(2^{L^3}/|\ker M|)^2$ and yields
\[
 \Tr(\rho_{\mathrm{XC}}^2)=(1-p)^{6L^3}2^{-L^3}Z_{\mathrm{PIM}}(\beta_2)=(1-p)^{3L^3}2^{-L^3}Z_{\mathrm{PIM}}^{\mathrm{std}}\bigl(-\log(1-p)\bigr).
\]
Likewise, for any edge $e$, $Z_e=(-1)^{x_e}$ multiplies $\langle x|\rho_{\mathrm{XC}}|y\rangle$ by $(-1)^{x_e+y_e}=(-1)^{(M\kappa)_e}=\prod_{c\ni e}s_c$ ($s_c:=(-1)^{\kappa_c}$), proving $R^{(2)}(Z_e)=\langle P_e(s)\rangle_{\mathrm{PIM}(\beta_2)}$.
\end{proof}

\section{Rigorous Physical \texorpdfstring{$n=1$}{n = 1} Non-Abelian Recovery, Fidelity SWSSB, and X-Cube Transitions}\label{sec:mixed-n1}

We now prove Theorem~\ref{thm:mixed-n1}, establishing rigorous two-sided physical $n=1$ quantum-memory and non-invertible Fidelity-SWSSB phase transitions for arbitrary finite-group $D(G)$ and 3D X-cube.

\subsection{Stinespring dilation and exact Holevo coherent-information identity}

For the local edge dephasing channel $\mathcal{E}_p=\bigotimes_{e\in E}\mathcal{E}_{e,p}$ on $D(G)$, introduce on each edge $e$ an environment register $\mathcal{H}_{E_e}\cong\mathbb{C}^{|G|+1}$ with orthonormal basis $\{|*\rangle_e\}\cup\{|h\rangle_e:\,h\in G\}$, and define the Stinespring isometry
\[
 V_e|x_e\rangle=\sqrt{1-p}\,|x_e\rangle_Q\otimes|*\rangle_{E_e}+\sqrt{p}\,|x_e\rangle_Q\otimes|x_e\rangle_{E_e},
 \qquad V=\bigotimes_{e\in E}V_e.
\]
Direct tracing confirms $\Tr_{E_e}(V_e|x\rangle\langle y|V_e^\dagger)=\mathcal{E}_{e,p}(|x\rangle\langle y|)$ for all $x,y\in G$. Acting on the maximally entangled code-reference state $|\Psi_{RQ}\rangle=D_{G,d}^{-1/2}\sum_\eta|\eta\rangle_R\otimes|\psi_\eta\rangle_Q$ and tracing out $Q$ gives an exact \emph{classical-quantum} state on $RE$, because distinct flat sectors $\mathcal{O}_\eta\cap\mathcal{O}_{\eta'}=\varnothing$ are orthogonal in the edge basis $|x\rangle_Q$:
\begin{equation}
 \rho_{RE}=\frac{1}{D_{G,d}}\sum_\eta|\eta\rangle\langle\eta|_R\otimes\rho_E^{(\eta)},
 \qquad \rho_E^{(\eta)}=\frac{1}{|\mathcal{O}_\eta|}\sum_{x\in\mathcal{O}_\eta}\bigotimes_{e\in E}|\phi(x_e)\rangle\langle\phi(x_e)|_{E_e},
 \label{eq:stinespring-cq}
\end{equation}
where $|\phi(x_e)\rangle=\sqrt{1-p}\,|*\rangle_e+\sqrt{p}\,|x_e\rangle_e$. By purity of $V|\Psi_{RQ}\rangle$, $S(\rho_Q)=S(\rho_{RE})$ and $S(\rho_{RQ})=S(\rho_E)$, yielding the exact identity
\begin{equation}
 I_c(R\rangle Q)=S(\rho_{RE})-S(\rho_E)=\log D_{G,d}-I(R:E),
 \label{eq:ic-holevo}
\end{equation}
where $I(R:E)=S(\frac{1}{D_{G,d}}\sum_\eta\rho_E^{(\eta)})-\frac{1}{D_{G,d}}\sum_\eta S(\rho_E^{(\eta)})$ is the quantum mutual information (the Holevo quantity of the ensemble $\{\rho_E^{(\eta)}\}$); by data processing, any explicit measurement on $E$ supplies a lower bound on $I(R:E)$ and hence an upper bound on $I_c(R\rangle Q)$.

\subsection{Constructive local non-Abelian coherent recovery channel and exact Gauss projector}

\begin{figure}[ht]
\centering
\includegraphics[width=\textwidth]{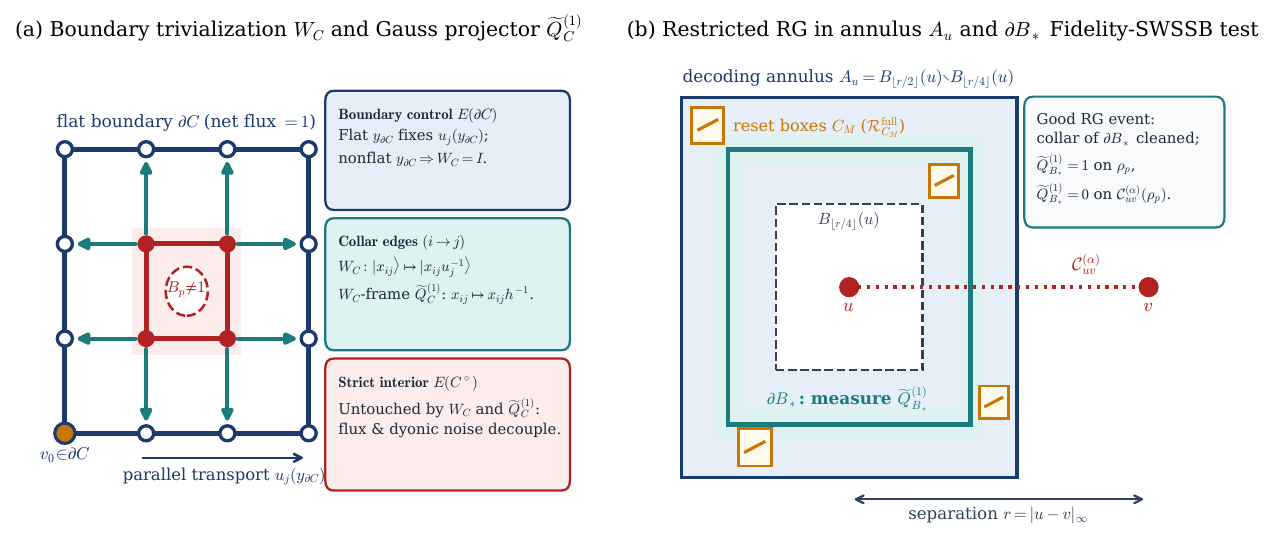}
\caption{(a) Contractible-box trivialization on the full Hilbert space (Lemmas~\ref{lem:local-recovery}--\ref{lem:nonab-gauss}): when $\partial C$ is flat, net topological flux into $C$ is trivial; the boundary-controlled unitary $W_C$ and Gauss projector $\widetilde Q_C^{(1)}$ act solely on the boundary-touching collar edges $(i\to j)$ while leaving all strictly interior edges $E(C^\circ)$ untouched. (b) Annulus RG distinguishing test for Theorem~\ref{thm:mixed-n1}(2): executing disjoint padded resets $\mathcal{R}_{C_M}^{\mathrm{full}}$ inside $A_u=B_{\lfloor r/2\rfloor}(u)\setminus B_{\lfloor r/4\rfloor}(u)$ cleans a collar around the bisecting surface $\partial B_*$ ($B_*=B_{\lfloor 3r/8\rfloor}(u)$), allowing $\widetilde Q_{B_*}^{(1)}$ to separate $\rho_p$ from $\mathcal{C}_{uv}^{(\alpha)}(\rho_p)$.}
\label{fig:box-trivialization-rg}
\end{figure}

The two local building blocks for the low-noise $n=1$ phase lift the simply-connected box trivialization of Lemma~\ref{lem:dg-local-gap}(1) to the full edge Hilbert space (Figure~\ref{fig:box-trivialization-rg}(a)). Physically, why can non-Abelian magnetic fluxes or dyons inside a contractible box $C$ be erased locally without measuring anyon fusion trees? Whenever the boundary $\partial C$ is flat ($B_p=1$ along $\partial C$), the net topological flux entering $C$ through $\partial C$ is vacuum, so any interior excitations must fuse to the trivial boundary charge and carry zero entanglement with global logical degrees of freedom. Untwisting parallel transport along $\partial C$ via a controlled unitary $W_C$ supported exclusively on boundary-touching collar edges makes this factorization explicit while leaving every strictly interior edge $e\in E(C^\circ)$ untouched; tracing out and resetting the interior in the $W_C$-frame then removes arbitrary interior errors in a single step. Throughout this section, cubical vertex boxes carry their induced lattice edges and elementary plaquettes, adding one vertex layer on every face forms the one-layer collar, and we say that such a collar \emph{lifts to a box in $\mathbb{Z}^d$} when these induced cubical subcomplexes embed injectively as an ordinary box in $\mathbb{Z}^d$ without wraparound edges.

\begin{lemma}[Full-Hilbert-space fusion-free local coherent non-Abelian recovery channel]\label{lem:local-recovery}
Let $C\subset\mathbb{T}_L^d$ be any contractible lattice region with connected boundary $\partial C$, strict vertex interior $C^\circ$, strictly interior edges $E(C^\circ)$, interior-incident edges $E_{\mathrm{int}}(C)$, and full edge set $E(C)=E_{\mathrm{int}}(C)\cup E(\partial C)$. Fix a basepoint $v_0\in\partial C$.
\begin{enumerate}
\item \emph{Controlled collar unitary on the full edge Hilbert space.} Whenever the boundary configuration $y_{\partial C}$ on $E(\partial C)$ is flat (every closed loop in $\partial C$ has holonomy $1_G$), parallel transport along $\partial C$ from $v_0$ defines $u_j(y_{\partial C})\in G$ ($j\in\partial C$, $u_{v_0}=1_G$) satisfying $y_{jk}=u_j^{-1}u_k$ on $E(\partial C)$. Define the local unitary $W_C$ on $(\mathbb{C}^{|G|})^{\otimes E(C)}$ (controlled by $y_{\partial C}$) by setting $W_C=I$ if $y_{\partial C}$ is nonflat, and for flat $y_{\partial C}$:
\begin{itemize}
\item on every strictly interior edge $e\in E(C^\circ)$, $W_C$ acts as the identity ($|x_e\rangle\mapsto|x_e\rangle$);
\item on every boundary-touching edge $e=(i\to j)$ oriented from $i\in C^\circ$ to $j\in\partial C$, $W_C$ acts by right multiplication $|x_{ij}\rangle\mapsto|x_{ij}u_j(y_{\partial C})^{-1}\rangle$ (equivalently left multiplication by $u_j(y_{\partial C})$ on the reverse orientation).
\end{itemize}
Then: (i)~$W_C$ commutes with every operator supported on $E(C^\circ)$; (ii)~for every flat code state $|\psi_\eta\rangle\in\mathcal{H}_{\mathrm{code}}$, $W_C|\psi_\eta\rangle=|v_{\mathrm{triv}}\rangle_{E_{\mathrm{int}}(C)}\otimes|\phi_\eta\rangle_{\mathrm{ext}}$, where $|v_{\mathrm{triv}}\rangle\in(\mathbb{C}^{|G|})^{\otimes E_{\mathrm{int}}(C)}$ is the flat ground state on $E_{\mathrm{int}}(C)$ with trivial boundary $y_{\partial C}\equiv 1_G$ (independent of $\eta$ and $y_{\partial C}$); and (iii)~restricting to $\mathcal{H}_{\mathrm{flat}}(\mathbb{T}_L^d)$ yields a local unitary $U_C:\mathcal{H}_{\mathrm{flat}}(\mathbb{T}_L^d)\xrightarrow{\sim}\ell^2(G^{C^\circ})\otimes\mathcal{H}_{\mathrm{ext}}(C^c)$ mapping $|\psi_\eta\rangle\mapsto|+\rangle_{G^{C^\circ}}\otimes|\phi_\eta\rangle_{\mathrm{ext}}$ with strictly interior edges $x_{ij}=\tilde g_i^{-1}\tilde g_j$ independent of $y_{\partial C}$.
\item \emph{Exact recovery of arbitrary local noise.} Consequently, the local CPTP channel supported on $E(C)$,
\begin{equation}
 \mathcal{R}_C^{\mathrm{full}}(\rho):=W_C^\dagger\Bigl(|v_{\mathrm{triv}}\rangle\langle v_{\mathrm{triv}}|_{E_{\mathrm{int}}(C)}\otimes\Tr_{E_{\mathrm{int}}(C)}\bigl(W_C\rho W_C^\dagger\bigr)\Bigr)W_C,
 \label{eq:local-recovery-def}
\end{equation}
restores every logical superposition $|\psi\rangle\in\mathcal{H}_{\mathrm{code}}$ with fidelity~$1$ after any CPTP error channel $\mathcal{N}_{E(C^\circ)}$ supported on $E(C^\circ)$ (including non-Abelian flux shifts violating $B_p=1$ and dyonic or non-unital noise), without measuring or fusing non-Abelian anyons.

Moreover, suppose $D$ is an edge set admitting a cubical vertex box $D^+$ with $D\subset E((D^+)^\circ)$ whose one-layer collar lifts to a box in $\mathbb{Z}^d$ (\emph{buffered-support hypothesis}). Then every operator $K$ supported on $D$ that maps $\mathcal{H}_{\mathrm{code}}$ into itself acts as a scalar on $\mathcal{H}_{\mathrm{code}}$, and every CPTP map supported on $D$ that preserves $\mathcal{H}_{\mathrm{code}}$ acts as the identity channel on $\mathcal{H}_{\mathrm{code}}$.
\item \emph{Branchwise and local-vacuum versions.} Let $\mathcal{V}_C$ denote the subspace of states that are flat on $C$ and invariant under all interior star operators $A_v$ ($v\in C^\circ$), with no constraint imposed outside $C$. Then the factorization in~(1)(ii) continues to hold throughout $\mathcal{V}_C$. For any orthonormal basis $\{|a\rangle\}$ of the interior-incident edge space $(\mathbb{C}^{|G|})^{\otimes E_{\mathrm{int}}(C)}$, the reset Kraus operators
\[
 R_{C,a}:=W_C^\dagger\bigl(|v_{\mathrm{triv}}\rangle\langle a|\otimes I_{\mathrm{ext}}\bigr)W_C
\]
obey $R_{C,a}K|\psi\rangle=\langle a|K|v_{\mathrm{triv}}\rangle|\psi\rangle$ for every operator $K$ supported on $E(C^\circ)$ and every $|\psi\rangle\in\mathcal{V}_C$; if $K$ additionally maps $\mathcal{V}_C$ into itself, then $K|\psi\rangle=\lambda_K|\psi\rangle$ on $\mathcal{V}_C$. In particular, every individual Kraus branch acts identically on the charge-pair state $\mathcal{C}_{uv}^{(\alpha)}(\rho_0)$ whenever $C$ excludes both endpoints $u$ and $v$.
\end{enumerate}
\end{lemma}

\begin{proof}
(1) For each flat boundary word $y_{\partial C}$, right multiplication by $u_j(y_{\partial C})^{-1}$ is a bijection on $G$, so $W_C$ is unitary on $(\mathbb{C}^{|G|})^{\otimes E(C)}$ and leaves every edge $e\in E(C^\circ)$ untouched, proving~(i). On any flat configuration $x$ on $C$ with boundary $y_{\partial C}$, parallel transport from $v_0$ defines $\tilde g_i:=\operatorname{hol}_x(\gamma_{v_0\to i})\in G$ ($i\in C^\circ$, inverse to the spin convention of \eqref{eq:box-triv}) such that $x_{ij}=\tilde g_i^{-1}\tilde g_j$ on $E(C^\circ)$ and $x_{ij}=\tilde g_i^{-1}u_j(y_{\partial C})$ on outward boundary-touching edges $(i\to j)$ (cf.\ Lemma~\ref{lem:dg-local-gap}(1)). Applying $W_C$ preserves $x_{ij}=\tilde g_i^{-1}\tilde g_j$ on $E(C^\circ)$ and maps $x_{ij}\mapsto\tilde g_i^{-1}u_j u_j^{-1}=\tilde g_i^{-1}$ on boundary-touching edges, converting every flat fiber $|v_{y_{\partial C}}\rangle$ into $|v_{\mathrm{triv}}\rangle=|G|^{-|C^\circ|/2}\sum_{\tilde g\in G^{C^\circ}}|\{x(\tilde g;1_G)\}\rangle$, which establishes~(ii) and~(iii).

(2) Because $W_C$ commutes with every operator supported on $E(C^\circ)$, any CPTP error channel $\mathcal{N}_{E(C^\circ)}$ satisfies $W_C\mathcal{N}_{E(C^\circ)}(|\psi\rangle\langle\psi|)W_C^\dagger=\mathcal{N}_{E(C^\circ)}(|v_{\mathrm{triv}}\rangle\langle v_{\mathrm{triv}}|)\otimes|\phi\rangle\langle\phi|_{\mathrm{ext}}$. Tracing out $E_{\mathrm{int}}(C)$ produces $\Tr(\mathcal{N}_{E(C^\circ)}(|v_{\mathrm{triv}}\rangle\langle v_{\mathrm{triv}}|))=1$ by trace preservation, so resetting to $|v_{\mathrm{triv}}\rangle\langle v_{\mathrm{triv}}|$ and applying $W_C^\dagger$ restores $|\psi\rangle\langle\psi|$ with fidelity~$1$.

For the final assertion, let $D^+$ be the cubical box provided by the buffered-support hypothesis. Any operator $K$ supported on $D\subset E((D^+)^\circ)$ commutes with $W_{D^+}$ and acts exclusively on the interior factor. If $K$ preserves $\mathcal{H}_{\mathrm{code}}$, the factorization in~(1)(ii) forces $K|v_{\mathrm{triv}}\rangle=\lambda_K|v_{\mathrm{triv}}\rangle$ for a single scalar $\lambda_K$ independent of the logical state, whence $K=\lambda_K I$ on $\mathcal{H}_{\mathrm{code}}$. Likewise, if a CPTP map supported on $D$ preserves $\mathcal{H}_{\mathrm{code}}$, positivity of its Kraus sum forces each Kraus operator $K_a$ individually to map $\mathcal{H}_{\mathrm{code}}$ into itself; applying the operator statement and trace preservation gives $\sum_a|\lambda_{K_a}|^2=1$, proving that the map acts as the identity channel on $\mathcal{H}_{\mathrm{code}}$.

(3) Flatness and interior star invariance on $C$ alone force every fixed-boundary fiber to be the uniform vector $|v_{y_{\partial C}}\rangle$ used in~(1), without invoking any exterior ground-state constraint. Hence $W_C\mathcal{V}_C=|v_{\mathrm{triv}}\rangle\otimes\mathcal{H}_{\mathrm{ext},C}$ for the corresponding exterior subspace, and commuting $K$ through $W_C$ yields the displayed Kraus identity. Whenever $K$ preserves $\mathcal{V}_C$, $K|v_{\mathrm{triv}}\rangle$ must be a scalar multiple of $|v_{\mathrm{triv}}\rangle$. Finally, a charge-pair ribbon is flat and gauge-invariant away from its endpoints, so $\mathcal{C}_{uv}^{(\alpha)}(\rho_0)$ is supported in $\mathcal{V}_C$ for every contractible box $C$ excluding $u$ and $v$.
\end{proof}

\begin{lemma}[Exact boundary-trivialized non-Abelian Gauss projector]\label{lem:nonab-gauss}
Let $C$ be a contractible box enclosing $u\in C^\circ$ and excluding $v\notin C$. In the $W_C$-frame of Lemma~\ref{lem:local-recovery}, let $V_C(h)$ right-multiply every outward-oriented boundary-touching edge by $h^{-1}$ and leave all other edges fixed, defining a unitary representation of $G$ on the full edge Hilbert space. Set
\begin{equation}
 \widetilde Q_C^{(1)}:=W_C^\dagger\left(\frac{1}{|G|}\sum_{h\in G}V_C(h)\right)W_C.
 \label{eq:gauss-proj}
\end{equation}
Then $\widetilde Q_C^{(1)}$ is an orthogonal projector supported on $E(\partial C)$ and the boundary-touching collar edges throughout the full Hilbert space; on the flat subspace, it restricts to $U_C^\dagger\bigl(|G|^{-1}\sum_{h\in G}\widetilde L_C(h)\otimes I_{\mathrm{ext}}\bigr)U_C$ with $\widetilde L_C(h)|\tilde g\rangle=|h\tilde g\rangle$. Moreover:
\begin{enumerate}
\item $\widetilde Q_C^{(1)}|\psi_1\rangle=|\psi_1\rangle$;
\item $[\widetilde Q_C^{(1)},K]=0$ for every operator $K$ supported on $E(C^\circ)$, so $\Tr(\widetilde Q_C^{(1)}\mathcal{N}_{E(C^\circ)}(\rho_0))=1$ for any interior CPTP channel;
\item for every nontrivial irrep $\alpha\in\Irr(G)\setminus\{1\}$, we have $\widetilde Q_C^{(1)}\mathcal{C}_{uv}^{(\alpha)}(\rho_0)\widetilde Q_C^{(1)}=0$, and hence
\[
 \Tr\Bigl(\widetilde Q_C^{(1)}\mathcal{E}_{E(C^\circ)}\bigl(\mathcal{C}_{uv}^{(\alpha)}(\rho_0)\bigr)\Bigr)=0\qquad\text{for all }p\in[0,1].
\]
\end{enumerate}
\end{lemma}

\begin{proof}
(1) After applying $W_C$, each flat outward boundary-touching edge takes the value $\tilde g_i^{-1}$, so right multiplication by $h^{-1}$ implements $\tilde g_i\mapsto h\tilde g_i$ while leaving every interior edge $\tilde g_i^{-1}\tilde g_j$ unchanged. This establishes the claimed flat-subspace restriction, and since $\widetilde L_C(h)|+\rangle_{G^{C^\circ}}=|+\rangle_{G^{C^\circ}}$, the projector fixes $|\psi_1\rangle$.

(2) Both $W_C$ and $V_C(h)$ act as the identity on $E(C^\circ)$ across the full Hilbert space, so their conjugated average commutes with every operator supported on $E(C^\circ)$.

(3) Choose the path $\gamma$ from $u\in C^\circ$ to $v\notin C$ to pass through the basepoint $v_0\in\partial C$, writing $\gamma=\gamma_{u\to v_0}\circ\gamma_{v_0\to v}$. By definition of $U_C$, $\operatorname{hol}_x(\gamma_{u\to v_0})=\tilde g_u^{-1}$, while $h_{\mathrm{ext}}:=\operatorname{hol}_x(\gamma_{v_0\to v})$ depends only on exterior edges $y_{\mathrm{ext}}$. Under $\widetilde L_C(h)$, $\operatorname{hol}_x(\gamma)=\tilde g_u^{-1}h_{\mathrm{ext}}\mapsto \tilde g_u^{-1}h^{-1}h_{\mathrm{ext}}$, so every Kraus operator $(D^\alpha_{mn})_{uv}$ of $\mathcal{C}_{uv}^{(\alpha)}$ obeys
\[
 U_C\,\widetilde Q_C^{(1)}(D^\alpha_{mn})_{uv}|\psi_1\rangle
 =\frac{1}{|G|}\sum_{h\in G}\bigl(D^\alpha(\tilde g_u^{-1})D^\alpha(h^{-1})D^\alpha(h_{\mathrm{ext}})\bigr)_{mn}\,|+\rangle_{G^{C^\circ}}\otimes|\phi_1\rangle_{\mathrm{ext}}
 =0,
\]
since $\sum_{h\in G}D^\alpha(h^{-1})=0$ for every nontrivial irrep $\alpha\in\Irr(G)\setminus\{1\}$. By~(2), interior dephasing commutes with $\widetilde Q_C^{(1)}$ and therefore preserves annihilation.
\end{proof}

\begin{remark}[Why naive bulk non-Abelian Gauss projection fails]\label{rem:naive-gauss}
Notice why $\widetilde Q_C^{(1)}$ succeeds where the naive bulk Gauss projector $Q_C^{(1)}=|G|^{-1}\sum_g\prod_{w\in C^\circ}T_w(g)$ breaks down: $T_C(g)$ acts by conjugation $x_{ij}\mapsto g x_{ij}g^{-1}$ on interior edges, so interior dephasing leaks weight out of $Q_C^{(1)}$ exponentially in $|C^\circ|$ whenever $g\notin Z(G)$. By contrast, $\widetilde L_C(h)$ leaves every strictly interior edge $x_{ij}=\tilde g_i^{-1}\tilde g_j$ strictly invariant.
\end{remark}

\subsection{Multiscale RG recovery and two-sided \texorpdfstring{$n=1$}{n = 1} transitions for \texorpdfstring{$D(G)$}{D(G)}}\label{subsec:dg-rg}

At low noise ($\tilde p<p_{\mathrm{RG}}(d)$), sparse errors organize into multiscale clusters whose failure probabilities obey a quadratic renormalization recurrence~\cite{BH13}. At each geometric scale $r_k=128\cdot 50^k$, our decoder measures the commuting binary checks $\{A_v,B_p\}$, isolates syndrome clusters of diameter $\le r_k$ separated by $>5r_k$ from all other syndromes, and applies the fusion-free box reset $\mathcal{R}_{C_M}^{\mathrm{full}}$ on disjoint padded cubes $C_M$ (Figure~\ref{fig:box-trivialization-rg}(b)). The large scale ratio $m_0:=50$ ensures strict geometric separation between deleted small components, padded reset boxes, and surviving clusters, confining all remaining noise inside deterministic coarse-grained envelopes whose local witness events have disjoint dependence neighborhoods.

\paragraph{Metric conventions and decoder.}
Locate edges and plaquettes at their geometric centers and stars at their vertices under the periodic $\ell_\infty$ metric $\dist_\infty$. For any edge set $D$, write $N_t(D)$ for the set of edges whose centers lie within $\ell_\infty$-distance $t$ of $D$, and $N_t(x):=N_t(\{x\})$ for a single edge $x$; we reserve $B_t(u):=u+[-t,t]^d$ for the cubical vertex box of $\ell_\infty$-radius $t$ centered at a vertex $u\in\mathbb{T}_L^d$. Every syndrome projector meeting $D$ is supported in $N_2(D)$ with center within distance $1$ of $D$, so syndrome centers associated with $D$ have diameter at most $\diam_\infty(D)+2$.

Fix the geometric scale factor $m_0:=50$, set $r_k:=128\,m_0^k$, and choose $k_{\max}:=\lfloor\log_{50}(L/8192)\rfloor$ for $L\ge8192$ (so that $r_{k_{\max}}\le L/64$; bounded smaller $L$ are absorbed into the overall constants). Using only the measured syndromes, the iterative RG decoder $\mathcal{R}_{\mathrm{RG}}^{\mathrm{iter}}$ sweeps over scales $k=0,\dots,k_{\max}$ as follows:
\begin{enumerate}
\item measure all commuting binary projectors $\{A_v,B_p\}$, obtaining the violated syndrome set $\Sigma^{(k)}$;
\item partition $\Sigma^{(k)}$ into $5r_k$-connected components and select those components $M$ satisfying $\diam_\infty(M)\le r_k$;
\item for each selected component $M$, choose a minimal enclosing axis-aligned cube (using deterministic outward rounding to lattice vertices and deterministic tie-breaking), pad it by $r_k+4$ layers on every face to form $C_M$, and apply the local reset channel $\mathcal{R}_{C_M}^{\mathrm{full}}$.
\end{enumerate}
Each padded box $C_M$ has diameter at most $3r_k+10$, with every point lying within distance $2r_k+6$ of $M$. Since $4r_k+12<5r_k$, distinct selected boxes are pairwise disjoint. Furthermore, because $128\le r_k\le L/64$, each $C_M$ and its one-layer collar have coordinate spans at most $3r_k+12<L-1$ and thus embed injectively as ordinary contractible boxes in $\mathbb{Z}^d$ without wraparound edges.

\begin{lemma}[Deterministic support envelope, uniformly over measurement branches]\label{lem:rg-support}
Given an initial edge-error support $S\subset E$, set $E_0(S):=S$. Letting $\mathscr{D}_k$ denote the collection of $6r_k$-connected components of $E_k(S)$, define inductively
\begin{equation}
 E_{k+1}(S):=\bigcup_{\substack{D\in\mathscr{D}_k\\ \diam_\infty(D)>r_k-8}}N_{3r_k}(D).
 \label{eq:rg-envelope}
\end{equation}
These envelopes depend solely on $S$. For every noise, measurement, and reset Kraus branch $\omega$, its accumulated operator before scale $k$ factors on the code space as
\[
 K_\omega P_{\mathrm{code}}=c_\omega\prod_{D\in\mathscr{D}_k}K_{\omega,D}P_{\mathrm{code}},
 \qquad \operatorname{supp}(K_{\omega,D})\subset D,
\]
and the same factorization persists after scale $k$ with $E_{k+1}(S)$ and its $6r_{k+1}$-connected components. In particular, whenever $E_{k_{\max}+1}(S)=\varnothing$, the decoder recovers the full code space with unit fidelity for every local product noise channel supported on $S$.
\end{lemma}

\begin{proof}
At $k=0$, group the single-edge noise Kraus operators according to the components $\mathscr{D}_0$. Assuming the factorization holds before scale $k$, every syndrome projector intersects at most one component $D\in\mathscr{D}_k$; projectors disjoint from $E_k(S)$ commute past the accumulated operator and take their vacuum value on the code space. Because all syndrome projectors commute, each nonzero measurement branch replaces each factor $K_{\omega,D}$ by an operator $K'_{\omega,D}$ supported in $N_2(D)$ without introducing couplings between distinct components.

Consider first a small component $D\in\mathscr{D}_k$ with $\diam_\infty(D)\le r_k-8$. Its associated violated syndrome centers have diameter at most $r_k-6$ and lie at distance strictly greater than $6r_k-2>5r_k$ from the syndromes of all other components. If no syndrome near $D$ is violated, then $K'_{\omega,D}$ preserves the code space. Enclosing all endpoints of $N_2(D)$ in a vertex cube padded by one layer produces a box $B_D$ satisfying $N_2(D)\subset E(B_D^\circ)$ whose one-layer collar has coordinate spans at most $r_k+6<L-1$ and thus embeds injectively in $\mathbb{Z}^d$; Lemma~\ref{lem:local-recovery}(2) therefore forces $K'_{\omega,D}$ to act as a scalar on $\mathcal{H}_{\mathrm{code}}$. If instead at least one syndrome near $D$ is violated, those violated centers form a single selected component $M$ whose padded box $C_M$ satisfies $N_2(D)\subset E(C_M^\circ)$ (every edge of $N_2(D)$ has center within distance $(r_k-8)+1+2=r_k-5$ of any center in $M$), so the branchwise identity of Lemma~\ref{lem:local-recovery}(3) collapses every $R_{C_M,a}K'_{\omega,D}$ to a scalar on $\mathcal{H}_{\mathrm{code}}$.

For any surviving component $D\in\mathscr{D}_k$ ($\diam_\infty(D)>r_k-8$), every selected syndrome component associated with $D$ has its reset box contained in $N_{2r_k+7}(D)\subset N_{3r_k}(D)$, remaining separated from every other component's neighborhood $N_2(D')$ because $2r_k+9<6r_k$. Regrouping the surviving measurement and reset factors into the $6r_{k+1}$-connected components of $E_{k+1}(S)$ (noting that each $N_{3r_k}(D)$ is connected at scale $6r_{k+1}$) completes the induction. When $E_{k_{\max}+1}(S)=\varnothing$, every accumulated Kraus branch acts as a scalar on $\mathcal{H}_{\mathrm{code}}$, and trace preservation implies exact recovery (including with an entangled reference system $R$). By Lemma~\ref{lem:local-recovery}(3), the identical induction holds on the local-vacuum subspaces $\mathcal{V}_C$.
\end{proof}

\begin{proof}[Proof of Theorem~\ref{thm:mixed-n1}(1)]
Expand $\mathcal{E}=\sum_{S\subset E}\tilde p^{|S|}(1-\tilde p)^{|E\setminus S|}\widetilde{\mathcal{N}}_S$ as i.i.d.\ bond percolation on the initial error support $S$ (for isotropic dephasing, Peter--Weyl orthogonality yields this representation with $\tilde p=p(1-|G|^{-1})$). To control the deterministic envelope of Lemma~\ref{lem:rg-support}, define local bad events $A_k(x)$ for edges $x\in E$ with dependence radii $\ell_0:=1$ and $\ell_{k+1}:=10r_k+\ell_k$:
\begin{itemize}
\item $A_0(x)$ occurs if and only if $x\in S$;
\item $A_{k+1}(x)$ occurs if and only if the edge neighborhood $N_{10r_k}(x)$ contains two edges $y,z$ with $\dist_\infty(y,z)>2\ell_k+1$ for which both $A_k(y)$ and $A_k(z)$ occur.
\end{itemize}
Direct summation gives $\ell_k=1+\frac{1280}{49}(50^k-1)<\frac{10}{49}r_k$, whence $2\ell_k+1<9r_k/20$ for every $k\ge0$.

Setting $\widetilde E_k:=\{x\in E:\,A_k(x)\text{ occurs}\}$, we show by induction that $E_k(S)\subset\widetilde E_k$ for all $k\ge 0$. Assuming $E_k(S)\subset\widetilde E_k$, take any $x\in E_{k+1}(S)$. By \eqref{eq:rg-envelope}, there exists a surviving component $D\in\mathscr{D}_k$ with $\diam_\infty(D)>r_k-8>9r_k/10$ and an edge $y\in D$ satisfying $\dist_\infty(x,y)\le 3r_k$. Since $D$ cannot fit inside $N_{9r_k/20}(y)$, the first edge $z\in D$ along a $6r_k$-chain from $y$ that exits $N_{9r_k/20}(y)$ satisfies
\[
 \frac{9}{20}r_k<\dist_\infty(y,z)\le\frac{129}{20}r_k.
\]
Both witnesses $y,z$ lie inside $N_{10r_k}(x)$ because $3r_k+\frac{129}{20}r_k<10r_k$, and their dependence neighborhoods are disjoint since $\dist_\infty(y,z)>2\ell_k+1$. Thus $A_{k+1}(x)$ occurs, completing the deterministic induction uniformly across all quantum branches.

Let $p_k:=\sup_{x\in E}\mathbb{P}(A_k(x))$. Because the two witness events $A_k(y)$ and $A_k(z)$ are independent and $|N_{10r_k}(x)|\le d(21r_k)^d$, a union bound yields
\[
 p_{k+1}\le a_d m_0^{2dk}p_k^2,\qquad
 a_d:=d^2(2688)^{2d},\qquad p_0=\tilde p.
\]
Iterating this quadratic recurrence gives
\[
 p_k\le\frac{(a_d m_0^{2d}\tilde p)^{2^k}}{a_d m_0^{2d(k+1)}}.
\]
In particular, the explicit threshold $p_{\mathrm{RG}}(d):=(2a_d m_0^{2d})^{-1}$ ensures $p_k\le 2^{-2^k}$ for all $k\ge 0$. Since $2^{k_{\max}}\ge c_1 L^\eta$ with $\eta=\log_{50}2$, a union bound over all $|E|=dL^d$ edges gives
\[
 \mathbb{P}\bigl(E_{k_{\max}+1}(S)\ne\varnothing\bigr)\le\mathbb{P}\bigl(\widetilde E_{k_{\max}+1}\ne\varnothing\bigr)
 \le dL^d\,2^{-2^{k_{\max}+1}}\le CL^d e^{-cL^\eta}.
\]
Lemma~\ref{lem:rg-support} guarantees exact recovery on the complementary event for every syndrome branch. Averaging over $S$ establishes the entanglement-fidelity lower bound, and data processing combined with the Alicki--Fannes--Winter continuity inequality for conditional entropy yields \eqref{eq:intro-ic-low} after adjusting $C,c$ to absorb square roots and polynomial factors.
\end{proof}

To derive the high-noise memory deficit in Theorem~\ref{thm:mixed-n1}(2) (and later for 3D X-cube in Theorem~\ref{thm:mixed-n1}(3)), we record a standard supercritical percolation estimate ensuring the existence of a measurably chosen open winding loop.

\begin{lemma}[Primitive winding at supercritical bond density]\label{lem:primitive-winding}
Fix $d\ge2$ and $p>p_c^{\mathrm{perc}}(\mathbb{Z}^d)$. For every coordinate direction $j\in\{1,\dots,d\}$, there exist constants $C,c>0$ and $L_0<\infty$, depending only on $p$ and $d$, such that Bernoulli-$p$ bond percolation on $\mathbb{T}_L^d$ satisfies
\begin{equation}
 \mathbb{P}_p(\mathsf{W}_j)\ge1-Ce^{-cL}\qquad(L\ge L_0),
 \label{eq:primitive-winding}
\end{equation}
where $\mathsf{W}_j$ is the event that there exists an open closed walk (allowing repeated vertices and edges) with integer winding vector $e_j$, which may be chosen by a deterministic rule depending only on the open-edge set.
\end{lemma}

\begin{proof}
Apply the finite-range supercritical block renormalization of Antal--Pisztora~\cite[Section~2, (2.9)--(2.13) and Proposition~2.1]{AP96} for $p>p_c(\mathbb{Z}^d)$: at a sufficiently large fixed block scale $b$, each coarse block is \emph{good} with probability at least $1-\varepsilon$, goodness depends only on edges within a fixed multiple of $b$, and adjacent good blocks possess crossing clusters connected inside a bounded neighborhood of their shared coarse edge (with $\varepsilon>0$ arbitrarily small and the dependence range in units of $b$ bounded independently of $b$).

By coordinate symmetry take $j=1$, and embed these blocks on a two-dimensional coarse cylinder winding around coordinate~$1$, with $m=\lfloor L/b\rfloor$ columns (absorbing any remainder $<b$ into the last column) and transverse width comparable to $m$ in coordinate~$2$, keeping the enlarged cylinder within $|x_2|<L/4$ and $|x_i|<Cb<L/4$ ($i\ge 3$) so every local dependence box embeds injectively in $\mathbb{T}_L^d$. Each dependence box intersects at most $J=J(d)$ others. Along any self-avoiding coarse $*$-path of $n$ bad sites, greedy selection extracts at least $n/J$ sites with pairwise disjoint dependence boxes, bounding the path's probability by $\varepsilon^{n/J}$. By planar site duality on the coarse cylinder, the absence of a nearest-neighbor good circuit around the cylinder implies a bad $*$-path of length at least $c_0 m$ crossing the transverse width, so
\[
 \mathbb{P}(\text{no good circuit})
 \le C_0m^2\sum_{n\ge c_0m}8^n\varepsilon^{n/J}
 \le C_1e^{-c_1m}
\]
once $b$ is chosen large enough that $8\varepsilon^{1/J}<1$. Joining chosen vertices along a positively oriented simple good circuit by local open paths inside bounded neighborhoods of the coarse edges preserves the integer winding vector $e_1$ by homotopy relative to endpoints, and deterministic lexicographic path selection makes the resulting closed walk measurable with respect to the open-edge set.
\end{proof}

\begin{proof}[Proof of Theorem~\ref{thm:mixed-n1}(2) (two-sided $n=1$ Fidelity SWSSB and quotient upper bounds)]
\emph{Low-noise stretched-exponential decay \eqref{eq:intro-f1-low}.} Fix $\alpha\in\Irr(G)\setminus\{1\}$ and vertices $u,v$ at periodic $\ell_\infty$-distance $r\ge65536$ (bounded smaller separations are absorbed into $C$). Because $\mathcal{C}_{uv}^{(\alpha)}$ is diagonal in the group edge basis, it commutes with $\mathcal{E}_p$, giving $\mathcal{C}_{uv}^{(\alpha)}(\rho_p)=\mathcal{E}_p(\mathcal{C}_{uv}^{(\alpha)}(\rho_0))$. Define a two-step CPTP distinguishing measurement $\mathcal{M}_{u,v}$ acting on both states:
\begin{enumerate}
\item Run the RG decoder of part~(1) up to scale $k_*:=\lfloor\log_{50}(r/65536)\rfloor$ (so $r_{k_*}\le r/512$), executing only those reset boxes $C_M$ wholly contained inside the vertex annulus $A_u:=B_{\lfloor r/2\rfloor}(u)\setminus B_{\lfloor r/4\rfloor}(u)$.
\item Let $B_*:=B_{\lfloor 3r/8\rfloor}(u)$ (so $u\in B_*^\circ$, $v\notin B_*$, and $\partial B_*$ bisects $A_u$). If all vertex syndromes within distance~$2$ of $\partial B_*$ vanish after Step~1, measure the boundary-trivialized non-Abelian Gauss projector $\widetilde Q_{B_*}^{(1)}$ of Lemma~\ref{lem:nonab-gauss}; otherwise output~$0$.
\end{enumerate}
For support bookkeeping only, initialize the envelope \eqref{eq:rg-envelope} with $S$ together with every edge not strictly inside $A_u$, treating the exterior of $A_u$ as permanently bad. Any small component eligible for deletion then lies at distance strictly greater than $6r_k$ from that exterior, so its padded reset box lies wholly inside $A_u$ and is actually executed. Lemma~\ref{lem:rg-support} therefore remains valid for this restricted decoder, and its local-vacuum version applies to both baseline states $\rho_0$ and $\mathcal{C}_{uv}^{(\alpha)}(\rho_0)$ because the charge endpoints $u,v$ lie outside $A_u$.

Now apply the local bad events $A_j$ of part~(1) to this augmented initial set. For every edge $x$ within distance $r/16$ of $\partial B_*$, the entire dependence neighborhood of $A_{k_*+1}(x)$ lies inside $A_u$: indeed $\ell_{k_*+1}<11r_{k_*}\le 11r/512<r/32$, whereas this collar sits at distance at least $r/16-O(1)$ from the boundary of $A_u$. These witness events therefore depend only on the original Bernoulli errors inside $A_u$ and retain the same probability estimate, so $\widetilde E_{k_*+1}$ misses the collar around $\partial B_*$ with probability at least $1-Cr^d 2^{-2^{k_*+1}}\ge 1-C'e^{-c'r^\eta}$.

On this good event, every surviving branch operator is supported away from the boundary and collar edges of $B_*$, while all erased factors act as scalars on both local-vacuum backgrounds (Figure~\ref{fig:box-trivialization-rg}(b)). The collar-supported projector $\widetilde Q_{B_*}^{(1)}$ of Lemma~\ref{lem:nonab-gauss} commutes with all surviving factors on the full Hilbert space, so $\mathcal{M}_{u,v}$ outputs~$1$ on the uncharged state and~$0$ on the charged state on every good branch. Averaging over branches and applying data processing for Uhlmann fidelity gives
\[
 \sqrt{F\bigl(\rho_p,\mathcal{C}_{uv}^{(\alpha)}(\rho_p)\bigr)}
 \le\sqrt{F\bigl(\mathcal{M}_{u,v}(\rho_p),\mathcal{M}_{u,v}(\mathcal{C}_{uv}^{(\alpha)}(\rho_p))\bigr)}
 \le 2\sqrt{C'e^{-c'r^\eta}},
\]
proving \eqref{eq:intro-f1-low}.

\emph{High-noise long-range Fidelity SWSSB \eqref{eq:intro-f1-high} and environment holonomy bound.}
Write $\mathcal{E}_{e,p}=(1-p)\mathrm{id}_e+p\mathcal{D}_e$, where $\mathcal{D}_e(\sigma)=\sum_{h\in G}|h\rangle\langle h|\sigma|h\rangle\langle h|$ is complete dephasing on edge $e$. Expanding over i.i.d.\ Bernoulli-$p$ bond-percolation subsets $A\subset E$ gives
\[
 \rho_p=\sum_{A\subset E}\mathbb{P}_p(A)\,\mathcal{D}_A(\rho_0),\qquad
 \mathcal{C}_{uv}^{(\alpha)}(\rho_p)=\sum_{A\subset E}\mathbb{P}_p(A)\,\mathcal{C}_{uv}^{(\alpha)}\bigl(\mathcal{D}_A(\rho_0)\bigr),
\]
using commutativity of $\mathcal{C}_{uv}^{(\alpha)}$ with $\mathcal{D}_A$. Whenever $u$ and $v$ lie in the same connected component of $(V,A)$ (written $u\xleftrightarrow{A}v$), pick a lattice path $\gamma\subset A$ from $u$ to $v$. Since every edge of $A$ is completely dephased in $\mathcal{D}_A(\rho_0)$, every nonzero matrix element $\langle x|\mathcal{D}_A(\rho_0)|y\rangle$ obeys $x_e=y_e$ for all $e\in A$, whence $\operatorname{hol}_x(\gamma)=\operatorname{hol}_y(\gamma)$ and $d_\alpha^{-1}\chi_\alpha(\operatorname{hol}_x(\gamma)\operatorname{hol}_y(\gamma)^{-1})=d_\alpha^{-1}\chi_\alpha(1_G)=1$. Thus $\mathcal{C}_{uv}^{(\alpha)}(\mathcal{D}_A(\rho_0))=\mathcal{D}_A(\rho_0)$ whenever $u\xleftrightarrow{A}v$. By joint concavity of root fidelity,
\[
 \sqrt{F\bigl(\rho_p,\mathcal{C}_{uv}^{(\alpha)}(\rho_p)\bigr)}
 \ge\sum_{A\subset E}\mathbb{P}_p(A)\sqrt{F\bigl(\mathcal{D}_A(\rho_0),\mathcal{C}_{uv}^{(\alpha)}(\mathcal{D}_A(\rho_0))\bigr)}
 \ge\sum_{A:\,u\xleftrightarrow{A}v}\mathbb{P}_p(A)=\mathbb{P}_p\bigl(u\xleftrightarrow{A}v\bigr),
\]
establishing \eqref{eq:intro-f1-high}. To pass to infinite volume, fix $u,v\in\mathbb{Z}^d$ and a finite box $B_R$ containing them. For all sufficiently large $L$, $B_R$ embeds without wrapping in $\mathbb{T}_L^d$, so
\[
 \mathbb{P}_{p,\mathbb{T}_L^d}(u\leftrightarrow v)
 \ge \mathbb{P}_{p,\mathbb{Z}^d}(u\leftrightarrow v\text{ using only edges in }B_R).
\]
Taking $\liminf_{L\to\infty}$ followed by $R\to\infty$ gives a lower bound by $\mathbb{P}_{p,\mathbb{Z}^d}(u\leftrightarrow v)$. For $p>p_c^{\mathrm{perc}}(\mathbb{Z}^d)$, uniqueness of the infinite cluster and FKG yield
\[
 \mathbb{P}_{p,\mathbb{Z}^d}(u\leftrightarrow v)
 \ge \mathbb{P}_{p,\mathbb{Z}^d}(u\leftrightarrow\infty,\ v\leftrightarrow\infty)
 \ge\theta_{\mathrm{perc}}(p)^2,
\]
uniformly in the separation $|u-v|$, which proves \eqref{eq:intro-f1-high-limit}.

For the memory deficit, applying the CPTP basis measurement $\mathcal{M}_E$ in $\{|*\rangle_e,|h\rangle_e\}$ to \eqref{eq:stinespring-cq} produces the classical environment state
\[
 \bigoplus_{A\subset E}\mathbb{P}_p(A)
 \sum_{x_A}\mathbb{P}_\eta(x_A)|x_A\rangle\langle x_A|.
\]
Let $\eta$ be uniform over the $D_{G,d}$ flat-sector labels and define $T(\eta):=[a_1]$, whose Shannon entropy $h_{G,d}:=H(T)$ is strictly positive for any nontrivial $G$ (since $(1_G,\dots,1_G)$ and $(a,1_G,\dots,1_G)$ for $a\ne 1_G$ represent distinct conjugacy classes). On the event $\mathsf W_1$ of Lemma~\ref{lem:primitive-winding} ($\mathbb{P}(\mathsf W_1)\ge 1-Ce^{-cL}$), flatness ensures that the measured holonomy of the chosen winding-$e_1$ walk determines $T(\eta)$ independently of its basepoint. Post-processing the measurement outcome to $Y=T(\eta)$ on $\mathsf W_1$ and to an erasure symbol otherwise produces an erasure observation of $T$ independent of $\eta$, giving $I(\eta:Y)=\mathbb{P}(\mathsf W_1)H(T)\ge(1-Ce^{-cL})h_{G,d}$. Data processing and \eqref{eq:ic-holevo} yield
\begin{equation}
 I_c(R\rangle Q)\le\log D_{G,d}-(1-Ce^{-cL})h_{G,d}
 \le\log D_{G,d}-\tfrac12h_{G,d}
 \label{eq:dg-high-noise-memory}
\end{equation}
for all sufficiently large $L$, giving the claimed deficit with $c_G:=h_{G,d}/2$.

\emph{Exact CPTP quotient degradation and \eqref{eq:intro-quotient-ub}.} Let $N\trianglelefteq G$ be a normal subgroup with nontrivial quotient $Q=G/N$. Physically, full $G$-dephasing $\mathcal{E}_{e,p}^G$ can be simulated by first applying pure $Q$-coset dephasing $\mathcal{E}_{e,p'}^Q$ at an effective rate $p'$ and then conditionally dephasing intra-coset coherences; matching the surviving inter-coset to intra-coset off-diagonal weights fixes $p':=p/[p+|N|(1-p)]$. Concretely, comparing the Schur multiplier matrices $M^G_p=(1-p)J_G+p I_G$ and $M^Q_{p'}=(1-p')J_G+p'(I_Q\otimes J_N)$, define for $p\in[0,1]$ the unit-diagonal matrix
\[
 R=\alpha J_G-\frac{p}{|N|}(I_Q\otimes J_N)+p I_G,\qquad
 \alpha:=1-p+\frac{p}{|N|}.
\]
Its eigenvalues are $\alpha|G|>0$ on $\mathbf{1}_Q\otimes\mathbf{1}_N$, $p\ge0$ on $v_Q\otimes w_N$ ($\sum w_N=0$), and $0$ on $v_Q\otimes\mathbf{1}_N$ ($\sum v_Q=0$), so $R\succeq0$, and entrywise multiplication gives $R\circ M^Q_{p'}=M^G_p$ for all $p\in[0,1]$. Thus $R$ defines a local CPTP channel $\mathcal{R}_e$ obeying $\mathcal{E}_{e,p}^G=\mathcal{R}_e\circ\mathcal{E}_{e,p'}^Q$. For any $a\in G\setminus N$ ($\bar a=\pi_N(a)\ne 1_Q$), the commuting tuple $(a,1_G,\dots,1_G)$ spans with $(1_G,\dots,1_G)$ a $2$-dimensional logical subspace $\mathcal{H}_{1,a}:=\operatorname{span}\{|\psi_{(1_G,\dots)}\rangle,|\psi_{(a,1_G,\dots)}\rangle\}$ of $D(G)$. By data processing under $\mathcal{R}=\bigotimes_e\mathcal{R}_e$,
\[
 I_c\bigl(\mathcal{H}_{1,a};\,\mathcal{E}_p^G\bigr)
 \le I_c\bigl(\mathcal{H}_{1,a};\,\mathcal{E}_{p'}^Q\bigr)
 =I_c^{D(Q)}\bigl(\mathcal{H}_{1,\bar a};\,\mathcal{E}_{p'}^Q\bigr),
\]
where the equality holds because the Stinespring environment of $\mathcal{E}_{p'}^Q$ depends solely on the quotient configuration $\pi_N(x_e)$ (as in Theorem~\ref{thm:mixed-renyi2}(2)). If $p<p_c^{\mathrm{mem}}(G)$, full-code recoverability implies $I_c(\mathcal{H}_{1,a};\mathcal{E}_p^G)\to\log 2$ for every $a\in G\setminus N$, forcing $I_c^{D(Q)}(\mathcal{H}_{1,\bar a};\mathcal{E}_{p'}^Q)\to\log 2$ and hence $p'\le p_c^{\mathrm{mem}}(Q;\bar a)$; taking the infimum over $\bar a\in Q\setminus\{1_Q\}$ and inverting $p'=p/[p+|N|(1-p)]$ yields the first inequality in \eqref{eq:intro-quotient-ub}. Likewise, for any nontrivial irrep $\bar\alpha\in\Irr(Q)\setminus\{1\}$ pulled back to $\alpha=\bar\alpha\circ\pi_N\in\Irr(G)\setminus\{1\}$, the channel $\mathcal{C}_{uv}^{(\alpha)}$ commutes with $\mathcal{R}$ and $\mathcal{E}_{p'}^Q$; by data processing of Uhlmann fidelity under $\mathcal{R}$,
\[
 F\bigl(\mathcal{E}_p^G(\rho_0),\,\mathcal{C}_{uv}^{(\alpha)}(\mathcal{E}_p^G(\rho_0))\bigr)
 \ge F\bigl(\mathcal{E}_{p'}^Q(\rho_0),\,\mathcal{C}_{uv}^{(\alpha)}(\mathcal{E}_{p'}^Q(\rho_0))\bigr)
 =F^{D(Q)}\bigl(\rho_{p'}^Q,\,\mathcal{C}_{uv}^{(\bar\alpha)}(\rho_{p'}^Q)\bigr),
\]
so long-range Fidelity SWSSB in $D(Q)$ at $p'$ forces long-range Fidelity SWSSB in $D(G)$ at $p$, proving the second inequality in \eqref{eq:intro-quotient-ub}. Finally, for $Q=\mathbb{Z}_2$ in 2D, lattice rotation symmetry and duality equate $p_c^{\mathrm{mem}}(\mathbb{Z}_2;1)=p_c^{\mathrm{mem}}(\mathbb{Z}_2)$, since both elementary loops and their diagonal product share the same 2D RBIM Nishimori threshold~\cite{FBAV24,NL25}.
\end{proof}

\subsection{Physical \texorpdfstring{$n=1$}{n = 1} transitions for \texorpdfstring{$Z$}{Z}-dephased 3D X-cube}

We conclude Part~II by proving the 3D X-cube counterpart in Theorem~\ref{thm:mixed-n1}(3). Each single-edge Pauli $Z_e$ flips four cubes at the corners of a dual plaquette, conserving cube-syndrome parity across every coordinate plane; conversely, sweeping fracton dipoles plane by plane neutralizes any finite syndrome configuration satisfying planar evenness within its bounding box. We first establish this local completeness property and identify $L$ independent planar logical operators, before applying the multiscale RG and percolation arguments.

\begin{lemma}[Local $Z$-syndrome neutrality and completeness for X-cube]\label{lem:xcube-neutral}
Consider a contractible cubical patch of $\mathbb{T}_L^3$ whose one-layer neighborhood embeds injectively in $\mathbb{Z}^3$.
\begin{enumerate}
\item Every product of single-edge $Z_e$ operators supported in the patch with zero cube syndrome is a product of vertex-cross $Z$ stabilizers, and therefore acts as the identity on the code space.
\item A finite cube syndrome $S$ inside the patch is produced by a local $Z$-Pauli operator if and only if $S$ has even parity in every coordinate plane, in which case a producing operator can be supported within the one-layer neighborhood of the minimal box enclosing $S$.
\end{enumerate}
\end{lemma}

\begin{proof}
Unrolling the patch into $\mathbb{Z}^3$ and using Laurent variables $x,y,z$ for negative coordinate shifts, we represent any finite $Z$-error by its three edge-support polynomials $f=(f_x,f_y,f_z)$ over $\mathbb{F}_2$. Setting $a:=1+x$, $b:=1+y$, and $c:=1+z$, listing the four cubes incident to each edge and the two edges of each orientation in a vertex cross yields the cube syndrome map and two generating vertex crosses:
\[
 \sigma(f)=bc f_x+ac f_y+ab f_z,\qquad
 (a,b,0),\quad (0,b,c).
\]

(1) If $\sigma(f)=0$, setting $x=1$ forces $a\mid f_x$, and similarly $b\mid f_y$ and $c\mid f_z$. Writing $f_x=a h_x$, $f_y=b h_y$, and $f_z=c h_z$, the Laurent polynomial ring over $\mathbb{F}_2$ is an integral domain, so $abc(h_x+h_y+h_z)=0$ forces $h_y=h_x+h_z$. Consequently,
\[
 f=h_x(a,b,0)+h_z(0,b,c),
\]
exhibiting $f$ as a finite product of vertex-cross stabilizers (the embedding assumption excludes noncontractible logical strings).

(2) Multiplying the syndrome polynomial $s$ by a common monomial shifts its minimal bounding box to nonnegative coordinates with lower corner at the origin. Even parity in every coordinate plane is equivalent to
\[
 s(x,1,1)=s(1,y,1)=s(1,1,z)=0,
\]
which is evidently necessary since every single-edge $Z$-error satisfies these three identities. Conversely, setting $s_x:=s(1,y,z)$ and $s_y:=s(x,1,z)$, define
\[
 f_x:=\frac{s_x}{bc},\qquad
 f_y:=\frac{s_y}{ac},\qquad
 f_z:=\frac{s+s_x+s_y}{ab}.
\]
Because $s_x$ vanishes at $y=1$ and $z=1$, $s_y$ vanishes at $x=1$ and $z=1$, and $s+s_x+s_y$ vanishes at $x=1$ and $y=1$, the coprime linear factors divide their respective numerators and all three quotients are polynomials obeying $\sigma(f)=s$. Evaluating at $1$ only projects onto the lower face of the bounding box, and dividing by $1+x$, $1+y$, or $1+z$ never enlarges its coordinate ranges. Undoing the monomial shift places all edge anchors inside the syndrome box, so the physical edges lie within its one-layer neighborhood.
\end{proof}

\begin{lemma}[Independent planar logical bits in X-cube]\label{lem:xcube-planar-logicals}
Write $e_y(x,y,z)$ for the edge connecting $(x,y,z)$ to $(x,y+1,z)$ (coordinates modulo $L$). For each $z=0,\dots,L-1$, define
\[
 \overline Z_z:=\prod_{x=0}^{L-1}Z_{e_y(x,0,z)},\qquad
 \overline X_z:=\prod_{y=0}^{L-1}X_{e_y(0,y,z)}.
\]
Then $\overline Z_z$ and $\overline X_z$ are logical operators obeying
\[
 \overline Z_z\overline X_{z'}
 =(-1)^{\mathbf{1}_{\{z=z'\}}}\overline X_{z'}\overline Z_z.
\]
In particular, the $L$ operators $\{\overline Z_z\}_{z=0}^{L-1}$ are linearly independent modulo the $Z$-stabilizer group, and every closed dual-planon walk of winding $(1,0)$ in the $xy$ plane at height $z$ equals $\overline Z_z$ modulo $Z$ stabilizers.
\end{lemma}

\begin{proof}
Each cube meets the support of $\overline Z_z$ in zero or two edges, so $\overline Z_z$ commutes with every $X$-cube check (and automatically with all $Z$ checks). Similarly, each vertex cross meets the straight $y$-line $\overline X_z$ in zero or two edges, so $\overline X_z$ commutes with all $Z$ checks and is also logical. The anticommutation relation follows immediately because the supports of $\overline Z_z$ and $\overline X_{z'}$ share exactly one edge when $z=z'$ and are disjoint otherwise. If any nontrivial product $\prod_z\overline Z_z^{b_z}$ belonged to the $Z$-stabilizer group, it would commute with every $\overline X_{z'}$, forcing $b_{z'}=0$ for all $z'$ and establishing independence for every $L\ge2$.

On the dual square lattice within a fixed $xy$ plane, the boundary of each dual plaquette coincides with a planar vertex-cross $Z$ stabilizer. Any closed dual walk of integer winding $(1,0)$ shares the same $\mathbb{F}_2$ homology class as the straight representative $\overline Z_z$, so their difference is a sum of dual plaquette boundaries and their Pauli products differ only by planar $Z$ stabilizers (with even edge multiplicities canceling automatically).
\end{proof}

\begin{proof}[Proof of Theorem~\ref{thm:mixed-n1}(3) ($n=1$ transitions in $Z$-dephased 3D X-cube)]
\emph{Low-noise RG recovery.} For single-qubit dephasing $\mathcal{E}_{e,p}(\sigma)=(1-p/2)\sigma+(p/2)Z_e\sigma Z_e$, the error support is i.i.d.\ with parameter $\tilde p=p/2$. We run the identical RG scale hierarchy, syndrome-component selection, and padded boxes $C_M$ of Section~\ref{subsec:dg-rg}, replacing each box reset by a \emph{neutrality test} (following~\cite[Section~VI.3 and Appendix~B]{BH13}): solve for a $Z$-Pauli supported on $E(C_M^\circ)$ with cube syndrome $M$, applying a deterministic solution whenever one exists (for instance when $M$ stems from an isolated error component, while non-neutral sub-clusters of larger quadrupoles remain untouched) and the identity otherwise. By Lemma~\ref{lem:xcube-neutral}, any $6r_k$-component $D$ with $\diam_\infty(D)\le r_k-8$ either has empty syndrome (hence is a $Z$-stabilizer) or forms an isolated neutral component $M$ whose correction times the error on $D\subset E(C_M^\circ)$ has zero syndrome inside $C_M$ and is again a $Z$-stabilizer, whereas larger components acquire corrections solely inside $N_{3r_k}(D)$. The deterministic envelope \eqref{eq:rg-envelope} and quadratic recurrence of part~(1) therefore carry over verbatim with $d=3$ and $\tilde p=p/2$, yielding entanglement fidelity at least $1-CL^3 e^{-cL^\eta}$ ($\eta=\log_{50}2$) and $I_c(R\rangle Q)\ge(6L-3)\log 2-CL^3 e^{-cL^\eta}$ for all $p/2<p_{\mathrm{RG}}(3)$.

\emph{Planon Fidelity-SWSSB bounds.} For $p/2<p_{\mathrm{RG}}(3)$, running the neutrality-tested decoder inside the 3D annulus $A_u$ up to scale $k_*$ cleans a collar around $\partial B_*$ ($B_*=B_{\lfloor 3r/8\rfloor}(u)$) outside an event of probability $Ce^{-cr^\eta}$. On the cube layer $P_{xy}$ containing one fracton from each adjacent-layer dipole, $G_*:=\prod_{c\in B_*\cap P_{xy}}A_c$ cancels in the interior, so $Q_*:=(I+G_*)/2$ is supported inside the cleaned collar of $\partial B_*$, fixes the uncharged ground state, and anticommutes with $W_{uv}^{\mathrm{planon}}$, yielding $F\le C'e^{-c'r^\eta}$ by data processing.

Conversely, expanding $\mathcal{E}_{e,p}=(1-p)\mathrm{id}_e+p\mathcal{D}_e$ over bond-percolation subsets $A\subset E$ induces independent parameter-$p$ bond percolation on the dual square lattice of planon positions in $P_{xy}$. Two planon paths sharing the same endpoints differ by a closed zero-syndrome $Z$ loop ($z\cdot M\sigma=0$), which fixes the uniform superposition over $\operatorname{im}M$ and commutes with dephasing. Whenever $u\xleftrightarrow{A\cap P_{xy}}v$, choosing an open dephased path makes $W_{uv}^{\mathrm{planon}}$ act trivially on $\mathcal{D}_A(\rho_0)$, so joint concavity of root fidelity gives
\[
 \sqrt{F\bigl(\rho_{\mathrm{XC}},\,W_{uv}^{\mathrm{planon}}\rho_{\mathrm{XC}}(W_{uv}^{\mathrm{planon}})^\dagger\bigr)}
 \ge\mathbb{P}_{p,\mathbb{T}_L^2}\bigl(u\xleftrightarrow{A\cap P_{xy}}v\bigr),
\]
yielding root fidelity at least $\theta_{\mathrm{perc}}^{2\mathrm{D}}(p)^2>0$ for $p>1/2$ in the limit order \eqref{eq:intro-f1-high-limit}.

\emph{Supercritical extensive memory loss.} In the CSS logical basis of coset states $\xi+\operatorname{im}M$ ($\xi\in\ker H_Z/\operatorname{im}M$, $D_{\mathrm{XC}}=2^{6L-3}$), \eqref{eq:stinespring-cq}--\eqref{eq:ic-holevo} yield $I_c(R\rangle Q)=(6L-3)\log 2-I(R:E)$. Because $\overline X_z$ in Lemma~\ref{lem:xcube-planar-logicals} flips only the eigenvalue $\lambda_z$ of $\overline Z_z$, the $L$ planar logical bits $\Lambda=(\lambda_0,\dots,\lambda_{L-1})$ are uniform and mutually independent ($H(\Lambda)=L\log 2$). Measuring every environment register in the erasure/computational basis reveals a Bernoulli-$p$ edge set $A$ together with the $Z$-values on $A$. For $p>1/2$, applying Lemma~\ref{lem:primitive-winding} ($d=2$) to each of the $L$ parallel $xy$ planes and taking a union bound yields an $A$-measurable event $\mathsf W$ with $\mathbb{P}(\mathsf W)\ge 1-CLe^{-cL}$ on which open winding-$(1,0)$ dual-planon walks determine every $\lambda_z$ (Lemma~\ref{lem:xcube-planar-logicals}). Post-processing to $\Lambda$ on $\mathsf W$ and an erasure symbol otherwise gives $I(R:E)\ge\mathbb{P}(\mathsf W)L\log 2$, whence
\begin{equation}
 \begin{split}
 I_c(R\rangle Q)
 &\le(6L-3)\log2-(1-CL e^{-cL})L\log2\\
 &\le(6L-3)\log2-\tfrac12L\log2
 \qquad(L\ge L_0(p)).
 \end{split}
 \label{eq:xcube-extensive-loss}
\end{equation}
\end{proof}

\begin{figure}[ht]
\centering
\includegraphics[width=\textwidth]{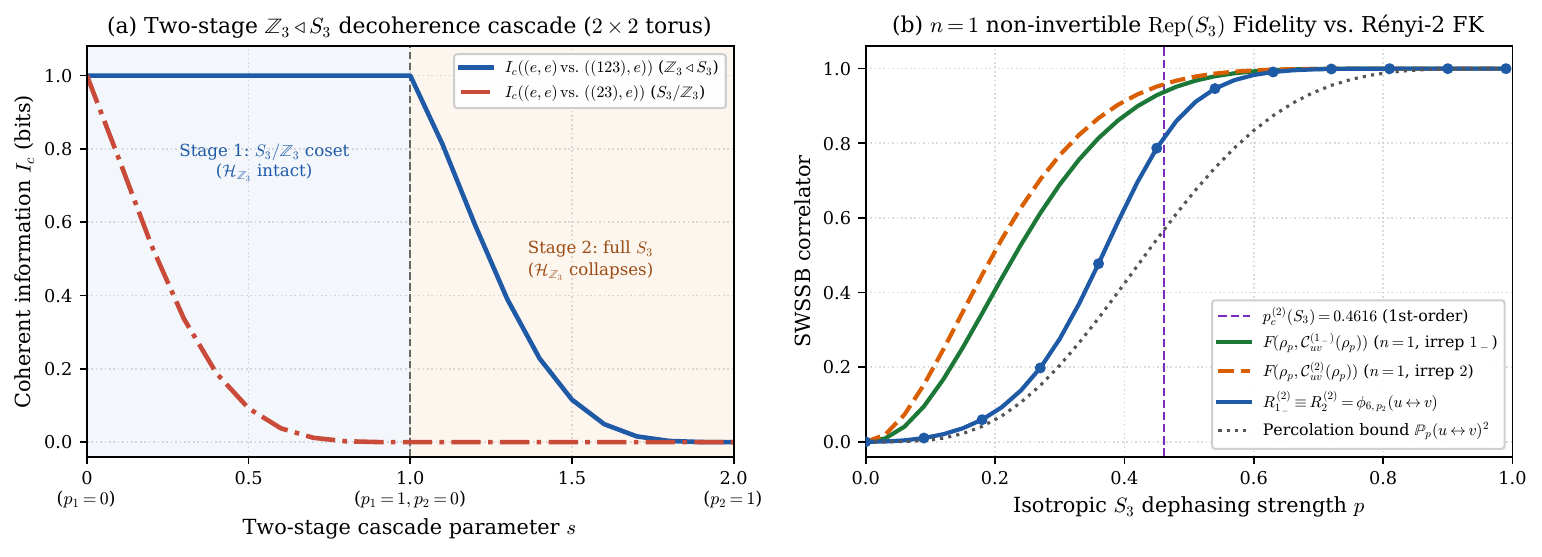}
\caption{(a) Coherent information $I_c$ (bits) across the two-stage normal-subgroup decoherence cascade $\mathbb{Z}_3\triangleleft S_3$ on the $2\times 2$ $D(S_3)$ torus: pure $S_3/\mathbb{Z}_3=\mathbb{Z}_2$ coset dephasing ($p_1\in[0,1],p_2=0$) collapses the $(e,e)\text{ vs.\ }((23),e)$ qubit to $0$ while preserving $(e,e)\text{ vs.\ }((123),e)\subset\mathcal{H}_{\mathbb{Z}_3}$ at $1$ bit; turning on $p_2>0$ subsequently destroys the residual $\mathcal{H}_{\mathbb{Z}_3}$ memory. (b) Exact SWSSB correlators under isotropic $S_3$ dephasing on the $2\times 2$ torus: universal R\'enyi-$2$ collapse $R^{(2)}_{1_-}=R^{(2)}_2=\phi_{6,p_2}(u\leftrightarrow v)$ (blue), physical $n=1$ Fidelity SWSSB for Abelian $1_-$ (green) and non-Abelian $2$ (orange dashed), and the bond-percolation lower bound $\mathbb{P}_p(u\leftrightarrow v)^2$ (dotted), with vertical line at $p_c^{(2)}(S_3)\approx 0.4616$.}
\label{fig:mixed-cascade}
\end{figure}

\section{Discussion and Open Problems}\label{sec:discussion}

Taken together, Parts~I and~II demonstrate that constant-fiber orbit lifting and contractible-box flat trivialization govern both coherent wave-function deformations and incoherent local decoherence in non-Abelian quantum doubles $D(G)$ and 3D X-cube (Table~\ref{tab:coherent-vs-incoherent}), while exposing the sharp structural separation between R\'enyi-$2$ purity dualities and physical $n=1$ recoverability.

\paragraph{Open problems.}
Our results point to five concrete open directions:
\begin{enumerate}
\item \emph{R\'enyi-$2$ first-order jump versus $n=1$ disorder rounding in 2D non-Abelian $D(G)$.} Theorem~\ref{thm:mixed-renyi2}(1) establishes a discontinuous first-order R\'enyi-$2$ SWSSB jump at $p_c^{(2)}(G)$ for every non-Abelian finite group $G$, while Theorem~\ref{thm:mixed-n1}(1)--(2) brackets the physical $n=1$ transition between $p_{\mathrm{RG}}(2)$ and \eqref{eq:intro-quotient-ub}. Determining the exact $n=1$ threshold $p_c^{\mathrm{mem}}(G)$ and proving whether 2D quenched syndrome disorder rounds the $n=1$ non-Abelian transition into a continuous universality class (via an Aizenman--Wehr mechanism that alters the transition order between $n=2$ and $n=1$) remain open.
\item \emph{Supercritical coherent RK regime $\beta>\beta_c(q)$ on the physical quotient.} In the ordered phase $\beta>\beta_c(q)$, global spin-symmetry breaking closes the unrestricted spin-lift gap as $e^{-\Theta(L)}$, whereas the physical global-$G$ quotient ($g_i\sim g_i h$, identifying all $q$ monochromatic spin states with $x_e\equiv 1_G$) projects out these global symmetry-breaking modes (Table~\ref{tab:s3-sectors}). At large $L$, holonomy-forced domain walls in twisted sectors and gauge-invariant two-wall strips in the trivial sector point toward polynomial interface relaxation $\Theta(L^{-\alpha})$ rather than a uniform $O(1)$ gap; proving this power-law scaling rigorously remains open.
\item \emph{Sharp critical exponents for $q\in\{2,3,4\}$ across twisted sectors.} Determining the exact critical dynamical exponent $z_{\mathrm{dyn}}(q)$ in Theorem~\ref{thm:potts-dichotomy}(3), and deciding whether nontrivial twisted sectors carry strictly larger critical gaps than the trivial sector, remains open even for $q=2$.
\item \emph{High-noise phase diagram of pure magnetic flux decoherence in $D(G)$.} Theorem~\ref{thm:mixed-n1}(1) establishes constructive $n=1$ recovery under arbitrary local noise (including non-Abelian flux and dyonic errors) below $p_{\mathrm{RG}}(d)$. Determining the high-noise phase diagram and resolving whether single-species non-Abelian flux proliferation remains decodable up to maximal error rate $p=1/2$ (as suggested by loop-model mappings~\cite{SV25,SAV25}) remain open.
\item \emph{Off-RK stability and $n=1$ transition order for 3D X-cube.} Extending Lemma~\ref{lem:dg-ltqo} (Local-TQO) to deformed 3D X-cube to obtain off-RK stability tubes, sharpening the bracket $p_{\mathrm{RG}}(3)<p_c^{\mathrm{mem}}\le 1/2$ toward the numerical Nishimori estimate $p\approx 0.150$ ($Z$-error rate $p/2\approx 0.075$~\cite{SYJ24,NL25}), and determining whether the $n=1$ 3D random-bond Plaquette-Ising transition remains first-order or rounds under disorder remain open.
\end{enumerate}

\paragraph{Ancillary verification code.}
Standalone Python scripts in the ancillary directory \texttt{anc/} accompany the arXiv source to reproduce the finite-size exact diagonalizations, centralizer fiber counts, 3D X-cube $\mathbb{F}_2$ rank and neutrality checks, and small-torus decoherence cascade and local-recovery numerics displayed in Tables~\ref{tab:sector-fibers}--\ref{tab:s3-sectors} and Figures~\ref{fig:orbit-lifting}, \ref{fig:potts-dichotomy}, and~\ref{fig:mixed-cascade}.


\begin{thebibliography}{99}

\bibitem{Alex04}
K.~S.~Alexander,
\emph{Mixing properties and exponential decay for lattice systems in finite volumes},
Ann.\ Probab.\ \textbf{32} (2004), 441--487,
\href{https://doi.org/10.1214/aop/1078415842}{\texttt{doi:10.1214/aop/1078415842}}.

\bibitem{AP96}
P.~Antal and A.~Pisztora,
\emph{On the chemical distance for supercritical Bernoulli percolation},
Ann.\ Probab.\ \textbf{24} (1996), 1036--1048,
\href{https://doi.org/10.1214/aop/1039639377}{\texttt{doi:10.1214/aop/1039639377}}.

\bibitem{BCSV19}
A.~Blanca, P.~Caputo, A.~Sinclair, and E.~Vigoda,
\emph{Spatial mixing and non-local Markov chains},
Random Struct.\ Algorithms \textbf{55} (2019), 584--614,
\href{https://arxiv.org/abs/1708.01513}{\texttt{arXiv:1708.01513}}.

\bibitem{BDC12}
V.~Beffara and H.~Duminil-Copin,
\emph{The self-dual point of the two-dimensional random-cluster model is critical for $q\ge 1$},
Probab.\ Theory Relat.\ Fields \textbf{153} (2012), 511--542,
\href{https://arxiv.org/abs/1006.5073}{\texttt{arXiv:1006.5073}}.

\bibitem{BH13}
S.~Bravyi and J.~Haah,
\emph{Quantum self-correction in the 3D cubic code model},
Phys.\ Rev.\ Lett.\ \textbf{111} (2013), 200501,
\href{https://arxiv.org/abs/1112.3252}{\texttt{arXiv:1112.3252}}.

\bibitem{BHM10}
S.~Bravyi, M.~B.~Hastings, and S.~Michalakis,
\emph{Topological quantum order: stability under local perturbations},
J.\ Math.\ Phys.\ \textbf{51} (2010), 093512,
\href{https://arxiv.org/abs/1001.0344}{\texttt{arXiv:1001.0344}}.

\bibitem{CCMP05}
C.~Castelnovo, C.~Chamon, C.~Mudry, and P.~Pujol,
\emph{From quantum mechanics to classical statistical physics: generalized Rokhsar--Kivelson Hamiltonians and the ``Stochastic Matrix Form'' decomposition},
Annals of Physics \textbf{318} (2005), 316--344,
\href{https://arxiv.org/abs/cond-mat/0502068}{\texttt{arXiv:cond-mat/0502068}}.

\bibitem{CG24}
Y.-H.~Chen and T.~Grover,
\emph{Separability transitions in topological states induced by local decoherence},
Phys.\ Rev.\ Lett.\ \textbf{132} (2024), 170602,
\href{https://arxiv.org/abs/2309.11879}{\texttt{arXiv:2309.11879}}.

\bibitem{DCST17}
H.~Duminil-Copin, V.~Sidoravicius, and V.~Tassion,
\emph{Continuity of the phase transition for planar random-cluster and Potts models with $1\le q\le 4$},
Commun.\ Math.\ Phys.\ \textbf{349} (2017), 47--107,
\href{https://arxiv.org/abs/1505.04159}{\texttt{arXiv:1505.04159}}.

\bibitem{DGHMT21}
H.~Duminil-Copin, M.~Gagnebin, M.~Harel, I.~Manolescu, and V.~Tassion,
\emph{Discontinuity of the phase transition for the planar random-cluster and Potts models with $q>4$},
Ann.\ Sci.\ \'Ec.\ Norm.\ Sup\'er.\ \textbf{54} (2021), 1363--1413,
\href{https://arxiv.org/abs/1611.09877}{\texttt{arXiv:1611.09877}}.

\bibitem{DLW26}
F.~Divi, L.~A.~Lessa, and C.~Wang,
\emph{Local strong-to-weak spontaneous symmetry breaking},
\href{https://arxiv.org/abs/2605.28967}{\texttt{arXiv:2605.28967}} (2026).

\bibitem{FBAV24}
R.~Fan, Y.~Bao, E.~Altman, and A.~Vishwanath,
\emph{Diagnostics of mixed-state topological order and breakdown of quantum memory},
PRX Quantum \textbf{5} (2024), 020343,
\href{https://arxiv.org/abs/2301.05689}{\texttt{arXiv:2301.05689}}.

\bibitem{GL18}
R.~Gheissari and E.~Lubetzky,
\emph{Mixing times of critical two-dimensional Potts models},
Commun.\ Pure Appl.\ Math.\ \textbf{71} (2018), 994--1046,
\href{https://arxiv.org/abs/1607.02182}{\texttt{arXiv:1607.02182}}.

\bibitem{HKSS26}
T.~H.~Hsieh, I.~H.~Kim, S.~Sang, and Z.~Song,
\emph{A Mixed-state Topological Invariant},
\href{https://arxiv.org/abs/2612.00971}{\texttt{arXiv:2612.00971}} (2026).

\bibitem{Kit03}
A.~Yu.~Kitaev,
\emph{Fault-tolerant quantum computation by anyons},
Annals of Physics \textbf{303} (2003), 2--30,
\href{https://arxiv.org/abs/quant-ph/9707021}{\texttt{arXiv:quant-ph/9707021}}.

\bibitem{KM26}
S.~W.~P.~Kim and M.~McGinley,
\emph{Mixed-state topological order and error-correction thresholds in non-Abelian codes: rigorous results},
\href{https://arxiv.org/abs/2607.21706}{\texttt{arXiv:2607.21706}} (2026).

\bibitem{Lessa25}
L.~A.~Lessa, R.~Ma, J.-H.~Zhang, Z.~Bi, M.~Cheng, and C.~Wang,
\emph{Strong-to-weak spontaneous symmetry breaking in mixed quantum states},
PRX Quantum \textbf{6} (2025), 010344,
\href{https://arxiv.org/abs/2405.03639}{\texttt{arXiv:2405.03639}}.

\bibitem{LJX23}
J.~Y.~Lee, C.-M.~Jian, and C.~Xu,
\emph{Quantum criticality under decoherence or weak measurement},
PRX Quantum \textbf{4} (2023), 030317,
\href{https://arxiv.org/abs/2301.05238}{\texttt{arXiv:2301.05238}}.

\bibitem{LS12}
E.~Lubetzky and A.~Sly,
\emph{Critical Ising on the square lattice mixes in polynomial time},
Commun.\ Math.\ Phys.\ \textbf{313} (2012), 815--836,
\href{https://arxiv.org/abs/1001.1613}{\texttt{arXiv:1001.1613}}.

\bibitem{Lyons24}
A.~Lyons,
\emph{Understanding stabilizer codes under local decoherence through a general statistical mechanics mapping},
\href{https://arxiv.org/abs/2403.03955}{\texttt{arXiv:2403.03955}} (2024).

\bibitem{MO94b}
F.~Martinelli and E.~Olivieri,
\emph{Approach to equilibrium of Glauber dynamics in the one phase region. II. The general case},
Commun.\ Math.\ Phys.\ \textbf{161} (1994), 487--514,
\href{https://doi.org/10.1007/BF02101930}{\texttt{doi:10.1007/BF02101930}}.

\bibitem{MOS94}
F.~Martinelli, E.~Olivieri, and R.~H.~Schonmann,
\emph{For $2$-D lattice spin systems weak mixing implies strong mixing},
Commun.\ Math.\ Phys.\ \textbf{165} (1994), 33--47,
\href{https://doi.org/10.1007/BF02099735}{\texttt{doi:10.1007/BF02099735}}.

\bibitem{NL25}
R.~Niwa and J.~Y.~Lee,
\emph{Coherent information for CSS codes under decoherence},
Phys.\ Rev.\ A \textbf{111} (2025), 032402,
\href{https://arxiv.org/abs/2407.02564}{\texttt{arXiv:2407.02564}}.

\bibitem{NSY22}
B.~Nachtergaele, R.~Sims, and A.~Young,
\emph{Quasi-locality bounds for quantum lattice systems. Part~II. Perturbations of frustration-free spin models with gapped ground states},
Ann.\ Henri Poincar\'e \textbf{23} (2022), 393--511,
\href{https://arxiv.org/abs/2010.15337}{\texttt{arXiv:2010.15337}}.

\bibitem{RK88}
D.~S.~Rokhsar and S.~A.~Kivelson,
\emph{Superconductivity and the Quantum Hard-Core Dimer Gas},
Phys.\ Rev.\ Lett.\ \textbf{61} (1988), 2376--2379,
\href{https://doi.org/10.1103/PhysRevLett.61.2376}{\texttt{doi:10.1103/PhysRevLett.61.2376}}.

\bibitem{RvH13}
P.~Rebeschini and R.~van~Handel,
\emph{Comparison Theorems for Gibbs Measures},
\href{https://arxiv.org/abs/1308.4117}{\texttt{arXiv:1308.4117}} (2013).

\bibitem{Sala24}
P.~Sala, S.~Gopalakrishnan, M.~Oshikawa, and Y.~You,
\emph{Spontaneous strong symmetry breaking in open systems: Purification perspective},
Phys.\ Rev.\ B \textbf{110} (2024), 155150,
\href{https://arxiv.org/abs/2405.02402}{\texttt{arXiv:2405.02402}}.

\bibitem{SAV25}
P.~Sala, J.~Alicea, and R.~Verresen,
\emph{Decoherence and wavefunction deformation of $D_4$ non-Abelian topological order},
Phys.\ Rev.\ X \textbf{15} (2025), 031002,
\href{https://arxiv.org/abs/2409.12948}{\texttt{arXiv:2409.12948}}.

\bibitem{STXPA26}
P.~Sala, V.~Temkin, C.~Xu, D.~Podolsky, and E.~Altman,
\emph{Climbing the fusion tree: Center ordering and decoding hierarchy in non-Abelian mixed states},
\href{https://arxiv.org/abs/2610.06692}{\texttt{arXiv:2610.06692}} (2026).

\bibitem{SV25}
P.~Sala and R.~Verresen,
\emph{Stability and loop models from decohering non-Abelian topological order},
Phys.\ Rev.\ Lett.\ \textbf{134} (2025), 250403,
\href{https://arxiv.org/abs/2409.12230}{\texttt{arXiv:2409.12230}}.

\bibitem{SYJ24}
K.~Su, Z.~Yang, and C.-M.~Jian,
\emph{Tapestry of dualities in decohered quantum error correction codes},
Phys.\ Rev.\ B \textbf{110} (2024), 085158,
\href{https://arxiv.org/abs/2401.17359}{\texttt{arXiv:2401.17359}}.

\bibitem{SZ25}
Z.~Song and J.-H.~Zhang,
\emph{Strong-to-weak spontaneous symmetry breaking of higher-form non-invertible symmetries in Kitaev's quantum double model},
\href{https://arxiv.org/abs/2509.24179}{\texttt{arXiv:2509.24179}} (2025).

\bibitem{VHF16}
S.~Vijay, J.~Haah, and L.~Fu,
\emph{Fracton Topological Order, Generalized Lattice Gauge Theory and Duality},
Phys.\ Rev.\ B \textbf{94} (2016), 235157,
\href{https://arxiv.org/abs/1603.04442}{\texttt{arXiv:1603.04442}}.

\bibitem{Xu26}
Y.~Xu,
\emph{Spectral gap, stability, and $\mathbb{Z}_2$ topological order for isotropic and anisotropic triangular-lattice quantum dimer models},
\href{https://arxiv.org/abs/2612.02204}{\texttt{arXiv:2612.02204}} (2026).

\bibitem{ZCYT23}
G.-Y.~Zhu, J.-Y.~Chen, P.~Ye, and S.~Trebst,
\emph{Topological fracton quantum phase transitions by tuning exact tensor network states},
Phys.\ Rev.\ Lett.\ \textbf{130} (2023), 216704,
\href{https://arxiv.org/abs/2203.00015}{\texttt{arXiv:2203.00015}}.

\end{thebibliography}
\end{document}